\documentclass[11pt]{article}
\usepackage[T1]{fontenc}
\usepackage[utf8]{inputenc}
\usepackage{lmodern}
\usepackage[margin=1in]{geometry}
\usepackage{amsmath,amssymb,amsthm,mathtools,mathrsfs}
\usepackage{graphicx,array,multirow,booktabs,longtable,float,placeins,adjustbox}
\usepackage{algorithm,algpseudocode}
\usepackage{tikz}
\usetikzlibrary{arrows.meta}
\usepackage[expansion=false]{microtype}
\usepackage[authoryear,round]{natbib}
\usepackage{xurl}
\usepackage[hidelinks]{hyperref}
\newtheorem{theorem}{Theorem}
\newtheorem{proposition}{Proposition}
\newtheorem{corollary}{Corollary}
\newtheorem{lemma}{Lemma}
\theoremstyle{definition}

\newtheorem{example}{Example}
\theoremstyle{remark}
\newtheorem{remark}{Remark}

\providecommand{\mathbbm}[1]{\mathbf{#1}}

\title{Certifying Backup Quality in Solver Auctions:\\Optimal Nested Calibration Paths}
\author{Wen-Ting Wang\thanks{Institute of Statistics, National Chung Hsing
University, 145 Xingda Rd., South Dist., Taichung City 402202, Taiwan.
Email: \href{mailto:egpivo@gmail.com}{egpivo@gmail.com}.}}
\date{}

\begin{document}
\maketitle

\begin{abstract}
In solver auctions, used by decentralized exchanges such as CoW Protocol,
several solvers compete to execute an order. If the best response is not executed,
what matters is whether other responses are present and close in quality. The same
question arises in dealer requests for quotes and procurement. Response counts do
not reveal whether several ranked backups are simultaneously within
tolerance of the best response. We define this joint target and
certify it from iid calibration profiles by fixed-sequence testing along a
nested chain of thresholds, fixed in advance or built from an independent
training sample. Every such chain carries the same exact error guarantee,
but chains differ in the tolerance they certify. We compare them by the
expected weighted tolerance of what is certified, with no cost imputed to a
refusal. For general testing orders this depends on joint rejection
probabilities. Nesting reduces it to a sum over consecutive pairs of
thresholds, each term involving a single binomial tail. For a known population, the
cheapest nested chain is therefore a maximum-weight path, found by dynamic programming. The optimality is among
nested chains only. The excess cost of a chain learned from data vanishes asymptotically when no candidate
threshold is met by exactly the target fraction of opportunities; close to the target it
need not. Learning also uses observations that a prespecified chain could
spend on calibration. In post hoc simulation comparisons with fixed
staircases calibrated on the full sample, the ranking depends on the design
and on the slope of the staircase. An application to historical CoW Protocol
auctions illustrates implementation.
\end{abstract}



\section*{Introduction}
\label{sec:intro}

In a solver auction, a user of a decentralized exchange states what they want to
trade, and competing agents called solvers propose ways to execute it. The best
proposal normally wins. If it is not executed, the outcome
depends on what stands behind it: whether a second and a third response
exist, and how much worse they are. In CoW Protocol, a winning solver may fail to
settle in time, and its performance reward compares the realized outcome
with a counterfactual auction from which its own bids are removed
\citep{CowProtocol2026}. The response set behind the winner is therefore an
economic object in its own right.

The same question arises wherever ranked responses are collected repeatedly, as in
dealer requests for quotes (RFQs) and procurement auctions. In
an RFQ, contacting more dealers can reduce each dealer's response
probability and worsen quoted prices \citep{Wang2023}; in procurement, an
isolated winning bid with no close losing bids can signal weak competition
\citep{ChassangEtAl2022}. The method applies to all of these settings; we use solver
auctions for the application.

\textbf{The decision.} An operator who wants to rely on backups must decide
how much deterioration to tolerate at each backup rank. A response count
does not settle this, because it says nothing about quality. The second-best
quote, known as the cover price in dealer markets
\citep{FermanianGueantPu2016}, describes one backup only. Studying each rank separately is not enough either,
because the operator needs the required backups to be available and close
\emph{on the same opportunity}. Section~\ref{sec:target} gives two
populations with identical rank-by-rank distributions in which this happens
half of the time and never.

We call the responses ranked below the best one \emph{backups}. The word refers to
rank. Whether a losing response could still be executed is a separate question, which
response data alone do not answer.

We describe each opportunity $i$ by its ordered backup profile: $X_{ik}$ is
the quality deterioration, relative to the best response, required to reach
backup rank $k$, with $X_{ik}=+\infty$ when that backup is absent. The
statistical target is the joint content
$C(u)=\Pr\{X_1\le u_1,\ldots,X_K\le u_K\}$, the fraction of opportunities on
which every required backup is available and within its tolerance. It
combines availability and quality in one number, and paired profiles
identify it without a model of dependence across ranks.

\textbf{Why certify.} The operator sees a sample, not $C$. A tolerance that
looks adequate in the sample may cover less than the required fraction $p$
of opportunities. We therefore ask for a procedure that either reports a
tolerance or declines to, and that reports an inadequate one with
probability at most $\alpha$, exactly and in finite samples. This guarantee assumes that
the calibration profiles are iid from the target population and independent of the data
used to choose the sequence of tolerances.

\textbf{Why the certified tolerance matters.} Adequate tolerances are not
equally good. A wide tolerance is easy to certify but commits the operator
to accept poor backups. We rank tolerances by a prespecified weighted sum
$\Psi_w(u)=w'u$, in basis points. It is a reporting convention chosen by the
operator, not a measure of welfare or an equilibrium loss. Declining to
certify also has a cost, which depends on what the operator does instead; we
keep it as a separate parameter. The expected cost we minimize charges nothing for
declining.

\textbf{Which path to certify along.} A valid procedure can test tolerances
one after another, starting from the widest and moving to tighter ones,
until a test fails. We study sequences in which each tolerance is contained
in the one before it, which we call \emph{nested chains}. Every nested chain
gives the same error guarantee (Theorem~\ref{thm:falsecert}), so validity
cannot choose among them. With one backup there is only one maximal chain.
With two or more there are many, because one tolerance can be tighter at the
first rank and looser at the second. This gives the paper's question:
among nested chains with the same exact guarantee, which one leads
to the lowest expected cost, and can it be learned from data?

\textbf{What is known and what is added.} Four elements should be kept
apart.
\begin{enumerate}
\item \emph{Fixed-sequence testing} is a known procedure. Testing in a
prespecified order at full level $\alpha$, and stopping at the first
non-rejection, controls the error rate without multiplicity adjustment
\citep{HsuBerger1999,WestfallKrishen2001,AngelopoulosEtAl2025}.
\item \emph{Nested thresholds} create logical implications between tests:
whenever the test at one threshold rejects, so do the tests at all wider
thresholds on the chain.
\item \emph{The edge-additive characterization} is this paper's mathematical
result. Ordering tests to maximize expected gain is an established problem
\citep{ZhangWangTroendle2015}. There, the gain at each step is weighted by the
probability that this test and all earlier tests reject, which depends on the whole
set of thresholds tested so far. Along a nested chain, that set reduces to its last
element and the joint probability to a single binomial tail. The expected cost of the
certified threshold is then a sum of terms attached to consecutive pairs of
thresholds (Theorem~\ref{thm:maxweightchain}).
\item \emph{The maximum-weight path} is then found by standard dynamic
programming. We claim no new algorithm.
\end{enumerate}
The derivation is short. Its value is in what it makes computable. A certified
threshold is random, because it depends on the calibration sample, so choosing a chain
means comparing distributions of outcomes and not single thresholds. The
characterization turns this into an exact calculation at the given calibration size
and error level. On the grid used in our simulations there are 861 thresholds and about
$2.6\times10^{21}$ maximal nested chains. The best of them is found by one pass over the
861 thresholds, without enumeration, approximation or simulation. The same
representation gives the large-sample limit of the optimal cost and the regret of a
chain learned from data, including where learning can fail.

The result is optimality \emph{within nested chains}. Orders that are not
nested can be valid too, and Remark~\ref{rem:nonnested} gives an example in
which one of them is cheaper than every nested chain. For a fixed population and a growing
calibration sample, this disadvantage disappears unless some threshold has content exactly
$p$, and is then bounded (Proposition~\ref{prop:price}).

\textbf{Learning the chain and its limits.} The best chain depends on the
unknown $C$. A chain estimated from a separate training sample keeps the
exact guarantee. Its excess cost vanishes when no candidate threshold has
content exactly $p$ (Theorem~\ref{thm:separatedregime}); when contents
approach $p$ at the calibration rate it need not vanish
(Appendix~\ref{app:d8}). These are asymptotic statements and do not say how
the learned chain performs at a given sample size. Learning also has a
direct price. Observations used for training cannot be used for calibration,
whereas a chain fixed in advance can be calibrated on the whole sample.

The simulations therefore make two comparisons. The first holds the sample
split fixed and asks how well chains are learned. The second compares the
learned chain with one fixed staircase calibrated on the full sample, which
is the choice an operator would face. The second comparison is a post hoc
reanalysis of the same simulated samples: it became a main comparison after the
results were known. Neither procedure dominates, and the ranking changes with the slope
of the staircase. The application implements
the procedure on historical CoW Protocol solver competitions. All four
calibrated procedures select the same tolerance there, so it demonstrates
feasibility, not superiority, and it does not by itself establish a new
economic finding about that market.

Section~\ref{sec:target} defines the backup profile and the joint target.
Section~\ref{sec:calibration} states exact calibration along a nested chain.
Section~\ref{sec:objective} characterizes the cheapest nested chain.
Section~\ref{sec:asymptotics} studies the population limit and the learned
chain. Section~\ref{sec:simulation} reports the simulations and
Section~\ref{sec:application} the application.
Section~\ref{sec:discussion} discusses scope.

\subsection*{Related work}

\emph{Ordering tests.} The closest formulation is that of
\citet{ZhangWangTroendle2015}, who choose the order of a
fixed-sequence test to maximize expected gain under a multivariate normal
model. Theorem~\ref{thm:maxweightchain} can be derived from their expected-gain formula
in a few lines once the thresholds are nested. They enumerate all orders when there are few hypotheses, prove that
ordering by marginal power is optimal under equal utilities and a compound
symmetric correlation matrix, and otherwise use a greedy and a
simulated-annealing algorithm, noting that it is unclear how to express their
criterion through pairwise distances. Nested thresholds are a case where such
an expression exists. The main difference is in the gain. Their utilities belong to
hypotheses; here the gain of a step is the reduction in cost from the previous
threshold, so it belongs to a pair. With equal weights and chains that move one grid
step at a time, our criterion reduces to maximizing their expected number of
rejections, over nested orders.
Their simulations already show that an order optimized with badly estimated
inputs can do worse than simple alternatives, which is relevant to the
learned chain here. \citet{WestfallKrishen2001} choose weights in weighted
closed tests to maximize average power numerically and obtain fixed-sequence
tests as limits. \citet{WiensDmitrienkoMarchenko2013} study weights and
ordering by simulation, and \citet{SpiersEtAl2026} optimize general gain functions over
graphical procedures numerically.

\emph{Calibration by testing.} Learn-then-Test
\citep{AngelopoulosEtAl2025} casts risk control as multiple testing and
includes fixed-sequence testing over a parameter grid. Its split version already learns
the testing path on separate data (their Appendix~D), so validity after learning is
known; the authors leave optimal testing procedures open. Pareto Testing
\citep{LauferGoldshteinEtAl2023} uses separate data to find a Pareto frontier
and orders the tests along it by estimated $p$-values. Its variant called
shortest-path testing builds a monotone path greedily and is not an
optimal path in our sense.
\citet{TeneggiEtAl2023} choose the anchor of a one-dimensional family of
multivariate parameters by minimizing a convex surrogate and then calibrate
along that family. These methods cover more general risks and dimensions than
we do. They do not characterize the order that minimizes the exact expected
cost of the calibrated output. We
have not compared our procedure with them numerically.
\citet{ZhangLiZhengSun2026} come closest in construction: for early termination of
vector search they compute a nested chain of monotone rules by dynamic programming on
one split and calibrate along it with exact binomial tests on another. Their dynamic
program finds each rule by minimizing its own expected cost plus a multiple of its
risk. Ours chooses the chain itself, to minimize the expected cost of the
threshold returned after calibration. \citet{MullerEtAl2025} test nested null hypotheses
on a partial order while controlling the family-wise error rate, without a cost criterion. \citet{FarzanehSimeone2025}
order tests on a directed acyclic graph of estimated reliability relations, with false
discovery rate control; their graph guides testing, whereas ours encodes the exact
expected cost.
\citet{DhillonDeligiannidisRainforth2024} express the expected size of
split-conformal sets for a given score through binomial probabilities, which
is the closest precedent for our cost formula: for one given chain,
Equation~\eqref{eq:calobj} is a discrete, cost-weighted analogue. They do not optimize over chains.

\emph{Tolerance regions and learned families.} Calibrating a scalar order
statistic after fixing an ordering of the space is classical
\citep{Wilks1941,Wald1943,Tukey1947,Tukey1948,LiLiu2008,
LiuBretzCortinaBorja2024,YoungMathew2020}. Learned nested families,
split-sample risk control and chance-constrained optimization supply further
tools \citep{ScottNowak2006,HongHuangLam2021,ChenZhouZhu2026,
GuptaKuchibhotlaRamdas2022,BatesEtAl2021,LejeuneNoyan2010,CampiGaratti2008,
GarattiCampi2025}. Several papers select one member of a family of candidate
sets for efficiency while preserving validity, exactly or approximately
\citep{YangKuchibhotla2024,BaoEtAl2025CROMS,BaoEtAl2026DISC,GaoEtAl2025}.

\emph{Ranked responses in markets.} Work on RFQs, procurement and
trade-intent auctions motivates studying the response set and not only the
winner \citep{Wang2023,YueshenZou2026,ChassangEtAl2022,
FermanianGueantPu2016,CanidioHenneke2026}. Quantiles of defective
distributions supply language for absent ranks \citep{PengFine2009}. For
$K=2$, \citet{ArnoldMolchanovZiegel2020} give sharp bounds for the joint
distribution function of an ordered pair with given marginals; we observe
complete pairs and need no such bounds.

\noindent\textbf{Abbreviations.} iid:
independent and identically distributed. CDF: cumulative distribution
function. bps: basis points.

\section{Ordered backup responses and the joint threshold target}
\label{sec:ladder}
\label{sec:target}

\subsection{Ranked backup responses}

Consider a market in which a trading opportunity is exposed simultaneously
to multiple competing intermediaries, each of whom may or may not respond.
We index opportunities by $i$ and write $N_i$ for the number of
comparable submitted responses. The best response serves as the
\emph{reference}: quality is measured as deterioration relative to it, so
the reference contributes zero deterioration by construction. The number of
\emph{backups} is $J_i = N_i - 1$.

\begin{figure}[htbp]
\centering
\begin{tikzpicture}[x=0.72cm,y=0.75cm,>=latex,font=\small]
\node[font=\bfseries] at (6.75,1.75) {Available backup responses};
\draw[->] (0,0)--(13.5,0) node[right] {greater deterioration};
\fill (0.75,0) circle (2pt) node[below=5pt] {best};
\fill (4.5,0) circle (2pt) node[below=5pt] {first backup};
\fill (9.5,0) circle (2pt) node[below=5pt] {second backup};
\draw[<->] (0.75,0.10)--(4.5,0.10) node[midway,above=2pt] {$X_1$};
\draw[<->] (0.75,0.72)--(9.5,0.72) node[midway,above=2pt] {$X_2$};
\node[align=center] at (11.75,0.68) {$0\le X_1\le X_2$};

\begin{scope}[yshift=-3.3cm]
\node[font=\bfseries] at (6.75,1.75) {Second backup absent};
\draw[->] (0,0)--(13.5,0) node[right] {greater deterioration};
\fill (0.75,0) circle (2pt) node[below=5pt] {best};
\fill (4.5,0) circle (2pt) node[below=5pt] {first backup};
\draw[<->] (0.75,0.48)--(4.5,0.48) node[midway,above=2pt] {$X_1$};
\draw[densely dashed] (4.95,0)--(10.2,0);
\node[align=center] at (8.9,0.70) {second backup absent\\$X_2=+\infty$};
\end{scope}
\end{tikzpicture}
\caption[]{Ranked backup responses. $X_k$ is deterioration from the best
response to backup rank $k$, so $X_1\le X_2\le\cdots$. When backup rank $k$
is absent, we set $X_k=+\infty$.}
\label{fig:conceptual}
\end{figure}
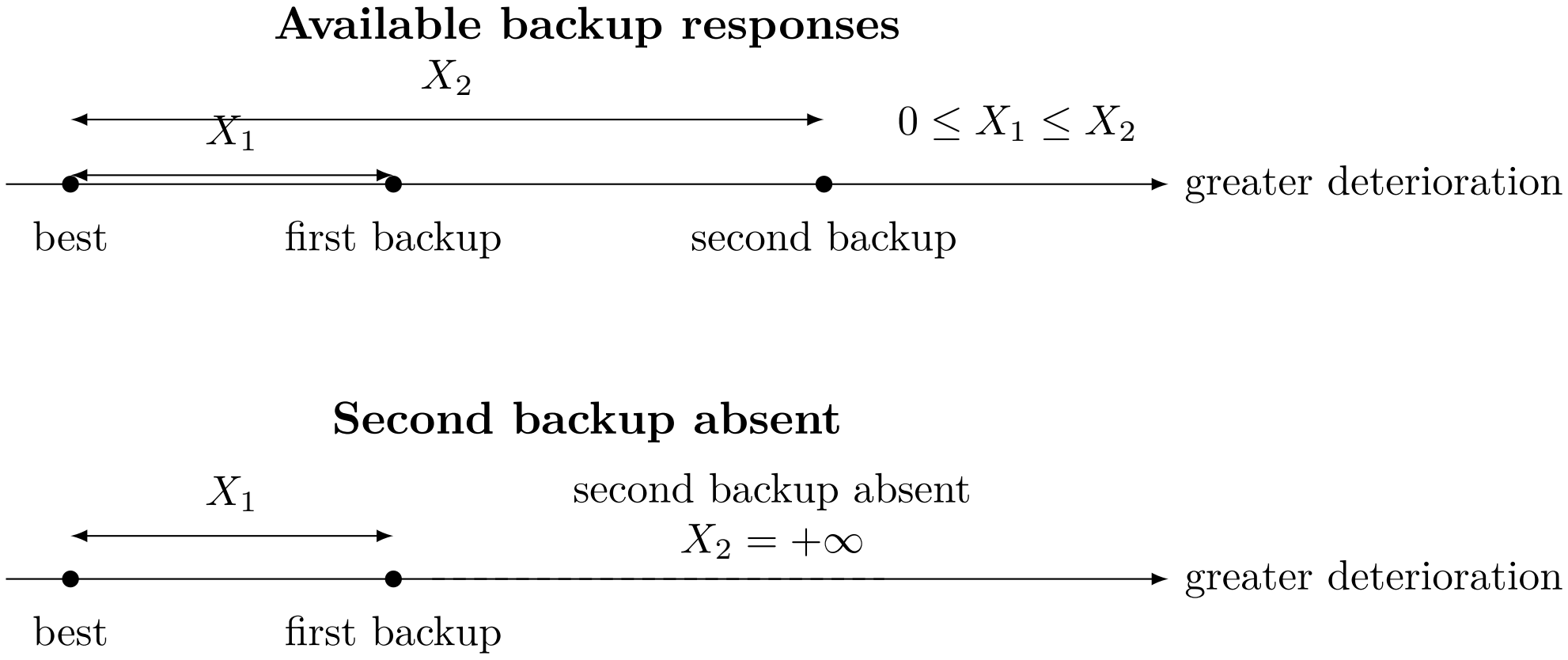
\FloatBarrier

For backup rank $k\ge 1$, let $X_{ik}$ denote the quality deterioration
required to reach that rank when $J_i\ge k$, and set
\begin{equation}
X_{ik} = +\infty \qquad \text{when } J_i<k.
\end{equation}
For any finite $u_k$, the event $X_{ik}\le u_k$ therefore requires both that
backup rank $k$ is available and that its deterioration is no greater than
$u_k$.
The vector $(X_{i1},\ldots,X_{iK})$ is the observed \emph{ordered
backup-response profile}. Since backups are ordered by quality against a
common reference, every profile satisfies
\begin{equation}
0 \le X_{i1} \le X_{i2} \le \dots \le X_{iK} \le +\infty.
\end{equation}
In the theory and simulations we consider only opportunities with at least one
comparable response, $N_i\ge1$.

\subsection{Backup availability and quality}
\label{sec:marginal}

For rank $k$, the availability probability is
$\pi_k=\Pr(X_k<+\infty)=\Pr(N\ge k+1)$: a functional of the response-count
distribution alone, identified by counts without any deterioration data.
Because reaching rank $k+1$ requires reaching rank $k$,
\begin{equation}
1 \ge \pi_1 \ge \pi_2 \ge \dots \ge \pi_K.
\end{equation}
Conditional on availability, let $H_k(x)=\Pr(X_k\le x\mid X_k<+\infty)$
denote the distribution of deterioration conditional on availability. The
unconditional probability of meeting a finite threshold is
\begin{equation}
F_k(x) = \Pr(X_k \le x) = \pi_k H_k(x), \qquad F_k(+\infty^-) = \pi_k,
\end{equation}
so $F_k$ has total finite mass $\pi_k$ whenever $\pi_k<1$. Its finite mass is
backup availability and its remaining mass is at $+\infty$. The ordering of the profile gives
$\{X_{k+1}\le x\} \subseteq \{X_k \le x\}$, hence
\begin{equation}
F_1(x) \ge F_2(x) \ge \dots \ge F_K(x) \qquad \text{for every } x.
\end{equation}

\paragraph{Rank-specific quantiles}
\label{sec:endpoint}

Let $h_k(v)=H_k^{-1}(v)$ be the conditional quantile \emph{among available}
rank-$k$ backups. For a target $p<\pi_k$, the
quantile of $X_k$ over all opportunities is $Q_k(p)=h_k(p/\pi_k)=F_k^{-1}(p)$, with
$Q_k(p)=+\infty$ for $p>\pi_k$. The endpoint conventions, the ordering
$Q_1(p)\le\dots\le Q_K(p)$, an example in which the conditional quantiles $h_k(v)$ are not
ordered in this way, and estimators are given in
Appendices~\ref{app:ladder-supp}--\ref{app:estimators}.

\subsection{Why marginals do not determine the joint decision}
\label{sec:marginalnonid}

Rank-specific availability and quality do not by themselves settle
the decision, which requires several backups to be available and within tolerance on the
\emph{same} opportunity. Even if $\pi_k$, $H_k$, $F_k$ and $Q_k$ were known exactly for
every rank, the right decision could still depend on how the ranks move together.

Consider two ordered profiles at $K=2$, each placing mass $1/2$ on two points:
\begin{align}
\text{Law A:} \quad & (X_1,X_2) = (0,2) \text{ w.p. } 1/2, \quad (1,3) \text{ w.p. } 1/2 \\
\text{Law B:} \quad & (X_1,X_2) = (0,3) \text{ w.p. } 1/2, \quad (1,2) \text{ w.p. } 1/2
\end{align}
Both are valid ordered profiles with $\pi_1=\pi_2=1$, $F_1(0)=F_1(1)^-=0.5$,
$F_1(1)=1$, $F_2(2)=0.5$, $F_2(3)=1$: all rank-by-rank
quantities coincide, and both backups are always available. The joint contents differ:
at $u=(0,2)$, Law A assigns $0.5$ and Law B assigns $0$.

Table~\ref{tab:twolaw-intuition} restates this in counts for two populations of
100 opportunities.

\begin{table}[htbp]
\centering
\caption{Identical rank-wise marginals, different joint rate. Counts are out
of 100 opportunities.}
\label{tab:twolaw-intuition}
\begin{adjustbox}{max width=\textwidth}
\begin{tabular}{lccc}
\toprule
& Opportunities & First backup & Second backup \\
\midrule
Population A, group 1 & 50 & 0 & 2 \\
Population A, group 2 & 50 & 1 & 3 \\
Population B, group 1 & 50 & 0 & 3 \\
Population B, group 2 & 50 & 1 & 2 \\
\midrule
First-backup marginal (both populations) & \multicolumn{3}{l}{50 at deterioration 0, 50 at deterioration 1} \\
Second-backup marginal (both populations) & \multicolumn{3}{l}{50 at deterioration 2, 50 at deterioration 3} \\
\bottomrule
\end{tabular}
\end{adjustbox}
\end{table}
Asking whether the first backup is within tolerance 0 and the second
backup within tolerance 2 on the same opportunity: population A returns a
joint rate of $0.5$ (group 1); population B returns $0$, since the
opportunities with a first backup at 0 have a second backup at 3, and the
opportunities with a second backup at 2 have a first backup at 1. With
$w=(1,1)$ and target content $p=0.5$, the minimum weighted tolerance is
$(0,2)$ at cost $2$ under Law A and $(0,3)$ at cost $3$ under Law B. Both
populations are exact, not estimated, so this is not sampling noise, and no
procedure that looks at each rank separately can tell A from B. Because each profile records
all ranks of one opportunity together, $C(u)$ is identified without a copula or any other
model of dependence between ranks. Dependence between opportunities is a separate issue for
inference (Supplementary
Appendix~\ref{app:f6}--\ref{app:f9}). The example is an instance of a general
fact about ordered random variables \citep{ArnoldMolchanovZiegel2020} and is not new.

\subsection{The joint threshold content and its decision}

For an ordered finite threshold vector $u=(u_1,\dots,u_K)$ with $0\le
u_1\le\dots\le u_K\le\Delta$, define joint content directly by
\begin{equation}
C(u) = \Pr\{X_1\le u_1,\dots,X_K\le u_K\}.
\end{equation}
For finite $u$, this is the probability that every required backup rank is
available and lies within its corresponding deterioration threshold.

The restriction to ordered threshold vectors is without loss of
generality. For an arbitrary threshold vector $t=(t_1,\ldots,t_K)\in
[0,\Delta]^K$, define $u_k=\min_{j\ge k}t_j$. Since $X_1\le\cdots\le X_K$ in every profile, $\{X_k\le t_k\ \forall k\}=\{X_k\le u_k\ \forall k\}$, so $t$
and $u$ have the same joint content, while $0\le u_1\le\cdots\le
u_K\le\Delta$ and $u_k\le t_k$ for every $k$. Because $\Psi_w(u)=w'u$
below has positive weights, $\Psi_w(u)\le\Psi_w(t)$: replacing any
unordered threshold by its ordered version preserves content and weakly
reduces cost, so nothing is lost by searching only over ordered vectors.

For target content $p$, let $\mathcal D$ be a finite grid of ordered threshold vectors. We
write $u\le v$ when every coordinate of $u$ is at most that of $v$. Two thresholds are
\emph{incomparable} when neither is below the other in this sense. The adequate thresholds are
\begin{equation}
\mathcal U_p = \{u\in\mathcal D : C(u)\ge p\}.
\end{equation}
Let $\Psi_w(u)=w'u$ for $w>0$. Define
\begin{equation}
V(p) =
\begin{cases}
\min_{u\in\mathcal U_p}\Psi_w(u), & \mathcal U_p\ne\varnothing,\\
+\infty, & \mathcal U_p=\varnothing.
\end{cases}
\end{equation}
We call $w'u$ a cost only as shorthand for this weighted tolerance criterion:
it is not welfare, utility, surplus, or an equilibrium loss. The minimizer need not be
unique.

The vector $u$ says how much worse than the best response the operator is willing to accept at
each backup rank. The weights $w$ express how the operator values tolerance at different
ranks: a venue may weight the first backup more heavily than deeper ones, while equal weights
treat a basis point at any rank alike. They are chosen in advance and are not estimated.

Three outcomes should not be confused. $X_k=+\infty$ means that a backup is absent on one
opportunity. $V(p)=+\infty$ means that no threshold in $\mathcal D$ is adequate in the
population. A \emph{refusal}, introduced below, means that the sample does not support
certifying any threshold, and implies neither of the other two.

There are also two probability levels. The target $p$ is a fraction of opportunities: a
threshold is adequate if at least this fraction meets it. The level $\alpha$ bounds the
probability, over samples, of certifying a threshold that is not adequate.

\textbf{When availability is too low.} For finite $u$, the event defining
$C(u)$ is contained in $\{X_K\le u_K\}$, so
\begin{equation}
\sup_{\text{finite } u} C(u) \le \pi_K.
\end{equation}
Any target $p>\pi_K$ is impossible because the deepest required backup is not
available often enough: widening the
tolerances cannot help. Complete profiles identify
$C(u)$, and therefore $\mathcal U_p$, its Pareto boundary, and $V(p)$
(Proposition~\ref{prop:idfeas} in Supplementary Appendix~\ref{app:theory-supp}
covers all cases, including
$p=\pi_K$). What remains is statistical: to choose a
sequence of nested candidate thresholds and to certify one of them from an independent sample.

\section{Exact calibration on a nested chain}
\label{sec:calibration}
\label{sec:estimation}

\subsection{Restriction to nested chains}
\label{sec:restriction}

We test candidate thresholds along a \emph{nested chain}
$\Gamma=(\gamma_0,\ldots,\gamma_L)\subset\mathcal D$, in which each threshold is below the next.
Every chain starts at the smallest threshold $\gamma_0=u_{\min}$ and ends at the largest,
$\gamma_L=\Delta\mathbf 1$, which we call the \emph{cap}. Any threshold $u\in\mathcal D$ lies on
some chain, for example $(u_{\min},u,\Delta\mathbf 1)$, so the cheapest adequate threshold is
never excluded.
The restriction therefore costs nothing at the population level. In finite
samples it can: testing orders that are not nested are also valid and can have
lower expected cost (Remark~\ref{rem:nonnested}). We study nested chains because
their expected cost can be minimized exactly by dynamic programming over single thresholds.

\subsection{Certifying a threshold on the chain}
\label{sec:pathcal}

We assume two independent samples of iid profiles from the same population. The training
sample may be used to build the chain. The calibration sample decides whether a threshold on
the chain can be certified, and which one. The auction data of Section~\ref{sec:application}
need not satisfy these assumptions. In this section it matters only that the chain
$\Gamma_T=(\gamma_0,\ldots,\gamma_L)$ is nested, ends at the cap, and is \emph{training-based}:
it depends on the training sample alone, or on no data at all.

Because the chain is nested, each calibration profile can be summarized by the position of the
first threshold that contains it,
\begin{equation}
S_i=\min\{j\in\{0,\ldots,L\}:X_i\le\gamma_j\},
\qquad \min\varnothing=+\infty.
\label{eq:entryscore}
\end{equation}
With calibration size $m$, define the \emph{critical count}
\begin{equation}
r_\alpha=\min\left\{r\in\{1,\ldots,m+1\}:
\Pr\{\operatorname{Bin}(m,p)\ge r\}\le\alpha\right\}.
\end{equation}
This is the smallest number of successes that a one-sided binomial test of level $\alpha$
requires. Writing $S_{(r_\alpha)}$ for the $r_\alpha$-th smallest score, the procedure
returns
\begin{equation}
\widehat U=
\begin{cases}
\mathrm{refuse}, & r_\alpha=m+1,\\
\gamma_{S_{(r_\alpha)}}, & r_\alpha\le m\text{ and }S_{(r_\alpha)}<+\infty,\\
\mathrm{refuse}, & r_\alpha\le m\text{ and }S_{(r_\alpha)}=+\infty.
\end{cases}
\label{eq:outputmap}
\end{equation}
When it returns $\mathrm{refuse}$, it certifies nothing. It does not claim that no adequate
threshold exists.

\textbf{The rule is a fixed-sequence test.} For each threshold on the chain
consider the null hypothesis $H_j:C(\gamma_j)<p$ and the exact binomial test
that rejects when at least $r_\alpha$ calibration profiles satisfy
$X_i\le\gamma_j$. Each test has level $\alpha$. The rule in
Equation~\eqref{eq:outputmap} starts at the cap $\gamma_L$, moves down the
chain, stops at the first non-rejection, and reports the last rejected
threshold; it refuses if the cap itself is not rejected. That such a
sequence needs no multiplicity adjustment is known for any order fixed in
advance \citep[Theorem~1]{HsuBerger1999}, and its use for calibration is
part of Learn-then-Test \citep{AngelopoulosEtAl2025}. Along a nested chain
the null hypotheses are themselves nested, so every intersection of them
equals the one at its widest threshold, which is tested first
\citep[pp.~469--470, for nested parameter sets]{HsuBerger1999}. The next
theorem restates this result for a chain fixed by independent training data.

The order-statistic form of the rule comes from nonparametric tolerance limits
and learned nested-family calibration
\citep{Vovk2013,GuptaKuchibhotlaRamdas2022,HongHuangLam2021}.

\begin{theorem}[Exact finite-sample guarantee along a nested chain]
\label{thm:falsecert}
Let $\Gamma_T$ be any training-based nested chain ending at the cap, and let the calibration
profiles be iid from the target law and independent of the training sample. Then the output
$\widehat U$ of Equation~\eqref{eq:outputmap} satisfies
\begin{equation}
\Pr\{\widehat U\in\mathcal D\setminus\mathcal U_p\}\le\alpha,
\qquad\text{equivalently}\qquad
\Pr\{\widehat U\ne\mathrm{refuse},\ C(\widehat U)<p\}\le\alpha.
\end{equation}
\end{theorem}

``Exact'' means that the inequality holds at every sample size and for every distribution. It is
not an equality, and ties in the data can make it conservative. The proof conditions on the
training sample, so the same bound holds for every training-based chain: a fixed staircase, a
chain built by a heuristic, or the optimal chains of
Sections~\ref{sec:objective}--\ref{sec:asymptotics}.

The bound concerns the joint event of certifying a threshold and being wrong. A refusal is not
an error in this sense and is not charged a cost here. Nor is the bound conditional on
certification: given that a threshold is certified, the error probability is the joint
probability divided by the probability of certifying, and it can exceed $\alpha$ when
certification is rare, as in some designs of Section~\ref{sec:fullsample}. The probability of
refusal is the same for every chain, because the procedure refuses exactly when fewer than
$r_\alpha$ calibration profiles lie within the cap. The order-statistic calibration follows
classical nonparametric tolerance limits; \citet[\S3 and Appendix
A]{Vovk2013} gives the binomial-tail formulation and its relation to
training-conditional probably-approximately-correct (PAC)-type tolerance guarantees. The proof is given in
Supplementary Appendix~\ref{app:d2}.

Theorem~\ref{thm:falsecert} is not a contribution of this paper. Its role is to show that validity
cannot be used to choose among nested chains: a poor chain is certified exactly as validly as a
good one, however expensive the threshold it returns. The chains do differ in expected cost. The
certified threshold depends on the calibration sample and is therefore random, and its expected
cost can be computed exactly from the chain and $C$. The next section uses this cost to choose
the chain.

\section{Choosing the cheapest nested chain}
\label{sec:objective}

\subsection{Expected cost of the certified threshold}

Fix a nested chain $\Gamma=(\gamma_0,\ldots,\gamma_L)$ ending at the cap,
and write $c_j=\Psi_w(\gamma_j)$, $F_j=C(\gamma_j)$, a joint content and not
the marginal $F_k$ of rank $k$. Let $J$ be the position on
the chain of the threshold returned by Equation~\eqref{eq:outputmap}, with $J=\infty$ for a
refusal. Because the chain is
nested, the event $\{S_i\le j\}$ in Equation~\eqref{eq:entryscore}
coincides exactly with $\{X_i\le\gamma_j\}$, so $\#\{i:S_i\le j\}\sim
\mathrm{Bin}(m,F_j)$ exactly, and writing $G_{m,r}(c)=\Pr\{\mathrm{Bin}(m,c)
\ge r\}$,
\begin{equation}
\Pr(J\le j) = G_{m,r}(F_j),
\qquad
\Pr(J=j) = G_{m,r}(F_j)-G_{m,r}(F_{j-1}),
\label{eq:jdist}
\end{equation}
with $G_{m,r}(F_{-1}):=0$; this holds whether or not content is strictly
increasing along the chain. Every chain ends at the cap, so $F_L=C(\Delta\mathbf1)=:c_D$ and the
probability of certifying some threshold, $\Pr(J\le L)=G_{m,r}(c_D)$, are the same for all
chains.

Define the \emph{calibrated expected cost} of a chain as
\begin{equation}
\mathcal L_{m,r}(\Gamma;C) \;=\; \mathbb E\big[\Psi_w(\widehat
U)\,\mathbf 1\{\widehat U\ne\mathrm{refuse}\}\big]
\;=\; \sum_{j=0}^{L} c_j\,\Pr(J=j),
\label{eq:calobj}
\end{equation}
which charges nothing for a refusal. It equals the probability of certifying times the expected
cost given certification. Since that probability is the same for all chains, minimizing
$\mathcal L_{m,r}$ is equivalent to minimizing the expected cost given certification, provided
certification is possible. If it is impossible, for example when $r_\alpha=m+1$, then
$\mathcal L_{m,r}=0$ for every chain and all chains tie.

\textbf{The cost of refusal.} Suppose instead that a refusal costs $c_{\mathrm{ref}}\ge0$,
in the same units as $\Psi_w$. The \emph{unconditional cost} of a
chain calibrated with $m$ profiles is then
\begin{equation}
\mathcal L_{m,r}(\Gamma;C)+c_{\mathrm{ref}}\{1-G_{m,r}(c_D)\}
=\Pr(\text{certify})\,\mathbb E[\Psi_w(\widehat U)\mid\text{certify}]
+c_{\mathrm{ref}}\Pr(\text{refuse}),
\label{eq:opcost}
\end{equation}
where the middle expectation is read as zero contribution when certification
is impossible. Every nested chain ends at the same cap, so at a given
calibration size $\Pr(\text{certify})=G_{m,r}(c_D)$ is the same for all of
them. The second term is then a constant, and the cheapest chain does not
depend on $c_{\mathrm{ref}}$. This changes when procedures use different
calibration sizes, because they then certify with different probabilities, and
$c_{\mathrm{ref}}$ can decide between them (Section~\ref{sec:fullsample}). We do
not assign it a value: it depends on what the operator does after a refusal. A
low error rate also does not make certified outputs reliable when
certification is rare, since the guarantee of Theorem~\ref{thm:falsecert} is
not conditional on certification.

\subsection{An exact edge-additive representation}

For a general fixed-sequence test, the expected gain is a sum over steps of the
gain at that step times the probability that this test and \emph{all earlier
tests} reject \citep[Equation~(2) and Section~2.5]{ZhangWangTroendle2015}. The gain
here is the reduction in cost, and the sum is additive over steps for any order. In
general, however, each term depends on the whole set of thresholds tested so far. On a
nested chain a rejection at $\gamma_j$ implies rejection at every wider threshold
already tested. The set is then summarized by its last element, and the joint
probability is the single binomial tail $G_{m,r}(F_j)$ of
Equation~\eqref{eq:jdist}. This makes the objective additive over \emph{pairs of
thresholds}. Expected values of this binomial form are known for one given nested family
\citep[Theorem~1]{DhillonDeligiannidisRainforth2024}; we use the form to choose the
chain.

Abel summation applied to the telescoping sum in
Equation~\eqref{eq:calobj} gives
\begin{equation}
\mathcal L_{m,r}(\Gamma;C) \;=\; c_L\,G_{m,r}(F_L) \;-\;
\sum_{j=0}^{L-1}(c_{j+1}-c_j)\,G_{m,r}(F_j).
\label{eq:sumbyparts}
\end{equation}
Since $c_L=\Psi_w(\Delta\mathbf1)$ and $F_L=c_D$ are the same for every
chain, the first term is a chain-independent constant, so
\begin{equation}
\arg\min_\Gamma \mathcal L_{m,r}(\Gamma;C)
\;=\; \arg\max_\Gamma \sum_{(u,v)\in\Gamma} R_C(u,v),
\qquad
R_C(u,v) := [\Psi_w(v)-\Psi_w(u)]\,G_{m,r}(C(u)).
\label{eq:edgereward}
\end{equation}
We call $R_C(u,v)$ the \emph{edge reward} of moving from $u$ to $v$. It depends only on these two
thresholds, not on the rest of the chain. View the thresholds as the nodes of a directed
acyclic graph with an edge from $u$ to $v$ whenever $u\le v$ and $u\ne v$. A nested chain is a
path in this graph from $u_{\min}$ to $\Delta\mathbf 1$, and its total reward is the sum of the
weights $R_C(u,v)$ on its edges.

\begin{theorem}[Calibrated-cost minimization is a maximum-weight-chain problem]
\label{thm:maxweightchain}
Under the assumptions of Theorem~\ref{thm:falsecert}, a optimal
chain
\begin{equation}
\Gamma^\star_{m,r}(C) \;\in\; \arg\min_{\Gamma}\ \mathcal L_{m,r}(\Gamma;C)
\end{equation}
over the set of nested chains on $\mathcal D$ from $u_{\min}$ to the cap coincides
exactly with a maximum-weight path from $u_{\min}$ to $\Delta\mathbf 1$ in
this graph, with edge weights $R_C(u,v)$. The minimizer need not be unique
(Remark~\ref{rem:nonunique}); $\Gamma^\star_{m,r}(C)$ denotes one minimizer, chosen by a fixed
tie-breaking rule where a single one is needed.
\end{theorem}

\begin{figure}[htbp]
\centering
\begin{tikzpicture}[x=1.05cm,y=1.05cm,>=latex,font=\small]
\fill[gray!12] (0,0) -- (0,3) -- (3,3) -- cycle;
\draw[gray!60,thin] (0,0) -- (3,3);
\foreach \x in {0,1,2,3}{
  \foreach \y in {0,1,2,3}{
    \ifnum\y<\x\relax\else
      \fill[gray!55] (\x,\y) circle (1.6pt);
    \fi
  }
}
\node[circle,fill=black,inner sep=1.4pt,label=below:{$u_{\min}$}] (umin) at (0,0) {};
\node[circle,fill=black,inner sep=1.4pt,label=above:{$\Delta\mathbf 1$}] (cap) at (3,3) {};
\node[circle,fill=blue!70!black,inner sep=1.6pt,label=below left:{$u$}] (u) at (1,3) {};
\node[circle,fill=orange!85!black,inner sep=1.6pt,label=below right:{$v$}] (v) at (2,2) {};
\draw[-{Latex[length=2.2mm]},thick,blue!60!black]
  (umin) -- (0,1) -- (1,1) -- (1,2) -- (2,2) -- (2,3) -- (cap);
\node[blue!60!black,align=left,anchor=west] at (1.9,0.45) {maximal nested\\chain $\Gamma$ (through $v$)};
\draw[dashed,gray!50!black] (umin) -- (u);
\draw[dashed,gray!50!black] (u) to[bend left=25] (cap);
\node[gray!30!black,align=right,anchor=east] at (-0.15,1.9) {$u,v$\\incomparable};
\end{tikzpicture}
\caption[]{The threshold grid for $K=2$, drawn with $u_1$ horizontal and
$u_2$ vertical. Shaded points form the grid $\mathcal D$, the points with $0\le u_1\le u_2\le\Delta$ (on or above the diagonal);
$u=(1,3)$ and $v=(2,2)$ are incomparable (neither $u\le v$ nor $v\le u$
coordinatewise) and so cannot both lie on one nested chain, though each is
separately comparable to $u_{\min}$ and the cap. The solid staircase
$(0,0)\to(0,1)\to(1,1)\to(1,2)\to(2,2)\to(2,3)\to(3,3)$ is one maximal nested chain. Each step raises one coordinate by one grid step, and the chain
passes through $v$ but not $u$. Up to a constant, its expected cost is minus the sum of the edge
rewards $R_C(a,b)$ over consecutive pairs $(a,b)$ on the chain (Equation~\eqref{eq:sumbyparts}).}
\label{fig:poset}
\end{figure}
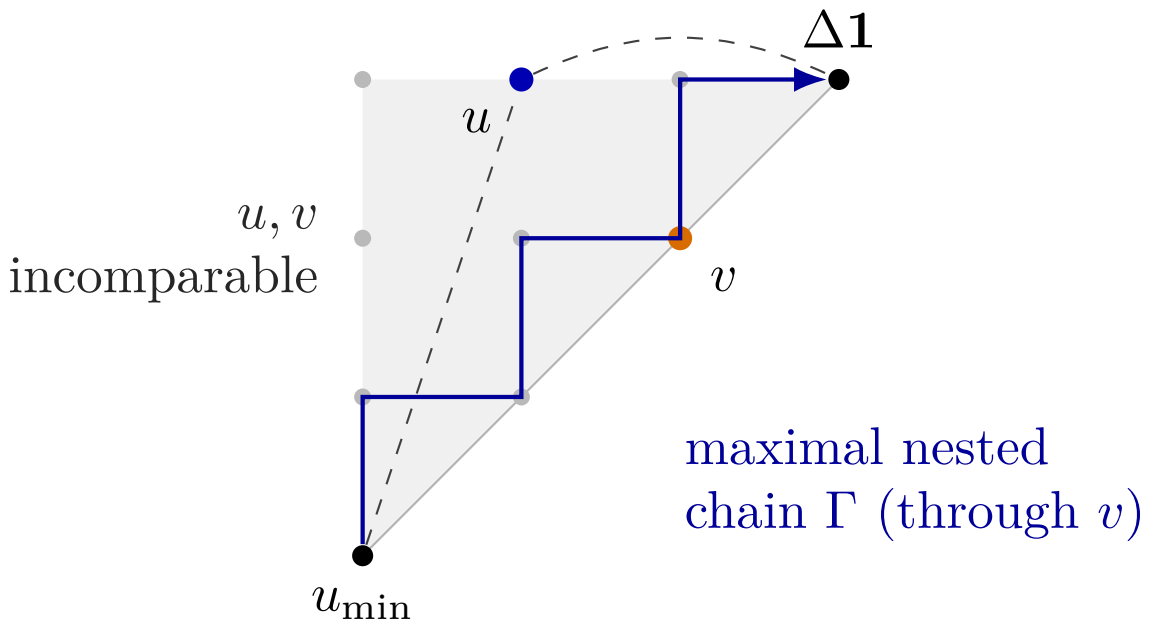

\begin{remark}[The optimal chain need not be unique]
\label{rem:nonunique}
Let $K=2$, $\Delta=3$ and
$w=(1,1)$, and let $X=(1,2)$ with probability $\tfrac12$ and $X=(1,3)$ and
$X=(2,2)$ with probability $\tfrac14$ each. Then $C(1,2)=\tfrac12$,
$C(1,3)=C(2,2)=\tfrac34$ and $C(2,3)=1$. The points $u=(1,3)$ and $v=(2,2)$ of
Figure~\ref{fig:poset} are incomparable and have the same cost, $4$. The two
maximal chains $(0,0),(0,1),(1,1),(1,2),\cdot,(2,3),(3,3)$ that pass through $u$
and through $v$ have the same content at every step, and at each cost level this is
the largest content of any threshold with that cost. Both are therefore optimal for
every $m$ and $r$, and the minimizer is not unique. Equal cost and equal content of two incomparable points are not enough by
themselves, because the points before and after them on a chain also matter.
\end{remark}

\begin{remark}[Orders that are not nested]
\label{rem:nonnested}
Theorem~\ref{thm:maxweightchain} is optimal among nested chains, not among
all testing orders. Nesting is our restriction; error control does not need
it. Consider an arbitrary fixed order of thresholds starting at the cap,
tested at level $\alpha$ until the first non-rejection, and report the
cheapest rejected threshold. A false certification requires rejecting some
true null hypothesis. The first true null hypothesis in the order is tested
at level $\alpha$, so the probability is again at most $\alpha$. Since both
procedures start with the same test at the cap, they also certify in exactly
the same samples.

The cost can be lower. Let $K=2$, $\Delta=4$, $w=(1,1)$, $p=0.75$,
$\alpha=0.05$ and $m=100$, so $r_\alpha=83$. Let $X=(0,0)$ with probability
$0.70$, $(0,4)$ with probability $0.19$, $(1,1)$ with probability $0.10$, and
let no backup exist otherwise. Then $C(0,4)=0.89$ and $C(1,1)=0.80$, and these
two thresholds are incomparable, so no nested chain contains both. The best
nested chain has expected cost $4.016$. Testing $(4,4)$, $(1,4)$, $(0,4)$,
$(1,1)$ in this order has expected cost $3.499$. Its cost involves the joint
probability that $(0,4)$ and $(1,1)$ are both rejected, $0.263$, which is not
a binomial tail; this is the term that nesting removes. We do not know how
large the difference is in the designs of Section~\ref{sec:simulation}.
\end{remark}

\begin{remark}[Why nested orders]
\label{rem:whynested}
Nesting is not an arbitrary restriction. Let $K=2$ and $r<m$, and let $A$ be the set of
thresholds tested up to some step. The probability that all tests in $A$ reject equals
$G_{m,r}(C(b))$ for one fixed threshold $b$ and every law $C$ if and only if $A$ has a
smallest element (Supplementary Appendix~\ref{app:d6}). An order with this property
at every step is a nested chain, apart from tests whose rejection is already implied and
which do not change the output. Under these conditions, and up to such redundant tests,
nested orders are therefore exactly those for which each step involves a single binomial tail whatever the population is.

General orders can be optimized too, by a dynamic program whose states are the sets of
minimal elements of the thresholds tested so far. For $K=2$ there are
$2^{\Delta+1}-1$ such sets, about $2.2\times10^{12}$ for $\Delta=40$, and each needs a
joint rejection probability. A nested chain needs $861$ thresholds and one binomial
tail for each. What nesting provides is tractability; Proposition~\ref{prop:price}
gives its price in large samples.
\end{remark}

The notation $\Gamma^\star_{m,r}(C)$ records that the optimal chain depends on the calibration
size and on $p$ and $\alpha$ as well as on the population. The proof of
Theorem~\ref{thm:maxweightchain} is in Supplementary Appendix~\ref{app:d6}.

\textbf{The optimal chain may use the permitted error.} Every chain in the minimization satisfies
the error bound of Theorem~\ref{thm:falsecert}. The optimal chain may therefore pass through
cheap thresholds with content slightly below $p$, and so use part of the permitted error
probability $\alpha$. A smaller $\alpha$ leaves less room for this. An objective that also
penalized errors within the bound would define a different problem, which we do not study.

\begin{proposition}[Adding intermediate thresholds never hurts]
\label{prop:saturation}
For $u\le z\le v$ coordinatewise,
\begin{equation}
R_C(u,z)+R_C(z,v)-R_C(u,v) \;=\; [\Psi_w(v)-\Psi_w(z)]\,
\big[G_{m,r}(C(z))-G_{m,r}(C(u))\big] \;\ge\; 0,
\end{equation}
so inserting an intermediate threshold into a chain never lowers its total reward. An optimal
chain can therefore always be taken \emph{maximal}, meaning that no further threshold can be
inserted. On the integer grid a maximal chain raises one coordinate by one grid step at a time.
\end{proposition}

Both bracketed factors are non-negative because $\Psi_w$, $C$, and
$G_{m,r}$ are each non-decreasing (Supplementary Appendix~\ref{app:d6}
gives the full argument). Proposition~\ref{prop:saturation} reduces the search to steps between neighboring thresholds, which the
standard dynamic program for a longest path in a directed acyclic graph handles directly.

\textbf{Computational complexity.} On the ordered integer grid
$\mathcal D=\{0\le u_1\le\cdots\le u_K\le\Delta\}$, $|\mathcal
D|=\binom{\Delta+K}{K}$. Each node has at most $K$ outgoing edges in a maximal chain, one for each coordinate that can be
raised by a grid step. Given a table of $C(u)$ or of its estimate on $\mathcal D$, the dynamic
program takes $O(K|\mathcal D|)$ time and $O(|\mathcal D|)$ memory. For $K=2$ and $\Delta=40$,
$|\mathcal D|=\binom{42}{2}=861$. The number of thresholds grows combinatorially in $K$, so the
method is practical only for small $K$. The time needed to estimate $C$ is not included.

\FloatBarrier

\section{Large samples and learned chains}
\label{sec:asymptotics}

\textbf{Roadmap.} Theorem~\ref{thm:maxweightchain} is exact at every
sample size and does not depend on this section. The results here describe how its objective, and
a chain learned from data, behave as samples grow. The grid $\mathcal D$ stays fixed throughout.
\begin{enumerate}
\item[(A)] \emph{Known population} (Sections~\ref{sec:unifiedlimit}--\ref{sec:fixedlaw}). $C$ is
known and only the calibration size $m$ grows. Nothing is estimated.
\item[(B)] \emph{Learned chain, contents away from the target}
(Theorem~\ref{thm:separatedregime}). $C$ is estimated from $n_T$ training profiles, and every
threshold has content at a fixed distance from $p$. The excess cost of the learned chain vanishes
as $m,n_T\to\infty$, at any relative rates.
\item[(C)] \emph{Learned chain, contents close to the target}
(Theorem~\ref{thm:localrandomchain} in Appendix~\ref{app:d8}). Some contents approach $p$ at rate
$m^{-1/2}$ and $m/n_T\to\lambda$, so training error and calibration error are of the same order.
The excess cost need not vanish.
\end{enumerate}

\subsection{The limit for a known population}
\label{sec:unifiedlimit}

As the calibration sample grows, the edge reward $R_C(u,v)$ depends on $m$
and $r$ only through $G_{m,r}(C(u))$, so it is enough to know how $G_{m,r}$ behaves along the chain. One
theorem covers all cases, whether or not some threshold is adequate.

Fix the finite grid $\mathcal D$ and let the content function depend on $m$. Consider content functions $C_m:\mathcal D\to[0,1]$ such that, for every
$u\in\mathcal D$,
\begin{equation}
\sqrt m\,[C_m(u)-p] \;\longrightarrow\; h(u) \in [-\infty,+\infty].
\end{equation}
The ordinary case of a fixed population, $C_m\equiv C$, corresponds to $h(u)=-\infty$ if $C(u)<p$,
$h(u)=0$ if $C(u)=p$ exactly, $h(u)=+\infty$ if $C(u)>p$; finite nonzero $h(u)$ describes contents that approach
$p$ as $m$ grows. Define the
transition function
\begin{equation}
g_\alpha(h) \;=\; \Phi\!\left(\frac{h}{\sqrt{p(1-p)}}-z_{1-\alpha}\right),
\qquad g_\alpha(-\infty):=0,\ \ g_\alpha(+\infty):=1,
\label{eq:galpha}
\end{equation}
so that $g_\alpha(0)=\Phi(-z_{1-\alpha})=\alpha$, and the limiting
edge reward $R_\infty(u,v) = [\Psi_w(v)-\Psi_w(u)]\,g_\alpha(h(u))$. The
limiting chain objective is Equation~\eqref{eq:sumbyparts} with
$G_{m,r}(\cdot)$ replaced by its limit $g_\alpha(h(\cdot))$:
\begin{equation}
\mathcal L_{\infty,h}(\Gamma) \;=\; c_\Delta\, g_\alpha(h(\Delta\mathbf 1))
\;-\; \sum_{(u,v)\in\Gamma} [\Psi_w(v)-\Psi_w(u)]\,g_\alpha(h(u)),
\label{eq:limitobj}
\end{equation}
with $c_\Delta:=\Psi_w(\Delta\mathbf 1)$ the cap cost;
so minimizing the limiting cost is again maximizing
$\sum_{(u,v)\in\Gamma}R_\infty(u,v)$.

\begin{theorem}[Limit of the expected cost for a known population]
\label{thm:chainlimit}
For every fixed nested chain $\Gamma$ on the fixed finite grid $\mathcal D$,
$G_{m,r_m}(C_m(\gamma_j))\to g_\alpha(h(\gamma_j))$ pointwise for every $j$,
so $\mathcal L_m(\Gamma;C_m)\to\mathcal L_{\infty,h}(\Gamma)$ pointwise.
Because $\mathcal D$ is fixed and finite, the set of nested chains on $\mathcal D$ is finite and does not change with $m$, so the
convergence is uniform:
\begin{equation}
\max_\Gamma\big|\mathcal L_m(\Gamma;C_m)-\mathcal L_{\infty,h}(\Gamma)\big|
\longrightarrow 0,
\qquad\text{hence}\qquad
\min_\Gamma\mathcal L_m(\Gamma;C_m) \longrightarrow
\min_\Gamma\mathcal L_{\infty,h}(\Gamma) =: L^\star_{\infty,h}.
\end{equation}
\end{theorem}

Here $C$ is known. Estimating it is the subject of Section~\ref{sec:pluginlearning}. The theorem
concerns the minimum cost. Whether the minimizing chain itself converges is a separate question,
which in general requires the limiting minimizer to be unique. The proof is given in
Supplementary Appendix~\ref{app:d6}.

\begin{figure}[htbp]
\centering
\begin{tikzpicture}[x=3.1cm,y=3.0cm]
\draw[->] (-1.65,0) -- (1.65,0) node[right] {$h$};
\draw[->] (0,0) -- (0,1.12) node[above] {$g_\alpha(h)$};
\draw[dashed,gray] (-1.65,1) -- (1.65,1);
\draw[dashed,gray] (0,0.05) -- (1.65,0.05) node[right,black] {$\alpha$};
\draw[dashed,gray] (0,0) -- (0,1);
\node[below] at (0,-0.02) {$0$};
\draw[very thick,blue!60!black] plot coordinates {
(-1.65,0.0000) (-1.40,0.0000) (-1.20,0.0000) (-1.00,0.0000) (-0.85,0.0002)
(-0.70,0.0006) (-0.55,0.0018) (-0.45,0.0036) (-0.35,0.0071) (-0.25,0.0131)
(-0.15,0.0232) (-0.08,0.0337) (0.00,0.0500) (0.08,0.0721) (0.15,0.0971)
(0.25,0.1429) (0.35,0.2014) (0.45,0.2724) (0.55,0.3539) (0.70,0.4887)
(0.85,0.6248) (1.00,0.7468) (1.20,0.8700) (1.40,0.9439) (1.65,0.9848)
};
\node[blue!60!black] at (-1.0,0.22) {$C(u)<p$};
\node[blue!60!black] at (0.50,0.85) {$C(u)>p$};
\fill[red!70!black] (0,0.05) circle (1.6pt);
\node[red!70!black,anchor=west] (bd) at (0.75,0.17) {$C(u)=p$: $g_\alpha(0)=\alpha$};
\draw[red!70!black,thin] (bd.west) -- (0.03,0.06);
\node[align=center] at (-1.05,0.95) {$h\to-\infty$:\\$g_\alpha\to0$};
\node[align=center] at (1.05,0.08) {\phantom{x}};
\end{tikzpicture}
\caption[]{The transition function $g_\alpha(h)$ (Equation~\eqref{eq:galpha}; drawn for
$\alpha=.05$, $p=.75$): the limiting probability of rejecting at a threshold with content
$p+h/\sqrt m$. Far from the target it is $0$ or $1$, so a large calibration sample settles
whether the threshold is adequate. At content exactly $p$ it equals $\alpha$. In between, the
test remains uncertain however large $m$ is, because the content moves toward $p$ as $m$ grows.}
\label{fig:galpha}
\end{figure}
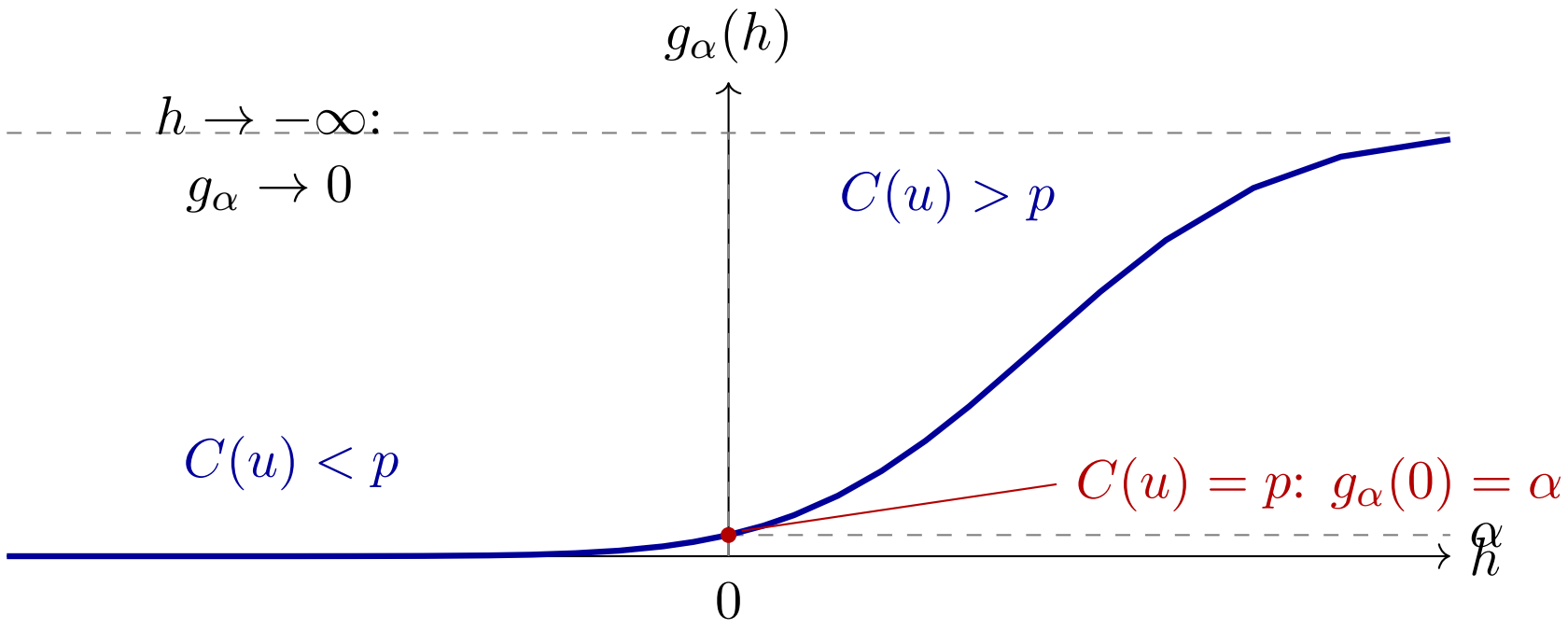
\FloatBarrier

\subsection{A fixed population and the cost of comparability}
\label{sec:fixedlaw}

Now let $C_m\equiv C$. Recall $V(p)=\min\{\Psi_w(u):C(u)\ge p\}$, and define
\begin{equation}
V(p+) \;=\; \min\{\Psi_w(u):C(u)>p\},
\qquad
W_p(u) \;=\; \min\{\Psi_w(v): v\ge u\text{ coordinatewise},\ C(v)>p\}
\end{equation}
for $u$ with $C(u)=p$. These are the cost of the cheapest threshold with content above
$p$, and of the cheapest such threshold that can follow $u$ on a nested chain.

\begin{corollary}[Limit for a fixed population]
\label{cor:fixedlaw}
Under Theorem~\ref{thm:chainlimit} with $C_m\equiv C$,
\begin{equation}
L^\star_\infty(p) \;=\;
\begin{cases}
0, & C(\Delta\mathbf1)<p, \\[4pt]
\alpha\,V(p), & C(\Delta\mathbf1)=p, \\[4pt]
\min\Big(V(p+),\ \min_{u:\,C(u)=p}\big[\alpha\Psi_w(u)+(1-\alpha)W_p(u)\big]\Big),
& C(\Delta\mathbf1)>p.
\end{cases}
\end{equation}
\end{corollary}

In the first case the cap itself is inadequate and the procedure refuses with probability tending
to one. In the second the cap has content exactly $p$. The procedure then certifies with
probability tending to $\alpha$, at cost $V(p)$. In the third case there are two options. The chain
can avoid thresholds with content exactly $p$ and pay $V(p+)$. Or it can pass through such a
threshold $u$, which is returned with probability tending to $\alpha$, and otherwise return the
cheapest adequate threshold that can follow $u$, at cost $W_p(u)$.

The choice between these options matters only for $K\ge2$, because the cheapest threshold with content above $p$ may
not be comparable with the cheapest one with content $p$. For $C(\Delta\mathbf1)>p$, define the
\emph{chain-compatibility gap}
\begin{equation}
\kappa_\alpha(p) \;=\; L^\star_\infty(p) \;-\;
\big[\alpha V(p) + (1-\alpha)V(p+)\big] \;\ge\;0.
\end{equation}
Let $J:=V(p+)-V(p)\ge0$ be the jump of the minimum cost at $p$. The gap is zero when $J=0$. When
$J>0$ it is zero if and only if some cheapest threshold with content exactly $p$ is comparable
with some cheapest threshold with content above $p$.

\begin{proposition}[Bound on the chain-compatibility gap]
\label{prop:kappabound}
Suppose $C(\Delta\mathbf1)>p$. With $J=V(p+)-V(p)\ge0$,
\begin{equation}
0\ \le\ \kappa_\alpha(p)\ \le\ \alpha J,
\end{equation}
and the upper bound is attained in an example
(Supplementary Appendix~\ref{app:d6} gives the proof and the example).
\end{proposition}

The gap also measures what the restriction to nested chains costs in large samples.
Consider all fixed testing orders of some or all of the thresholds in $\mathcal D$ that start at the cap,
stop at the first non-rejection and report the cheapest rejected threshold, as in
Remark~\ref{rem:nonnested}.

\begin{proposition}[The large-sample price of nesting]
\label{prop:price}
Fix the law and the grid. As $m\to\infty$, the smallest expected cost over nested chains
minus the smallest expected cost over all such orders converges to $\kappa_\alpha(p)$ if
$C(\Delta\mathbf 1)>p$, and to $0$ if $C(\Delta\mathbf 1)\le p$. In particular, it
converges to $0$ when no threshold in $\mathcal D$ has content exactly $p$.
\end{proposition}

The price is therefore at most $\alpha J$ by Proposition~\ref{prop:kappabound}. The proof is
in Supplementary Appendix~\ref{app:d6}. The result is asymptotic, for a fixed law. It
does not bound the price at a given $m$, and the example in Remark~\ref{rem:nonnested}, in
which no threshold has content exactly $p$, shows that it can be substantial.

With one backup, $K=1$, all thresholds are comparable and the gap is always zero. The proofs are in
Supplementary Appendix~\ref{app:d6}.

\subsection{Learning the chain from data}
\label{sec:pluginlearning}

In practice $C$ is unknown. Let $\widehat C_T$ be an estimate of $C$ from the training sample (for
example the empirical content $\widehat C_T(u)=n_T^{-1}\sum_{i\in
T}\mathbbm 1\{X_i\le u\}$), and replace $C$ by it in the edge rewards. The \emph{learned chain}
maximizes the estimated total reward:
\begin{equation}
\widehat R_T(u,v) = [\Psi_w(v)-\Psi_w(u)]\,G_{m,r}(\widehat C_T(u)),
\qquad
\widehat\Gamma_T \in \arg\max_{\Gamma}\ \sum_{(u,v)\in\Gamma}\widehat R_T(u,v),
\label{eq:pluginchain}
\end{equation}
computed by the same dynamic program. Ties are broken by a fixed rule, so $\widehat\Gamma_T$
depends on the training sample alone.

\begin{proposition}[Validity of the learned chain]
\label{prop:pluginchain}
$\widehat\Gamma_T$ is training-based, nested, and ends at the cap. If the calibration profiles are
iid from the target law and independent of the training sample, Theorem~\ref{thm:falsecert}
therefore applies to $\widehat\Gamma_T$.
\end{proposition}

Low cost is not automatic. We call the excess of the learned chain's expected cost over that of the
best nested chain its \emph{regret}. We give a bound and a consistency result, both proved in Supplementary Appendix~\ref{app:d7}.

\begin{proposition}[Regret bound]
\label{prop:pluginregret}
Let $\varepsilon_G=\max_{u\in\mathcal D}|G_{m,r}(\widehat C_T(u))-G_{m,r}(C(u))|$
and $c_{\mathrm{range}}=\Psi_w(\Delta\mathbf 1)-\Psi_w(u_{\min})$. Then
\begin{equation}
0\ \le\ \mathcal L_{m,r}(\widehat\Gamma_T;C)-\mathcal L_{m,r}(\Gamma^\star_{m,r}(C);C)
\ \le\ 2\,c_{\mathrm{range}}\,\varepsilon_G.
\end{equation}
\end{proposition}

A simple bound on $\varepsilon_G$ from Hoeffding's inequality does not vanish when $m$ and $n_T$ grow
at the same rate, because $G_{m,r}$ becomes steeper near $p$ as fast as $\widehat C_T$ becomes more
accurate (Supplementary Appendix~\ref{app:d7}). A finer argument shows that the regret itself does
vanish when no threshold has content exactly $p$.

\begin{theorem}[Consistency when no content equals the target]
\label{thm:separatedregime}
Let $\widehat C_T$ be the empirical content of $n_T$ iid training profiles, and
suppose $\delta:=\min_{u\in\mathcal D}|C(u)-p|>0$ (a fixed, finite grid
with no grid point at content exactly $p$). Then, as $m,n_T\to\infty$
at any relative rates,
$\mathcal L_{m,r}(\widehat\Gamma_T;C)-\mathcal L_{m,r}(\Gamma^\star_{m,r}(C);C)
\to0$ in probability.
\end{theorem}

Away from the calibration target, and on an event whose probability tends to one as
$n_T\to\infty$, both $G_{m,r}(C(u))$ and
$G_{m,r}(\widehat C_T(u))$ converge to the same limiting value ($0$ or
$1$) exponentially fast in $m$, so the regret vanishes. The same argument shows that the learned
chain belongs, with probability tending to one, to the set of chains that
are optimal in the limit; it does not identify a single chain, because that
set usually has many members (Supplementary Appendix~\ref{app:d7}).

The regret bound of Proposition~\ref{prop:pluginregret} is therefore, in large samples,
sensitive mainly to thresholds in the \emph{transition band} $\mathcal B_m=\{u\in\mathcal
D:|C(u)-p|\lesssim1/\sqrt m\}$. This is a property of the bound. A chain can lie
mostly in the band and still be learned without loss, as one simulation design shows
(Appendix~\ref{app:e12b}).

\subsection{Limits of learning near the target}
\label{sec:localchainlimit}

Theorem~\ref{thm:separatedregime} excludes thresholds whose content equals
$p$. The exclusion matters. When several thresholds have content within
$O(m^{-1/2})$ of $p$, training errors can change their estimated edge rewards
by an amount that does not vanish, and the learned chain can change even in
large samples. Theorem~\ref{thm:localrandomchain} in
Appendix~\ref{app:d8} gives the limiting regret in this case, in terms of
classes of chains that earn the same limiting reward. The limit is zero for
some sequences of designs and positive for others:
Example~\ref{ex:persistent} has limiting mean regret $0.0548$. The learned chain is therefore not guaranteed to become optimal as samples grow.

These results are asymptotic and give no finite-sample rate. They
do not explain the finite-sample results of Section~\ref{sec:simulation}.

\section{Simulation}
\label{sec:simulation}

We use 12 simulation designs, two sample sizes ($n=400$ and $1600$) and 400 replications in each
case. All procedures are applied to the same simulated samples, so comparisons are paired. The true
$C$ is known in every design. The target is $p=0.75$ with $\alpha=0.05$, $\Delta=40$ and $w=(1,1)$.
The designs, sample sizes and random seeds were fixed before the final simulation run and were not
changed for the comparisons below.

Three questions are asked. Do the procedures keep the error rate below $\alpha$?
Holding the sample split fixed, how close do learned chains come to the best
nested chain? And does learning pay once a fixed chain is allowed to use the
whole sample?

\subsection{Designs and procedures}
\label{sec:commonfamily}

The designs fall into four groups. Names used in the tables are in italics.
\begin{itemize}
\item \emph{Ordinary designs.} Four designs in which adequate thresholds are easy to certify. The
increments between ranks have a \emph{light} or a \emph{heavy tail}, and the first and second
increments are either \emph{independent} or mostly equal (\emph{shared}).
\item \emph{Special designs.} In \emph{crossing path}, a cheap threshold with low content is
incomparable with the best one. \emph{Same-marginal A} and \emph{B} are the two laws of
Section~\ref{sec:marginalnonid}, with equal marginals and different joint content.
\item \emph{Designs close to the target.} The content of the cap is slightly above $p$
(\emph{near target}), equal to $p$ (\emph{exactly at target}) or slightly below $p$
(\emph{just below target}).
\item \emph{Designs in which certification should fail.} The second backup is available too rarely
(\emph{too few backups}), or responses are too far apart for the cap (\emph{cap too low}).
\end{itemize}

Eight of the designs share one generator. Let
$J\in\{0,1,2\}$ be the number of backup ranks, with
\begin{equation}
\Pr(J=0)=1-\pi_1,\qquad
\Pr(J=1)=\pi_1-\pi_2,\qquad
\Pr(J=2)=\pi_2.
\end{equation}
The profile is $(+\infty,+\infty)$ when $J=0$, $(G_1,+\infty)$ when $J=1$, and
$(G_1,G_1+G_2)$ when $J=2$. The increment survival function is
$S_s(k)=\exp(-k/s)$ in the light family and $S_s(k)=(1+k/s)^{-1.3}$ in the heavy
family. Conditional on $J=2$,
\begin{equation}
\Pr(G_1=a,G_2=b)=(1-\rho)p_a p_b+\rho p_a\mathbbm{1}\{a=b\},
\end{equation}
where $p_a=\Pr(G=a)$; $\rho=0$ gives independent increments and $\rho>0$ a shared
draw. Conditional on $J=1$, $G_1$ uses the same tail family at scale $3s$. Only the near-target design changes with $n$, through
$\pi_2(n)=p+0.75/\sqrt n$. The other four designs (crossing path, same-marginal A and B, exactly at
target) are discrete laws. All parameters and calibration constants are in Appendix~\ref{app:sim}
(Tables~\ref{tab:dgp-panel-a} and~\ref{tab:dgp-panel-b}).

The procedures are as follows.
\begin{itemize}
\item \textbf{Learned chain}: $\widehat\Gamma_T$ of Equation~\eqref{eq:pluginchain}, trained on
$n/2$ profiles and calibrated on the other $n/2$.
\item \textbf{Fixed staircase}: $P_t=(\lfloor t/2\rfloor,\lceil t/2\rceil)$, which raises the two
tolerances in turn and uses no data. The \emph{half-sample} version is calibrated on the same $n/2$
profiles as the learned chain. The \emph{full-sample} version is calibrated on all $n$.
\item \textbf{Running-maximum and filtered chains}: two simpler ways to learn a chain.
Both go through the thresholds from cheap to expensive and keep those whose estimated content
exceeds all earlier ones. The filtered version first drops thresholds with low estimated content
(Appendix~\ref{app:m2l-supp}).
\item \textbf{Best nested chain}: $\Gamma^\star_{m,r}(C)$. It uses the true $C$ and is a reference,
not a procedure.
\end{itemize}
Theorem~\ref{thm:falsecert} covers all of them, each at its own calibration
size. The staircase does not depend on the data, so it can be calibrated on the whole sample. The learned chain cannot be recalibrated on the whole sample, because
it depends on the training half.

\subsection{Validity}
\label{sec:validitysim}

\begin{figure}[!htbp]
\centering
\includegraphics[width=0.78\textwidth,keepaspectratio]{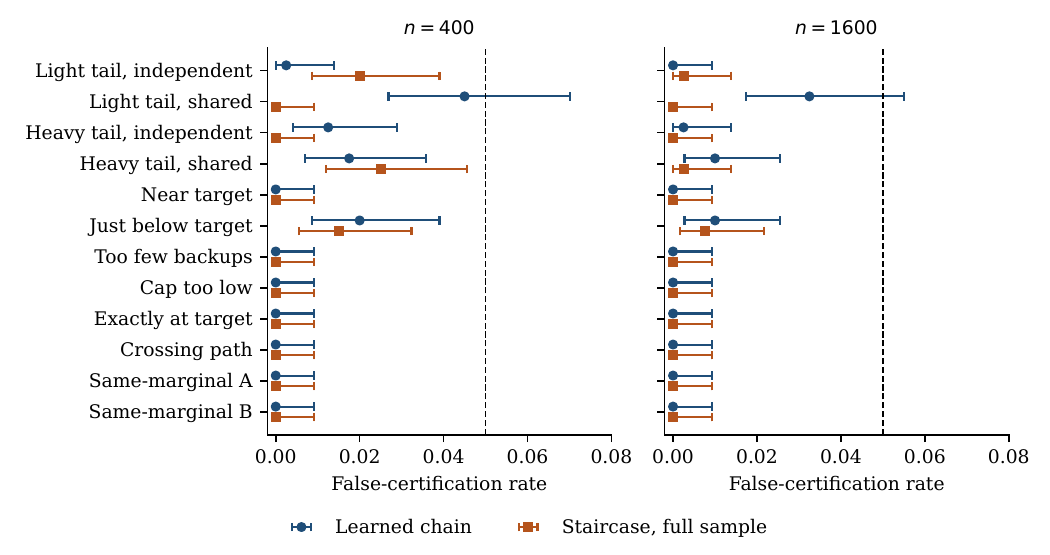}
\caption[]{False-certification frequency of the learned chain and the full-sample
staircase, with 95\% Clopper--Pearson intervals from 400 replications. The vertical line marks
$\alpha=.05$.}
\label{fig:validity}
\end{figure}

An error is a certified threshold with true content below $p$. No procedure
exceeds $\alpha$ in any design. The largest observed rate is 0.045, in the light-tail shared design
with $n=400$. This checks the implementation; validity
itself is Theorem~\ref{thm:falsecert}. Figure~\ref{fig:validity} shows the learned
chain and the full-sample staircase, and Appendix~\ref{app:e7} reports all procedures and designs.

\subsection{How well are chains learned?}
\label{sec:cost}

Table~\ref{tab:popobjregret} holds the split fixed. Each procedure calibrates on
the same $n/2$ profiles, and the table reports the regret of its
chain,
$\mathcal L_{m,r}(\Gamma;C)-\mathcal L_{m,r}(\Gamma^\star_{m,r}(C);C)$. This isolates
the choice of chain. It is not a comparison of complete procedures, because the
fixed staircase has no use for the training half that it is made to give up.

\begin{table}[htbp]
\centering
\small
\caption{Regret of each chain at the common calibration size $n/2$: excess of
its exact expected cost over that of the best nested chain, averaged over 400 replications. Boldface marks the lowest point estimate in each
row and is not a significance statement. Standard errors and all 12 designs are
in Tables~\ref{tab:e8b} and~\ref{tab:e8bse}.}
\label{tab:popobjregret}
\begin{adjustbox}{max width=\textwidth}
\begin{tabular}{lrrrr}
\toprule
Design ($n$) & Staircase, half & Running max. & Filtered & Learned \\
\midrule
Crossing path (400) & \textbf{0.000} & 0.472 & \textbf{0.000} & \textbf{0.000} \\
Crossing path (1600) & \textbf{0.000} & 0.956 & \textbf{0.000} & \textbf{0.000} \\
Near target (400) & \textbf{0.148} & 2.027 & 2.027 & 0.798 \\
Near target (1600) & \textbf{0.256} & 1.204 & 1.204 & 0.491 \\
Heavy tail, independent (400) & 0.165 & 0.356 & 0.357 & \textbf{0.152} \\
Heavy tail, shared (400) & 1.117 & 0.263 & 0.262 & \textbf{0.056} \\
Light tail, independent (400) & 0.362 & 0.199 & 0.203 & \textbf{0.053} \\
Light tail, shared (400) & 1.751 & 0.253 & 0.250 & \textbf{0.027} \\
\bottomrule
\end{tabular}
\end{adjustbox}
\end{table}

Among these procedures the learned chain has the lowest or tied-lowest regret in the four ordinary
designs and in crossing path.

In the near-target design the fixed staircase has lower regret than the learned chain at both
sample sizes: $0.148$ against $0.798$ at $n=400$, and $0.256$ against
$0.491$ at $n=1600$. At these sample sizes, learning the chain costs more than not
learning it, even before the cost of splitting is counted. In the just-below-target design the ranking is mixed and both regrets are below $0.03$. We have not identified the
cause of the reversal. An exploratory diagnostic, computed after the results were
known, is in Appendix~\ref{app:e12b}.

\subsection{Does learning pay?}
\label{sec:fullsample}

An operator with $n$ profiles chooses between learning a chain on half of them and
calibrating a prespecified chain on all of them. Table~\ref{tab:fullsample} makes this
comparison. It is a post hoc reanalysis of the same simulated samples. The staircase was fixed before the learned chain was developed and was not
tuned, but the 12 designs already existed, and the full-sample version became a
main comparison only after the results were known. The table covers one
staircase and one split ratio; other slopes are discussed below. A second full-sample baseline, a Bonferroni
correction over the whole grid, is reported in Table~\ref{tab:e8}.

\begin{table}[htbp]
\centering
\small
\caption{Learned chain (trained on $n/2$, calibrated on $n/2$) against one fixed
staircase calibrated on all $n$ profiles. Costs are exact given the chain, averaged
over 400 training samples; standard errors (SE) come from the learned chain only.
Negative differences favor the learned chain. \emph{Panel A:} both procedures
certify with probability one to the digits shown, so conditional and unconditional
costs coincide for any refusal cost. Same-marginal A and B give identical results
and are one piece of evidence. \emph{Panel B:} certification is uncertain. The
unconditional cost is Equation~\eqref{eq:opcost}; the break-even value is the
$c_{\mathrm{ref}}$ above which the staircase is cheaper. The cap costs 80.}
\label{tab:fullsample}
\begin{adjustbox}{max width=\textwidth}
\begin{tabular}{@{}lrrrrrr@{}}\toprule
\multicolumn{7}{@{}l}{\emph{Panel A. Both procedures always certify}}\\\midrule
& \multicolumn{3}{c}{$n=400$} & \multicolumn{3}{c@{}}{$n=1600$}\\\cmidrule(lr){2-4}\cmidrule(l){5-7}
Design & Learned & Staircase & Difference (SE) & Learned & Staircase & Difference (SE)\\\midrule
Light tail, independent & 9.463 & 9.235 & $+0.228$ (0.004) & 8.662 & 8.993 & $-0.331$ (0.001)\\
Light tail, shared & 9.000 & 10.428 & $-1.428$ (0.001) & 8.697 & 9.627 & $-0.931$ (0.001)\\
Heavy tail, independent & 9.925 & 8.938 & $+0.987$ (0.008) & 8.283 & 7.983 & $+0.300$ (0.003)\\
Heavy tail, shared & 7.306 & 7.294 & $+0.012$ (0.003) & 6.024 & 6.987 & $-0.963$ ($<$0.001)\\
Crossing path & 4.528 & 4.244 & $+0.284$ (0) & 4.044 & 4.001 & $+0.043$ (0)\\
Same-marginal A and B & 4.000 & 5.000 & $-1.000$ (0) & 4.000 & 5.000 & $-1.000$ (0)\\
\bottomrule\end{tabular}

\end{adjustbox}

\medskip
\setlength{\tabcolsep}{3pt}
\begin{adjustbox}{max width=\textwidth}
\begin{tabular}{@{}llrrrrrrrr@{}}\toprule
\multicolumn{10}{@{}l}{\emph{Panel B. Certification is uncertain}}\\\midrule
& & & & \multicolumn{1}{c}{Cost given} & \multicolumn{4}{c}{Unconditional cost at $c_{\mathrm{ref}}=$} & Break-even\\\cmidrule(lr){6-9}
Design ($n$) & Procedure & Certify & Refuse & certification & 0 & 5 & 20 & 80 & $c_{\mathrm{ref}}$\\\midrule
Near target (400) & Learned & 0.306 & 0.694 & 7.210 & 2.21 & 5.68 & 16.08 & 57.70 & 2.28\\
 & Staircase & 0.529 & 0.471 & 5.136 & 2.72 & 5.07 & 12.14 & 40.40 & \\
 & Difference (SE) & $-0.223$ & $+0.223$ & $+2.074$ (0.174) & $-0.51$ (0.05) & $+0.61$ (0.05) & $+3.94$ (0.05) & $+17.30$ (0.05) & \\\addlinespace
Near target (1600) & Learned & 0.324 & 0.676 & 7.105 & 2.31 & 5.68 & 15.82 & 56.35 & 5.72\\
 & Staircase & 0.538 & 0.462 & 6.558 & 3.53 & 5.84 & 12.77 & 40.52 & \\
 & Difference (SE) & $-0.213$ & $+0.213$ & $+0.547$ (0.089) & $-1.22$ (0.03) & $-0.15$ (0.03) & $+3.04$ (0.03) & $+15.82$ (0.03) & \\\addlinespace
Exactly at target (400) & Learned & 0.041 & 0.959 & 6.000 & 0.24 & 5.04 & 19.43 & 77.00 & 15.64\\
 & Staircase & 0.045 & 0.955 & 7.000 & 0.32 & 5.09 & 19.41 & 76.70 & \\
 & Difference (SE) & $-0.005$ & $+0.005$ & $-1.000$ (0) & $-0.07$ (0) & $-0.05$ (0) & $+0.02$ (0) & $+0.30$ (0) & \\\addlinespace
Exactly at target (1600) & Learned & 0.046 & 0.954 & 6.000 & 0.27 & 5.05 & 19.36 & 76.61 & 21.10\\
 & Staircase & 0.049 & 0.951 & 7.000 & 0.34 & 5.10 & 19.36 & 76.42 & \\
 & Difference (SE) & $-0.003$ & $+0.003$ & $-1.000$ (0) & $-0.07$ (0) & $-0.05$ (0) & $-0.00$ (0) & $+0.19$ (0) & \\
\bottomrule\end{tabular}

\end{adjustbox}
\end{table}

\textbf{When both procedures always certify, neither dominates.} In the four ordinary
designs the sign of the difference changes across designs and sample sizes,
and one difference is only $0.012$. The staircase is cheaper in crossing path at both sample sizes.
The learned chain is cheaper by one unit in the same-marginal laws. The differences
range from $-1.43$ to $+0.99$. 

\textbf{These signs and sizes depend on which staircase is used.} Ours raises the two
tolerances together. Table~\ref{tab:slope} in Appendix~\ref{app:slope} repeats the
comparison for staircases whose second tolerance rises two or three times as fast as
the first. These slopes were added after the designs and the results were known, so
this is a sensitivity check and not a second benchmark.
\begin{itemize}
\item \emph{Slope 2.} At $n=400$ the learned chain costs more in all four ordinary
designs, by $0.17$ to $0.89$, and ties in the same-marginal laws. At $n=1600$ it is
cheaper in three of the four ordinary designs, by $0.06$ to $0.48$, and costs $0.02$ more in the
fourth. It is cheaper on crossing path, by $1.47$ and $1.96$.
\item \emph{Slope 3.} The learned chain is cheaper in every ordinary design and in crossing path, by $1.07$ to $3.96$, and ties in the same-marginal laws.
\end{itemize}
No slope is best in every design, and which one is best depends on the unknown $C$. At
$n=400$ the best of the three staircases never costs more than the learned chain. At
$n=1600$ the learned chain is cheaper than all three in the two light-tail designs, by $0.33$ and $0.06$; the best staircase is cheaper in the two heavy-tail designs and in crossing path, by $0.02$ to $0.30$; the same-marginal laws tie. A staircase that suits the population makes learning unnecessary, and one
that does not can cost much more. The comparison does not measure the gain from
learning over fixed chains in general.

Both procedures
keep the error rate below $\alpha$ but not equally so: in the light-tail shared design at
$n=400$ the learned chain's lower cost comes with false certifications in $4.5\%$ of
replications, against none for the staircase. The slope 2 staircase, which is
cheaper still in that design, has a false-certification probability of $3.4\%$
(Table~\ref{tab:slope}, Panel C).

\textbf{When certification is uncertain, conditional cost is not enough.} In the
near-target design the staircase certifies in $53\%$ of samples at $n=400$ and the learned
procedure in $31\%$ ($54\%$ and $32\%$ at $n=1600$). The two procedures certify in
different samples, so comparing their costs given certification mixes the quality of
the chains with the samples in which each succeeds. The unconditional cost avoids
this. The staircase certifies more often because it calibrates on twice as many
profiles, not because of its path. If refusal is free, the learned procedure is cheaper, only because it refuses
more often. The staircase is cheaper once a refusal costs more than $2.28$
units at $n=400$ (SE $0.24$) or $5.72$ at $n=1600$ (SE $0.14$). For scale, the cheapest
threshold with content at least $p$ costs $3$ and the cap costs $80$. With slopes 2
and 3 the break-even values are $1.37$ and $5.09$ at $n=400$, and $3.98$ and $8.86$ at
$n=1600$. In the exactly-at-target
design both procedures refuse in about $95\%$ of samples and the break-even
values are $15.6$ and $21.1$. The preferred procedure therefore depends on the
operator's cost of refusal, which we leave open.

\textbf{Where the difference comes from.} The difference in cost can be written
exactly as learning error, plus the cost of calibrating on fewer profiles, minus the
inefficiency of the fixed chain (Appendix~\ref{app:decomp}). In the heavy-tail
independent design, the learned chain loses mainly because it is calibrated on half of the
sample. In the near-target design, conditional on certification, the learning term is larger
than the whole difference; since the two procedures certify in different samples,
this is not a loss that an operator would observe. The identity is
retrospective accounting. Each term depends on the unknown $C$, so it does not tell
an operator in advance which procedure to use.

\textbf{Designs without an adequate threshold.} When there are too few backups or the cap is too
low, every procedure refuses in every replication. In the just-below-target design no threshold on the grid has
content at least $p$, so any certification is an error; both procedures certify in
less than $2\%$ of samples, and their costs are not interpretable. All designs are
reported in Appendices~\ref{app:e7}--\ref{app:slope}.

\section{Empirical application: historical CoW solver competitions}
\label{sec:application}

CoW Protocol is a trade-intent protocol on Ethereum in which solvers compete to
execute user orders \citep{CowProtocol2026}. Several solvers may propose an
execution for the same order, which gives a ranked set of responses. We observe these responses as they were submitted to
the competition. A losing response is a competing bid, not a verified fallback
transaction: the data do not show whether it could have been settled if the winner had
failed. We use the competitions with auction numbers from $12{,}930{,}000$ up to but not including
$13{,}410{,}890$. These data had not been used in choosing any setting of the study.

\textbf{Response profiles.} For an order and executed sell amount, $X_1$ is the
shortfall in basis points of the second-best response relative to the best, and
$X_2$ that of the third-best, with $+\infty$ when there is no third response. Only
exact-input sell orders are used, and one order is selected per auction by a
deterministic rule. Competitions with a single response are excluded, so
every profile has a second-best response and all frequencies below are conditional on
this. They do not measure how often an order receives only one response, and the number
of excluded groups was not recorded.
This gives $32{,}029$ auction-level profiles, of which $91.6\%$ have a third response. Appendix~\ref{app:empirical}
describes the reconstruction, missing data and a sensitivity check.

\textbf{Design.} Auctions are divided by a hash of the auction number into
training ($16{,}084$), calibration ($8{,}011$) and test ($7{,}934$) sets. The settings
are $p=0.35$, $\alpha=0.05$, $\Delta=40$ basis points and $w=(1,1)$; the target content,
carried over from an earlier exploratory analysis, is lower than the $0.75$ used in the
simulations. It is a setting for this illustration, not a recommended standard. The learned chain, the half-sample staircase, the
running-maximum chain and the filtered chain are run without retuning. The test set is not used in fitting or calibration. The full-sample
staircase was not run on these data.

\textbf{What the profiles look like.} Table~\ref{tab:cowdesc} describes the test set.
The second-best response is within 1 basis point of the best in $55.9\%$ of auctions,
the third-best within 2 basis points in $52.0\%$, and both hold together in $46.2\%$.
Multiplying the two marginal frequencies would give $29.1\%$. This product is a benchmark for
independence, not an observed frequency and not a decision rule. The gap should not be
read as evidence about solver behavior, because independence is not possible here:
$X_1\le X_2$ in every profile, so whenever the third-best response is within 1 basis
point, both conditions hold. This alone forces the joint frequency to be at least
$35.8\%$. For the same reason, at equal tolerances the joint content is simply the
marginal frequency of $X_2$. Marginals leave the joint content open only when the two
tolerances differ, as at $(1,2)$. In all $32{,}029$ profiles the joint frequency at
$(1,2)$ is $45.6\%$ and the product is $28.7\%$.

\begin{table}[htbp]
\centering
\caption{Marginal and joint frequencies in the test set ($7{,}934$ auctions, one
denominator throughout), conditional on at least two responses. $X_1$ and $X_2$ are the
shortfalls of the second- and third-best responses in basis points. The marginal product
is an independence benchmark. The last column is a lower bound on the
joint frequency that follows from the marginals and $X_1\le X_2$, $\max\{\Pr(X_2\le \min(u_1,u_2)),\Pr(X_1\le u_1)+\Pr(X_2\le u_2)-1\}$.}
\label{tab:cowdesc}
\begin{adjustbox}{max width=\textwidth}
\begin{tabular}{@{}lrrrrr@{}}\toprule
$(u_1,u_2)$ & $X_1\le u_1$ & $X_2\le u_2$ & Both (observed) & Marginal product & Lower bound from ordering\\\midrule
$(1,1)$ & 0.5590 & 0.3581 & 0.3581 & 0.2002 & 0.3581\\
$(1,2)$ & 0.5590 & 0.5202 & 0.4617 & 0.2908 & 0.3581\\
$(40,40)$ & 0.9706 & 0.8810 & 0.8810 & 0.8551 & 0.8810\\
\bottomrule\end{tabular}

\end{adjustbox}
\end{table}

\begin{table}[htbp]
\centering
\caption{Results on the held-out test set ($7{,}934$ auctions). Joint content is the
fraction of test auctions in which the second- and third-best responses are both within
the selected thresholds, conditional on at least two responses.}
\label{tab:historicalmethods}
\begin{adjustbox}{max width=\textwidth}
\begin{tabular}{lrrr}
\toprule
Procedure & $u$ & $\Psi_w(u)$ & Held-out joint content \\
\midrule
Learned & $(1,2)$ & 3.0 & 0.4617 \\
Staircase, half & $(1,2)$ & 3.0 & 0.4617 \\
Running max. & $(1,2)$ & 3.0 & 0.4617 \\
Filtered & $(1,2)$ & 3.0 & 0.4617 \\
Marginal-only (no guarantee) & $(1,1)$ & 2.0 & 0.3581 \\
\bottomrule
\end{tabular}
\end{adjustbox}
\end{table}

\textbf{Result.} All four calibrated procedures select $(1,2)$: the second-best
response within 1 basis point of the best and the third-best within 2. In the test set
both conditions hold in $46.2\%$ of auctions. A descriptive marginal-only rule takes,
for each rank separately, the smallest tolerance that a fraction $p$ of training
profiles meets. It selects $(1,1)$, with held-out content $35.8\%$. This is cheaper and
also above $p$ in the test set, by $0.8$ percentage points, so treating the ranks separately does no
harm in these data. At the equal tolerances $(1,1)$ the joint content is itself a marginal
frequency, so a failure could come only from sampling error or from a change in the
population between the sets. The rule carries no
guarantee. The calibrated procedures do not certify $(1,1)$: its frequency in the calibration set
is $34.6\%$, below $p$. The margins around $p$ at $(1,1)$ are small compared with the
variation within the block: over ten consecutive tenths of the auctions, the joint
content at $(1,1)$ ranges from $26.3\%$ to $43.5\%$, and at $(1,2)$ from $36.1\%$ to
$53.9\%$.

\textbf{What this shows.} The procedure can be run on public auction records, and the joint target can be measured on real competing
responses. It says nothing about whether losing responses would settle, or what they are
worth. Because the four procedures agree, the application gives no evidence
that any of them is better. The profiles are not independent draws from a fixed law. The hash
keeps the three sets disjoint by auction, not by order: an unfilled order can return in
later auctions, and $11.2\%$ of the test profiles have an order that also appears in
training or calibration. Keeping each order only once leaves all selected thresholds
unchanged (Appendix~\ref{app:f9}). The content also drifts within the block, as noted above. The exact guarantee of
Theorem~\ref{thm:falsecert} is therefore not claimed here, and the held-out
contents are frequencies in one historical block.

\section{Discussion}
\label{sec:discussion}

\textbf{What is established.} The joint content of a backup profile measures
whether several backups are available and close on the same opportunity. It can be
certified exactly along any nested chain, by a known testing argument, when the
calibration profiles are iid and independent of the data that built the chain. Among
nested chains, the expected cost of the certified threshold, with nothing charged for a
refusal, splits into edge rewards, so the cheapest one is a maximum-weight path. This holds at every
calibration size and for every population law.

\textbf{What is not established.} The result does not cover orders that are not
nested, and Remark~\ref{rem:nonnested} shows that such orders can be cheaper. For a
fixed population the loss from nesting vanishes as the calibration sample grows, unless
some threshold has content exactly $p$, and it is then at most $\alpha$ times the jump
in minimum cost at $p$ (Proposition~\ref{prop:price}). We do not know its size at a given
sample size. We also have no numerical comparison with other ways of ordering tests,
such as Pareto Testing.

\textbf{When to learn.} A learned chain keeps the guarantee, but it is not
generally preferable to a prespecified one. Against staircases calibrated on the
full sample, each procedure is cheaper in some designs, and the ranking changes with the
slope of the staircase. Near the feasibility
boundary the ranking depends on the cost of refusing to certify. The comparison is
post hoc, uses three fixed chains and one split ratio, and gives no rule for choosing
in advance. The rate at which the learned chain's regret vanishes when contents lie
near $p$ is open.

\textbf{Scope.} The theory is stated for fixed finite $K$; the implementation and
evidence concern $K=2$. The number of thresholds grows quickly with $K$, so the
dynamic program is not a high-dimensional solution. The method needs repeated
opportunities with observed ranked responses, and does not apply when only the
winner is recorded. The guarantee requires independent profiles from the target law.
Use under temporal dependence or changing market conditions needs a different
calibration design.

\textbf{Economic questions left open.} The cost $\Psi_w$ is a weighted tolerance and
not a welfare measure. The application observes competing responses, not
executable alternatives. It does not show whether a losing solver would have settled, what backups are worth, how
solvers respond to the rules of the auction, or whether better backups improve
execution when the winner fails. Answering these questions requires data on
failed settlements and a model of the operator's alternatives.

\section{Conclusion}
\label{sec:conclusion}

Whether several ranked responses are present and close on the same opportunity is a joint
question about availability and quality. For iid profiles it can be answered with an exact
finite-sample guarantee by testing nested tolerances in sequence. All nested chains give the same guarantee, and
nesting makes their expected costs comparable edge by edge, so the cheapest can be
computed when the population is known. Learning that chain from data preserves the guarantee but uses
observations and can lose to a simple prespecified chain. Whether learning pays
depends on the population, the prespecified chain it is compared with, the sample size
and the cost of refusal.

\section*{Data availability}
The derived auction-level analysis data used in the empirical application are
archived as \citet{Wang2026FigshareData} under a CC BY 4.0 licence at
\url{https://doi.org/10.6084/m9.figshare.34062723}. The simulations use no external
data. The replication code is not publicly available at the time of this version.

\section*{Declarations}

\noindent\textit{Funding.} Wen-Ting Wang is supported by the National
Science and Technology Council, Taiwan, under grant
NSTC 113-2118-M005-005-MY2.

\noindent\textit{Competing interests.} The author declares no known
competing financial interests or personal relationships that could have
appeared to influence the work reported in this paper.

\noindent\textit{Generative AI use.} During the preparation of this work, the author used Claude Code (Anthropic)
with Claude Opus and Claude Fable models to assist with developing and checking proofs, searching the literature and checking
cited sources, writing and reviewing analysis and replication code, reviewing the
paper's claims, and drafting and editing the text. Numerical results come from
seeded or deterministic code, not from generated text, and no generative image model was
used for the figures. After using this service, the author reviewed and edited the
content as needed and takes full responsibility for all claims, proofs, results and
references.

\bibliographystyle{plainnat}
\bibliography{references}

@unpublished{ChenZhouZhu2026,
  author  = {Chen, Shuyi and Zhou, Wenbin and Zhu, Shixiang},
  title   = {Learning Polyhedral Conformal Sets for Robust Optimization},
  note    = {{arXiv} preprint arXiv:2605.08506},
  year    = {2026}
}

@article{LiLiu2008,
  author  = {Li, Jun and Liu, Regina Y.},
  title   = {Multivariate Spacings Based on Data Depth: {I}. {C}onstruction of Nonparametric Multivariate Tolerance Regions},
  journal = {Annals of Statistics},
  volume  = {36},
  number  = {3},
  pages   = {1299--1323},
  year    = {2008}
}

@article{LiuBretzCortinaBorja2024,
  author  = {Liu, Wei and Bretz, Frank and Cortina-Borja, Mario},
  title   = {Distribution-Free Hyperrectangular Tolerance Regions for Setting Multivariate Reference Regions in Laboratory Medicine},
  journal = {Statistics in Medicine},
  volume  = {43},
  number  = {8},
  pages   = {1604--1614},
  year    = {2024},
  doi     = {10.1002/sim.10019}
}

@article{PengFine2009,
  author  = {Peng, Limin and Fine, Jason P.},
  title   = {Competing Risks Quantile Regression},
  journal = {Journal of the American Statistical Association},
  volume  = {104},
  number  = {488},
  pages   = {1440--1453},
  year    = {2009},
  doi     = {10.1198/jasa.2009.tm08228}
}

@article{Vovk2013,
  author  = {Vovk, Vladimir},
  title   = {Conditional Validity of Inductive Conformal Predictors},
  journal = {Machine Learning},
  volume  = {92},
  number  = {2-3},
  pages   = {349--376},
  year    = {2013}
}

@article{YoungMathew2020,
  author  = {Young, Derek S. and Mathew, Thomas},
  title   = {Nonparametric Hyperrectangular Tolerance and Prediction Regions for Setting Multivariate Reference Regions in Laboratory Medicine},
  journal = {Statistical Methods in Medical Research},
  volume  = {29},
  number  = {12},
  pages   = {3569--3585},
  year    = {2020},
  doi     = {10.1177/0962280220933910}
}

@article{HongHuangLam2021,
  author  = {Hong, L. Jeff and Huang, Zhiyuan and Lam, Henry},
  title   = {Learning-Based Robust Optimization: Procedures and Statistical Guarantees},
  journal = {Management Science},
  volume  = {67},
  number  = {6},
  pages   = {3447--3467},
  year    = {2021},
  doi     = {10.1287/mnsc.2020.3640}
}

@article{GuptaKuchibhotlaRamdas2022,
  author  = {Gupta, Chirag and Kuchibhotla, Arun K. and Ramdas, Aaditya},
  title   = {Nested Conformal Prediction and Quantile Out-of-Bag Ensemble Methods},
  journal = {Pattern Recognition},
  volume  = {127},
  pages   = {108496},
  year    = {2022},
  doi     = {10.1016/j.patcog.2021.108496}
}

@article{BatesEtAl2021,
  author  = {Bates, Stephen and Angelopoulos, Anastasios and Lei, Lihua and Malik, Jitendra and Jordan, Michael},
  title   = {Distribution-Free, Risk-Controlling Prediction Sets},
  journal = {Journal of the ACM},
  volume  = {68},
  number  = {6},
  year    = {2021},
  doi     = {10.1145/3478535},
  pages   = {{Article 43}}
}

@article{AngelopoulosEtAl2025,
  author  = {Angelopoulos, Anastasios N. and Bates, Stephen and Cand{\`e}s, Emmanuel J. and Jordan, Michael I. and Lei, Lihua},
  title   = {Learn Then Test: Calibrating Predictive Algorithms to Achieve Risk Control},
  journal = {The Annals of Applied Statistics},
  volume  = {19},
  number  = {2},
  year    = {2025},
  doi     = {10.1214/24-AOAS1998}
}

@article{LejeuneNoyan2010,
  author  = {Lejeune, Miguel and Noyan, Nilay},
  title   = {Mathematical Programming Approaches for Generating p-Efficient Points},
  journal = {European Journal of Operational Research},
  volume  = {207},
  number  = {2},
  pages   = {590--600},
  year    = {2010},
  doi     = {10.1016/j.ejor.2010.05.025}
}

@article{CampiGaratti2008,
  author  = {Campi, Marco C. and Garatti, Simone},
  title   = {The Exact Feasibility of Randomized Solutions of Uncertain Convex Programs},
  journal = {SIAM Journal on Optimization},
  volume  = {19},
  number  = {3},
  pages   = {1211--1230},
  year    = {2008},
  doi     = {10.1137/07069821X}
}

@article{ScottNowak2006,
  author  = {Scott, Clayton D. and Nowak, Robert D.},
  title   = {Learning Minimum Volume Sets},
  journal = {Journal of Machine Learning Research},
  volume  = {7},
  pages   = {665--704},
  year    = {2006}
}

@article{GarattiCampi2025,
  author  = {Garatti, Simone and Campi, Marco C.},
  title   = {Non-convex Scenario Optimization},
  journal = {Mathematical Programming},
  volume  = {209},
  pages   = {557--608},
  year    = {2025},
  doi     = {10.1007/s10107-024-02074-3}
}

@article{FermanianGueantPu2016,
  author  = {Fermanian, Jean-David and Gu{\'e}ant, Olivier and Pu, Jiang},
  title   = {The Behavior of Dealers and Clients on the European Corporate Bond Market: The Case of Multi-Dealer-to-Client Platforms},
  journal = {Market Microstructure and Liquidity},
  volume  = {2},
  number  = {3-4},
  pages   = {1750004},
  year    = {2016},
  doi     = {10.1142/S2382626617500046}
}

@article{Wang2023,
  author  = {Wang, Chaojun},
  title   = {The Limits of Multi-Dealer Platforms},
  journal = {Journal of Financial Economics},
  volume  = {149},
  number  = {3},
  pages   = {434--450},
  year    = {2023},
  doi     = {10.1016/j.jfineco.2023.05.005}
}

@article{YueshenZou2026,
  author  = {Yueshen, Bart Zhou and Zou, Junyuan},
  title   = {When Can Less Be More? Inducing Dealer Responses in {RFQ} Platforms},
  journal = {Journal of Economic Theory},
  volume  = {236},
  pages   = {{Article 106223}},
  year    = {2026},
  doi     = {10.1016/j.jet.2026.106223}
}

@article{ChassangEtAl2022,
  author  = {Chassang, Sylvain and Kawai, Kei and Nakabayashi, Jun and Ortner, Juan},
  title   = {Robust Screens for Noncompetitive Bidding in Procurement Auctions},
  journal = {Econometrica},
  volume  = {90},
  number  = {1},
  pages   = {315--346},
  year    = {2022},
  doi     = {10.3982/ECTA17155}
}

@misc{Wang2026FigshareData,
  author       = {Wang, Wen-Ting},
  title        = {{[dataset]} {Historical CoW auction profiles for Optimal Calibration Paths}},
  howpublished = {Figshare},
  year         = {2026},
  doi          = {10.6084/m9.figshare.34062723.v1},
  note         = {DOI: 10.6084/m9.figshare.34062723.v1. Deposited under {CC BY 4.0}}
}

@misc{CowProtocol2026,
  author       = {{CoW Protocol}},
  title        = {{CoW Protocol Documentation}},
  howpublished = {CoW DAO},
  year         = {2026},
  url          = {https://docs.cow.fi/},
  note         = {{Accessed 12 September 2026}}
}

@misc{CanidioHenneke2026,
  author        = {Canidio, Andrea and Henneke, Felix},
  title         = {Fair Combinatorial Auctions: Endogenous Best Execution in Blockchain Trade-Intent Markets},
  year          = {2024},
  eprint        = {2408.12225},
  archiveprefix = {arXiv},
  primaryclass  = {econ.TH},
  note          = {{arXiv}:2408.12225v4, revised 2026}
}

@unpublished{GaoEtAl2025,
  author  = {Gao, Yunjia and Shan, Zihan and Srinivas, Sanjay and Vijayaraghavan, Aravindan},
  title   = {Volume Optimality in Conformal Prediction with Structured Prediction Sets},
  note    = {{arXiv} preprint arXiv:2502.16658},
  year    = {2025}
}

@article{YangKuchibhotla2024,
  author  = {Yang, Yachong and Kuchibhotla, Arun Kumar},
  title   = {Selection and Aggregation of Conformal Prediction Sets},
  journal = {Journal of the American Statistical Association},
  year    = {2024},
  note    = {{arXiv}:2104.13871},
  doi     = {10.1080/01621459.2024.2344700}
}

@unpublished{BaoEtAl2025CROMS,
  author  = {Bao, Yajie and Hu, Yang and Ren, Haojie and Zhao, Peng and Zou, Changliang},
  title   = {Optimal Model Selection for Conformalized Robust Optimization},
  note    = {{arXiv} preprint arXiv:2507.04716},
  year    = {2025}
}

@unpublished{BaoEtAl2026DISC,
  author  = {Bao, Yajie and Min, Yinjie and Ren, Haojie and Zou, Changliang},
  title   = {Conformalized Safe Feasible Sets in Uncertain Decision Systems},
  note    = {{arXiv} preprint arXiv:2609.24496},
  year    = {2026}
}

@article{ArnoldMolchanovZiegel2020,
  author  = {Arnold, Sebastian and Molchanov, Ilya and Ziegel, Johanna F.},
  title   = {Bivariate Distributions with Ordered Marginals},
  journal = {Journal of Multivariate Analysis},
  volume  = {177},
  pages   = {104585},
  year    = {2020},
  doi     = {10.1016/j.jmva.2019.104585}
}

@article{Wilks1941,
  author  = {Wilks, S. S.},
  title   = {Determination of Sample Sizes for Setting Tolerance Limits},
  journal = {Annals of Mathematical Statistics},
  volume  = {12},
  number  = {1},
  pages   = {91--96},
  year    = {1941},
  doi     = {10.1214/aoms/1177731788}
}

@article{Wald1943,
  author  = {Wald, Abraham},
  title   = {An Extension of {W}ilks' Method for Setting Tolerance Limits},
  journal = {Annals of Mathematical Statistics},
  volume  = {14},
  number  = {1},
  pages   = {45--55},
  year    = {1943},
  doi     = {10.1214/aoms/1177731491}
}

@article{Tukey1947,
  author  = {Tukey, John W.},
  title   = {Non-Parametric Estimation II: Statistically Equivalent Blocks and Tolerance Regions--The Continuous Case},
  journal = {Annals of Mathematical Statistics},
  volume  = {18},
  number  = {4},
  pages   = {529--539},
  year    = {1947},
  doi     = {10.1214/aoms/1177730343}
}

@article{Tukey1948,
  author  = {Tukey, John W.},
  title   = {Non-Parametric Estimation III: Statistically Equivalent Blocks and Multivariate Tolerance Regions--The Discontinuous Case},
  journal = {Annals of Mathematical Statistics},
  volume  = {19},
  number  = {1},
  pages   = {30--39},
  year    = {1948},
  doi     = {10.1214/aoms/1177730290}
}

@book{VanDerVaart1998,
  author    = {van der Vaart, A. W.},
  title     = {Asymptotic Statistics},
  publisher = {Cambridge University Press},
  address   = {Cambridge},
  year      = {1998}
}

@article{ZhangWangTroendle2015,
  author  = {Zhang, Zhiwei and Wang, Chenguang and Troendle, James F.},
  title   = {Optimizing the Order of Hypotheses in Serial Testing of Multiple Endpoints in Clinical Trials},
  journal = {Statistics in Medicine},
  volume  = {34},
  number  = {9},
  pages   = {1467--1482},
  year    = {2015},
  doi     = {10.1002/sim.6425}
}

@article{WestfallKrishen2001,
  author  = {Westfall, Peter H. and Krishen, Alok},
  title   = {Optimally Weighted, Fixed Sequence and Gatekeeper Multiple Testing Procedures},
  journal = {Journal of Statistical Planning and Inference},
  volume  = {99},
  number  = {1},
  pages   = {25--40},
  year    = {2001},
  doi     = {10.1016/S0378-3758(01)00077-5}
}

@article{WiensDmitrienkoMarchenko2013,
  author  = {Wiens, Brian L. and Dmitrienko, Alex and Marchenko, Olga},
  title   = {Selection of Hypothesis Weights and Ordering When Testing Multiple Hypotheses in Clinical Trials},
  journal = {Journal of Biopharmaceutical Statistics},
  volume  = {23},
  number  = {6},
  pages   = {1403--1419},
  year    = {2013},
  doi     = {10.1080/10543406.2013.834920}
}

@article{HsuBerger1999,
  author  = {Hsu, Jason C. and Berger, Roger L.},
  title   = {Stepwise Confidence Intervals without Multiplicity Adjustment for Dose-Response and Toxicity Studies},
  journal = {Journal of the American Statistical Association},
  volume  = {94},
  number  = {446},
  pages   = {468--482},
  year    = {1999},
  doi     = {10.1080/01621459.1999.10474141}
}

@inproceedings{LauferGoldshteinEtAl2023,
  author    = {Laufer-Goldshtein, Bracha and Fisch, Adam and Barzilay, Regina and Jaakkola, Tommi},
  title     = {Efficiently Controlling Multiple Risks with {Pareto} Testing},
  booktitle = {International Conference on Learning Representations},
  year      = {2023},
  note      = {arXiv:2210.07913}
}

@inproceedings{TeneggiEtAl2023,
  author    = {Teneggi, Jacopo and Tivnan, Matthew and Stayman, J. Webster and Sulam, Jeremias},
  title     = {How to Trust Your Diffusion Model: A Convex Optimization Approach to Conformal Risk Control},
  booktitle = {International Conference on Machine Learning},
  year      = {2023},
  note      = {arXiv:2302.03791}
}

@inproceedings{DhillonDeligiannidisRainforth2024,
  author    = {Dhillon, Guneet S. and Deligiannidis, George and Rainforth, Tom},
  title     = {On the Expected Size of Conformal Prediction Sets},
  booktitle = {International Conference on Artificial Intelligence and Statistics},
  year      = {2024},
  note      = {arXiv:2306.07254}
}

@misc{FarzanehSimeone2025,
  author={Farzaneh, Amirmohammad and Simeone, Osvaldo},
  title={Multi-Objective Hyperparameter Selection via Hypothesis Testing on Reliability Graphs},
  year={2025},
  note={arXiv:2501.13018}
}

@misc{ZhangLiZhengSun2026,
  author = {Zhang, Xinyu and Li, Jingze and Zheng, Baihua and Sun, Weiwei},
  title  = {Calibrated Early Termination with Bounded Optimality Gaps for Constrained Vector Search},
  year   = {2026},
  note   = {arXiv:2611.16148}
}

@misc{SpiersEtAl2026,
  author = {Spiers, Alexander D. V. and Grayling, Michael J. and Wheeler, Graham M. and Mander, Adrian P.},
  title  = {Gain-Function Optimisation of Graphical Multiple Testing Procedures for Confirmatory Clinical Trials},
  year   = {2026},
  note   = {arXiv:2609.19994}
}

@article{MullerEtAl2025,
  author  = {M{\"u}ller, Manuel M. and Reeve, Henry W. J. and Cannings, Timothy I. and Samworth, Richard J.},
  title   = {Isotonic Subgroup Selection},
  journal = {Journal of the Royal Statistical Society Series B: Statistical Methodology},
  volume  = {87},
  number  = {1},
  pages   = {132--156},
  year    = {2025}
}

\clearpage
\appendix
\counterwithin{table}{section}
\counterwithin{equation}{section}
\counterwithin{theorem}{section}
\counterwithin{proposition}{section}
\counterwithin{corollary}{section}
\counterwithin{lemma}{section}
\counterwithin{remark}{section}
\counterwithin{definition}{section}
\counterwithin{example}{section}
\refstepcounter{section}
\section*{Supplementary Appendix \thesection\ --- Proofs}
\label{app:theory-supp}
\setcounter{table}{0}

This appendix proves the results of Sections~\ref{sec:target}--\ref{sec:asymptotics}. MC SE denotes
a Monte Carlo standard error, and bps denotes basis points, the unit of $\Delta$ and of the
threshold grid.

\subsection{Identification, and when a target can be reached}
\label{app:d1}

\begin{proposition}[Identification and feasibility]
\label{prop:idfeas}
Complete paired observations on a finite ordered grid identify $C$, and
therefore $\mathcal U_p$, its Pareto boundary and $V(p)$. Marginal laws alone do not
(Section~\ref{sec:marginalnonid}). For $K=2$, $c_D=\pi_2H_2(\Delta)$. A target $p>\pi_2$ cannot be reached with any finite
tolerance, a target $p=\pi_2$ can be reached only if $H_2(\Delta)=1$, and a target $p<\pi_2$ can be
reached if and only if $H_2(\Delta)\ge p/\pi_2$.
\end{proposition}

\begin{proof}
$C$ is defined pointwise from the complete paired profile, so $\mathcal U_p$ and its Pareto boundary
and $V(p)$, each a functional of $C$, are identified once $C$ is.
Section~\ref{sec:marginalnonid} exhibits two ordered profiles with identical marginals whose joint
contents $C$ differ, so the marginals alone do not determine these
objects. The three feasibility cases follow from $c_D=\pi_2H_2(\Delta)$ and the definition of
$\mathcal U_p$.
\end{proof}

\subsection{Exact false-certification control}
\label{app:d2}

This subsection proves Theorem~\ref{thm:falsecert}. The theorem assumes that the calibration profiles
are iid from the target law and independent of the training sample, and that the chain is nested,
ends at the cap and depends on the training sample alone. If $r_\alpha=m+1$ the procedure always
refuses, so let $r_\alpha\le m$.

\begin{proof}
Condition on the whole training sample $T$. The calibration scores are
iid under a fixed CDF $F_T$; representing them as generalized
inverses of uniform variables, $\Pr_{\mathrm{cal}}(F_T(S_{(r)})<p\mid T)\le
\Pr(\mathrm{Bin}(m,p)\ge r)$, with equality when the scores are
continuous; ties make the bound conservative. Choosing $r=\min\{j:
\Pr(\mathrm{Bin}(m,p)\ge j)\le\alpha\}$ gives the conditional bound, and
integrating over training preserves it by the tower property.
\end{proof}

The argument uses independence, not only exchangeability. The guarantee is not conditional on
certification.

When $\Pr\{\widehat U\ne\mathrm{refuse}\}>0$,
\begin{equation}
\Pr\{C(\widehat U)<p\mid\widehat U\ne\mathrm{refuse}\}
=\frac{\Pr\{\widehat U\ne\mathrm{refuse},\ C(\widehat U)<p\}}
       {\Pr\{\widehat U\ne\mathrm{refuse}\}}
\le\frac{\alpha}{\Pr\{\widehat U\ne\mathrm{refuse}\}}.
\end{equation}
When certification is rare, the conditional error rate can therefore be much larger than $\alpha$
without violating the theorem.

\subsection{The cheapest nested chain and its limit}
\label{app:d6}

Fix a nested chain $\Gamma=(\gamma_0,\ldots,\gamma_L)$ ending at the cap,
and recall $c_j=\Psi_w(\gamma_j)$, $F_j=C(\gamma_j)$, $G_{m,r}(c)=
\Pr\{\mathrm{Bin}(m,c)\ge r\}$, and the distribution $\Pr(J\le j)=G_{m,r}(F_j)$ of
Equation~\eqref{eq:jdist}.

\paragraph{Proof of Theorem~\ref{thm:maxweightchain}.}
By definition of expectation over the distribution of $J$,
$\mathcal L_{m,r}(\Gamma;C)=\sum_{j=0}^L c_j\Pr(J=j)=\sum_j c_j[G_{m,r}(F_j)
-G_{m,r}(F_{j-1})]$, with $G_{m,r}(F_{-1}):=0$. Abel summation
(summation by parts) gives, for any finite sequence,
\begin{equation}
\sum_{j=0}^{L}c_j[G(F_j)-G(F_{j-1})] = c_LG(F_L) -
\sum_{j=0}^{L-1}(c_{j+1}-c_j)G(F_j),
\end{equation}
which is a standard identity. Every chain ends at the cap $\Delta\mathbf1$, so $F_L=C(\Delta\mathbf1)=c_D$ and
$c_L=\Psi_w(\Delta\mathbf1)$ are the same for every chain, and so is $c_LG(F_L)$. Hence
\begin{equation}
\arg\min_\Gamma\mathcal L_{m,r}(\Gamma;C) = \arg\max_\Gamma
\sum_{j=0}^{L-1}(c_{j+1}-c_j)G(F_j) = \arg\max_\Gamma
\sum_{(u,v)\in\Gamma}R_C(u,v),
\end{equation}
with $R_C(u,v)=[\Psi_w(v)-\Psi_w(u)]G_{m,r}(C(u))$ exactly as in
Equation~\eqref{eq:edgereward}. The right-hand side is the weight of a path from
$u_{\min}$ to $\Delta\mathbf1$ in the graph of Section~\ref{sec:objective}, which proves the theorem.
If $r=m+1$, then $G_{m,m+1}\equiv0$, the procedure always refuses, and all chains tie at cost zero.

\paragraph{Proof of Proposition~\ref{prop:saturation}.}
For $u\le z\le v$ coordinatewise, replacing edge $(u,v)$ by the two edges
$(u,z),(z,v)$ changes total reward by $R_C(u,z)+R_C(z,v)-R_C(u,v)=
[\Psi_w(v)-\Psi_w(z)][G(C(z))-G(C(u))]$, a direct algebraic
rearrangement. Since $z\ge u$ and $v\ge z$ coordinatewise,
$\Psi_w(z)\ge\Psi_w(u)$, $\Psi_w(v)\ge\Psi_w(z)$, and $C(z)\ge C(u)$
(both $\Psi_w$ and $C$ are coordinatewise non-decreasing by construction);
since $G_{m,r}$ is itself non-decreasing in its argument (a binomial
upper-tail probability is non-decreasing in the success probability),
$G(C(z))\ge G(C(u))$. The reward difference is therefore a product of two
non-negative factors, hence $\ge0$: inserting any coordinatewise-comparable
intermediate point never decreases total reward, so an optimal chain can always be taken maximal.

\paragraph{Edge cases.} Ties in content ($F_j=F_{j-1}$ for
some $j$) give probability zero to the later position; no step
above needs $C$ to increase strictly along the chain. The case $r=m$, in which $G_{m,m}(c)=c^m$, is
also covered.

\paragraph{Proof of Theorem~\ref{thm:chainlimit}.}
Fix the finite grid $\mathcal D$ and a candidate chain $\Gamma$. For every
$j$, $\sqrt m[C_m(\gamma_j)-p]\to h(\gamma_j)\in[-\infty,+\infty]$ by
hypothesis, and standard binomial-tail asymptotics (the de
Moivre--Laplace/Lindeberg--L\'evy central limit theorem applied to
$\mathrm{Bin}(m,C_m(\gamma_j))$ at the local scale, together with the
expansion $r_m/m=p+z_{1-\alpha}\sqrt{p(1-p)/m}+o(m^{-1/2})$ for the critical count) give $G_{m,r_m}(C_m(\gamma_j))\to g_\alpha(h(\gamma_j))$, with the
two degenerate limits $g_\alpha(-\infty)=0$, $g_\alpha(+\infty)=1$
following from Hoeffding's inequality
(both binomial tails decay exponentially in $m$ once the content gap from
$p$ is bounded away from zero) and, when the gap shrinks more slowly than
$m^{-1/2}$, by Chebyshev's inequality, since the mean of
$\mathrm{Bin}(m,C_m(\gamma_j))$ is then separated from $r_m$ by more than any
multiple of its standard deviation; and $g_\alpha(0)=\alpha$ following from the definition of the critical count (which
pins $G_{m,r}(p)$ at $\alpha$ up to a discreteness correction of order
$m^{-1/2}$, not degenerating to $0$ or $1$). Consequently
$\mathcal L_m(\Gamma;C_m)\to\mathcal L_{\infty,h}(\Gamma)$ pointwise for
every fixed $\Gamma$. The grid $\mathcal D$ is fixed and finite, so the set of nested chains on $\mathcal D$ is also finite and does not
change with $m$, and the convergence is therefore uniform,
\begin{equation}
\max_\Gamma\big|\mathcal L_m(\Gamma;C_m)-\mathcal L_{\infty,h}(\Gamma)\big|
\longrightarrow0,
\end{equation}
which gives $\min_\Gamma\mathcal L_m(\Gamma;C_m)\to\min_\Gamma\mathcal
L_{\infty,h}(\Gamma)=:L^\star_{\infty,h}$. The argument does not
show that the minimizing chain converges, because the limiting minimizer need not be unique.

\paragraph{Proof of Corollary~\ref{cor:fixedlaw}.} Specialize Theorem~\ref{thm:chainlimit} to
$C_m\equiv C$, so $h(u)\in\{-\infty,0,+\infty\}$ according to whether
$C(u)\lessgtr p$ or $C(u)=p$. \emph{Case $C(\Delta\mathbf1)<p$:} every
point on the grid, including the cap, has $h(u)=-\infty$, so
$g_\alpha(h(u))=0$ for every threshold and $L^\star_\infty(p)=0$ for
every chain: the procedure refuses with probability tending to one. \emph{Case $C(\Delta\mathbf1)=p$:} nothing on the grid has content above $p$. In the limit the
procedure certifies with probability $\alpha$ and then returns the first threshold on the chain
with content $p$. The best chain reaches content $p$ at the cheapest such threshold, whose cost is
$V(p)$. Hence $L^\star_\infty(p)=\alpha V(p)$. \emph{Case $C(\Delta\mathbf1)>p$:} a chain can avoid thresholds with content exactly $p$. It then returns its first
threshold with content above $p$, at cost at least $V(p+)$, and $V(p+)$ is attained. Otherwise let
$u$ be its first threshold with content exactly $p$. In the limit $u$ is returned with probability
$\alpha$, and with probability $1-\alpha$ the chain returns its first threshold with content above
$p$. That threshold must follow $u$ on the chain, so its cost is at least $W_p(u)$, and this is
attained. The minimum over these options is the displayed formula.

\textbf{The chain-compatibility gap.} By definition
$\kappa_\alpha(p)=L^\star_\infty(p)-[\alpha V(p)+(1-\alpha)V(p+)]$. Write
$J=V(p+)-V(p)\ge0$ (finite by assumption that $C(\Delta\mathbf1)>p$, so
$V(p+)<\infty$).

\emph{Proof of Proposition~\ref{prop:kappabound}.} The first option in Corollary~\ref{cor:fixedlaw} gives $L^\star_\infty(p)\le V(p+)$, hence
$\kappa_\alpha(p)\le V(p+)-\alpha V(p)-(1-\alpha)V(p+)=\alpha J$. For the lower
bound, $\Psi_w(u)\ge V(p)$ and $W_p(u)\ge V(p+)$ for every threshold $u$ with content exactly $p$, and
$V(p+)\ge V(p)$, so both options cost at least $\alpha V(p)+(1-\alpha)V(p+)$ and
$\kappa_\alpha(p)\ge0$.

\emph{When the gap is zero.} If $J=0$, then $\alpha V(p)+(1-\alpha)V(p+)=V(p+)$, which the first option attains, so $\kappa_\alpha(p)=0$. If $J>0$, the global $V(p)$-minimizer must have content
exactly $p$ (any point with $C(u)>p$ and $\Psi_w(u)=V(p)$ would make
$V(p+)\le V(p)$, contradicting $J>0$), so $\kappa_\alpha(p)=0$ if and only
if there exists \emph{some} pair $u_p$ (with $C(u_p)=p$,
$\Psi_w(u_p)=V(p)$) and $v_{p+}$ (with $C(v_{p+})>p$,
$\Psi_w(v_{p+})=V(p+)$) that is \emph{comparable}, $u_p\le v_{p+}$
coordinatewise: exactly in that case $W_p(u_p)\le\Psi_w(v_{p+})=V(p+)$, so
$\alpha\Psi_w(u_p)+(1-\alpha)W_p(u_p)\le\alpha V(p)+(1-\alpha)V(p+)$, and
combined with $\kappa_\alpha(p)\ge0$ this forces equality. Conversely, if
every $V(p)$-minimizer is incomparable with every $V(p+)$-minimizer, then
$W_p(u)$ strictly exceeds $V(p+)$ for every cheapest threshold $u$ with content $p$, giving $\kappa_\alpha(p)>0$.

\emph{Proof of Proposition~\ref{prop:price}.} There are finitely many orders, so it is
enough to find the limit of the smallest cost over them. Tests at thresholds with content
above, equal to and below $p$ reject with probability tending to $1$, $\alpha$ and $0$.
\emph{Case $C(\Delta\mathbf1)>p$, lower bound.} Fix an order and let $s$ be the first
threshold in it with $C(s)\le p$, if there is one. If the cap is rejected and $s$ is
not, or no such $s$ exists, every rejected threshold has content above $p$ and the
reported cost is at least $V(p+)$. If $s$ is rejected, the reported threshold has content
at least $p$ and costs at least $V(p)$, except on an event of vanishing probability. The
probability that $s$ is rejected is at most $\alpha$, and $V(p)\le V(p+)$, so the limit
inferior of the cost is at least $\alpha V(p)+(1-\alpha)V(p+)$.
\emph{Attainment.} If some threshold has content exactly $p$ and cost $V(p)<V(p+)$, test
the cap, then a $V(p+)$-minimizer, then that threshold. The first two reject with
probability tending to $1$ and the third with probability tending to $\alpha$, so the cost
converges to the bound. Otherwise $V(p)=V(p+)$, and the first two tests suffice. The limit over
nested chains is $L^\star_\infty(p)$ by Corollary~\ref{cor:fixedlaw}, and the difference is
$\kappa_\alpha(p)$ by definition.
\emph{Case $C(\Delta\mathbf1)=p$.} The cap is rejected with probability tending to
$\alpha$, and the reported threshold then costs at least $V(p)$ except on an event of
vanishing probability. The limit is therefore at least $\alpha V(p)$, which nested chains
attain. \emph{Case $C(\Delta\mathbf1)<p$.} Every cost tends to $0$. If no threshold has
content exactly $p$, then $V(p)=V(p+)$ whenever $C(\Delta\mathbf1)>p$, so
$\kappa_\alpha(p)=0$. \hfill$\square$

\emph{Proof of the claim in Remark~\ref{rem:whynested}.} If $A$ has a smallest element
$b$, rejection at $b$ implies rejection at every threshold in $A$, and the probability is
$G_{m,r}(C(b))$. Conversely, suppose the probability equals $G_{m,r}(C(b))$ for every law. A
point mass at $x$ gives probability one exactly when $x\le a$ for all $a\in A$, so $b$ must
be the coordinatewise minimum of $A$. Suppose $b\notin A$. Then $A$ contains thresholds with
$a_2=b_2$, all with $a_1>b_1$, and thresholds with $a_2>b_2$. Let $z=(z_1,b_2)$, where
$z_1$ is the smallest first coordinate among the former, and $y=(b_1,y_2)$, where $y_2$
is the smallest second coordinate among the latter. Both are ordered pairs in the grid. Every threshold in $A$ contains $b$
and at least one of $y$ and $z$, and neither $y$ nor $z$ lies below $b$. Take a law with positive
mass at $b$, $y$ and $z$. With positive probability the sample has $r-1$ points at $b$, one
at $z$ and the remaining $m-r\ge1$ at $y$. All tests in $A$ then reject, while only $r-1$
points lie below $b$. Since $r$ points below $b$ always make every test in $A$ reject, the
joint probability is strictly larger than $G_{m,r}(C(b))$, a contradiction. For the number
of states, a nonempty set of pairwise incomparable thresholds $(i,j)$ with
$0\le i\le j\le\Delta$ is a family of strictly nested intervals, in which only the innermost can be a
single point. Such families correspond one to one to nonempty subsets of
$\{0,\ldots,\Delta\}$, through their endpoints. \hfill$\square$

\textbf{One backup.} For $K=1$ every two thresholds are comparable, so $\kappa_\alpha(p)=0$ in both cases.

\paragraph{An example attaining the bound (checked by exhaustive search).} Let $w=(1,1)$, $\alpha=.05$, $p=.75$, and let
$X$ place mass $0.05$ at $(0,4)$, $0.70$ at $(1,1)$, and $0.25$ at $(3,3)$.
Then $V(p)=5$ at $u_p=(1,4)$ (content exactly $0.75$); $V(p+)=6$ at
$v_{p+}=(3,3)$ (content $0.95$); $u_p$ and $v_{p+}$ are \emph{incomparable}
(neither $u_p\le v_{p+}$ nor $v_{p+}\le u_p$); the cheapest threshold with content above $p$ that can follow $u_p$ costs $W_p(u_p)=7$; so it is
better to avoid $u_p$,
$L^\star_\infty(p)=V(p+)=6$ (since $\alpha V(p)+(1-\alpha)W_p(u_p)
=0.05(5)+0.95(7)=6.9>6$), and
$\kappa_\alpha(p)=6-[0.05(5)+0.95(6)]=6-5.95=0.05=\alpha=\alpha J$ with
$J=1$, which is the upper bound of Proposition~\ref{prop:kappabound}.

\paragraph{Which thresholds the regret bound is sensitive to.} Section~\ref{sec:pluginlearning} says that the regret bound is sensitive mainly to thresholds with
content near $p$. Away from $p$, Hoeffding bounds on the binomial tail show that $G_{m,r}(C(u))$ and
$G_{m,r}(\widehat C_T(u))$ are both exponentially close in $m$ to the same limit, $0$ or $1$. Within
distance of order $1/\sqrt m$ of $p$, $G_{m,r}$ changes from near $0$ to near $1$, so small errors in
$\widehat C_T$ matter. Supplementary Appendix~\ref{app:e12b} reports, for each simulation design, the
share of the best chain's thresholds that lie in the band
$\mathcal B_m=\{u:|C(u)-p|<1/\sqrt m\}$. This share is descriptive. It is not the share of the regret
bound that comes from the band, and whether it falls as $m$ grows depends on the design.

\subsection{The learned chain}
\label{app:d7}

\paragraph{Proof of Proposition~\ref{prop:pluginregret}.} The lower bound holds because $\Gamma^\star_{m,r}(C)$ minimizes
$\mathcal L_{m,r}(\cdot;C)$ over every chain, including $\widehat\Gamma_T$.
For the upper bound, write $\mathcal L_{m,r}(\Gamma;C)=c_LG_{m,r}(F_L)-
W_C(\Gamma)$ with $W_C(\Gamma)=\sum_{(u,v)\in\Gamma}R_C(u,v)$
(Equation~\eqref{eq:edgereward}); every chain shares the cap term
$c_LG_{m,r}(F_L)$, so the regret equals $W_C(\Gamma^\star_{m,r}(C))-
W_C(\widehat\Gamma_T)$. Let $\widehat W_T(\Gamma)=\sum_{(u,v)\in\Gamma}
[\Psi_w(v)-\Psi_w(u)]G_{m,r}(\widehat C_T(u))$ be the estimated reward that
$\widehat\Gamma_T$ maximizes. Adding and subtracting $\widehat W_T$ at both
chains,
\begin{equation}
\begin{split}
W_C(\Gamma^\star_{m,r}(C))-W_C(\widehat\Gamma_T)
&= \big[W_C(\Gamma^\star_{m,r}(C))-\widehat W_T(\Gamma^\star_{m,r}(C))\big]
+ \big[\widehat W_T(\Gamma^\star_{m,r}(C))-\widehat W_T(\widehat\Gamma_T)\big]\\
&\quad+ \big[\widehat W_T(\widehat\Gamma_T)-W_C(\widehat\Gamma_T)\big],
\end{split}
\end{equation}
and the middle bracket is $\le0$ because $\widehat\Gamma_T$ maximizes
$\widehat W_T$. For any chain $\Gamma$,
$|W_C(\Gamma)-\widehat W_T(\Gamma)|\le\varepsilon_G\sum_{(u,v)\in\Gamma}
[\Psi_w(v)-\Psi_w(u)]=\varepsilon_G\,c_{\mathrm{range}}$ by telescoping
along the chain, regardless of its shape, so each of the outer two
brackets is bounded by $c_{\mathrm{range}}\varepsilon_G$, giving the
claimed bound.

\paragraph{What a simple concentration bound gives.} By the
mean value theorem, $\varepsilon_G\le L_G\|\widehat C_T-C\|_\infty$ with
$L_G=\sup_cG'_{m,r}(c)$ the $\mathrm{Beta}(r,m-r+1)$ density peak. Hoeffding
plus a union bound over the finite grid gives
$\Pr(\|\widehat C_T-C\|_\infty>\varepsilon)\le2|\mathcal D|
e^{-2n_T\varepsilon^2}$, so with probability at least
$1-2|\mathcal D|e^{-2n_T\varepsilon^2}$ the regret is at most
$2c_{\mathrm{range}}L_G\varepsilon$. When $r/m$ stays away from $0$ and $1$, $L_G=O(\sqrt m)$, so this argument gives regret tending to
zero when $m/n_T\to0$: with $\varepsilon=(L_G\sqrt{n_T})^{-1/2}$, both
$n_T\varepsilon^2=\sqrt{n_T}/L_G\to\infty$ and $L_G\varepsilon=(L_G/\sqrt{n_T})^{1/2}\to0$. When $m$ and $n_T$
grow at the same rate, as in our simulations, $L_G$ grows as fast as the estimation error shrinks and
the bound need not vanish. The bound is wasteful because it applies the steepest slope of
$G_{m,r}$, attained near $p$, to every threshold. Theorem~\ref{thm:separatedregime} avoids this and
needs no condition on $m/n_T$.

\paragraph{Proof of Theorem~\ref{thm:separatedregime}.} Condition on $\{\|\widehat C_T-C\|_\infty\le\delta/2\}$,
which by Hoeffding and a union bound has probability $\ge1-2|\mathcal D|
e^{-n_T\delta^2/2}$ depending on $n_T$ and the fixed constant $\delta$
only, not on $m$. On this event every $\widehat C_T(u)$ stays at least
$\delta/2$ from $p$ on the same side as $C(u)$, so by the binomial tail
Hoeffding bound both $G_{m,r}(C(u))$ and $G_{m,r}(\widehat C_T(u))$ are
within $\exp(-\tfrac12m\delta^2(1-o(1)))$ of the same limiting value
($0$ or $1$), uniformly over the finite grid $\mathcal D$:
$\varepsilon_G\le\kappa(m,\delta):=2\exp(-\tfrac12m\delta^2(1-o(1)))\to0$
as $m\to\infty$. By Proposition~\ref{prop:pluginregret}, regret
$\le2c_{\mathrm{range}}\kappa(m,\delta)\to0$ on this event, whose own
probability $\to1$ as $n_T\to\infty$ at any rate, independent of $m$.

\paragraph{Membership in the limiting optimal set.} When no content equals $p$, $G_{m,r}(C(u))\to\mathbf 1\{C(u)>p\}$ uniformly over $\mathcal D$, so
$W_C(\Gamma)\to W_C^\infty(\Gamma):=
\sum_{(u,v)\in\Gamma}[\Psi_w(v)-\Psi_w(u)]\mathbf 1\{C(u)>p\}$ uniformly over
the finite chain family. The maximizer of $W_C^\infty$ is typically not
unique: above any point with $C(u)>p$ every edge has weight one, so all
routes from that point to the cap tie.

\begin{corollary}[The learned chain is optimal in the limit]
\label{cor:exactrecovery}
Under the assumptions of Theorem~\ref{thm:separatedregime}, with
$\widehat C_T$ the empirical content, let $\mathcal S^\infty$ be the set of
maximizers of $W_C^\infty$. As $m,n_T\to\infty$ at any rates,
$\Pr(\widehat\Gamma_T\in\mathcal S^\infty)\to1$, and for all large $m$ every
optimal chain $\Gamma^\star_{m,r}(C)$ lies in $\mathcal S^\infty$.
\end{corollary}

\begin{proof}
If every chain is in $\mathcal S^\infty$ there is nothing to prove.
Otherwise, since the family is finite,
$g^\infty:=\max_\Gamma W_C^\infty(\Gamma)-\max_{\Gamma\notin\mathcal S^\infty}
W_C^\infty(\Gamma)>0$. For all large $m$,
$\sup_\Gamma|W_C(\Gamma)-W_C^\infty(\Gamma)|<g^\infty/2$, and on the event
$\{\|\widehat C_T-C\|_\infty\le\delta/2\}$, whose probability tends to one,
also $\sup_\Gamma|\widehat W_T(\Gamma)-W_C^\infty(\Gamma)|<g^\infty/2$, by the
bounds in the proof of Theorem~\ref{thm:separatedregime}. Then every chain
outside $\mathcal S^\infty$ has strictly smaller reward, under either
objective, than any chain in $\mathcal S^\infty$.
\end{proof}

The corollary does not say that $\widehat\Gamma_T$ and
$\Gamma^\star_{m,r}(C)$ coincide: at finite $m$ they can be different members
of $\mathcal S^\infty$. It says nothing when every chain is in
$\mathcal S^\infty$, as when all contents are below $p$.

\subsection{Learning when contents are close to the target}
\label{app:d8}

This subsection states and proves the result summarized in
Section~\ref{sec:localchainlimit}.

\textbf{Assumptions.} Fix the finite grid $\mathcal D$ and a triangular
array $C_m$ with $\sqrt m[C_m(u)-p]\to h(u)\in[-\infty,+\infty]$ for every
$u\in\mathcal D$, as in Theorem~\ref{thm:chainlimit}, and suppose
additionally $m/n_T\to\lambda\in[0,\infty)$. The $n_T$ training profiles in
row $m$ are iid from a law with content $C_m$, and $\widehat C_T$ is their
empirical content. Partition the grid into the
\emph{local} thresholds $\mathcal D_{\mathrm{loc}}=\{u:h(u)\in\mathbb
R\}$ and the \emph{separated} thresholds $\mathcal D_+=\{u:h(u)=+\infty\}$,
$\mathcal D_-=\{u:h(u)=-\infty\}$. On $\mathcal D_{\mathrm{loc}}$, assume the covariance $\Sigma_m(u,u')=C_m(u\wedge
u')-C_m(u)C_m(u')$ converges entrywise to a limit $\Sigma$ (automatic
when $C_m$ converges pointwise on all of $\mathcal D$, but not from convergence on
$\mathcal D_{\mathrm{loc}}$ alone, because $u\wedge u'$ may lie outside it).
It is shown below that, under these assumptions,
$\big(G_{m,r_m}(\widehat C_T(u))\big)_{u\in\mathcal D}$ converges jointly in distribution: on $\mathcal D_{\mathrm{loc}}$ it
equals $g_\alpha(h(u)+\sqrt\lambda\,Z(u))$ for $Z\sim N(0,\Sigma)$
(random when $\lambda>0$); on $\mathcal
D_+\cup\mathcal D_-$ it is the deterministic constant $\mathbf1\{u\in
\mathcal D_+\}$. The derivation combines a finite-dimensional central
limit theorem on $\mathcal D_{\mathrm{loc}}$, a variance bound on $\mathcal
D_\pm$, and P\'olya's theorem applied to the calibration curve $G_{m,r_m}(p+\cdot/\sqrt m)$.

\textbf{Reward classes.} The maximizing chain is generally not unique:
chains that differ only above a point of $\mathcal D_+$, or only within
$\mathcal D_-$, earn the same limiting reward. The limit is therefore stated
for classes of chains. The local thresholds of a chain are pairwise
comparable, and $\operatorname{Var}\{Z(u)-Z(u')\}=0$ for comparable local
$u,u'$, so $Z$ takes one common value along all local thresholds of a chain,
almost surely. Define the reward class of $\Gamma$ by three items:
the total cost increment $b_\Gamma$ of its edges leaving $\mathcal D_+$; the
total cost increment $A_\Gamma(\eta)$ of its edges leaving local thresholds
with $h(u)=\eta$, for each $\eta$; and, if there are such edges, the common
value of $Z$ on them, with almost surely equal variables identified.

\begin{theorem}[Local limit for optimal reward classes]
\label{thm:localrandomchain}
Define the random limiting edge reward
$$R^Z_{\infty,\lambda}(u,v)=[\Psi_w(v)-\Psi_w(u)]\times\begin{cases}
g_\alpha\big(h(u)+\sqrt\lambda Z(u)\big), & u\in\mathcal D_{\mathrm{loc}},\\
\mathbf 1\{u\in\mathcal D_+\}, & u\in\mathcal D_+\cup\mathcal D_-,
\end{cases}$$
$W^Z_{\infty,\lambda}(\Gamma)=\sum_{(u,v)\in\Gamma}R^Z_{\infty,\lambda}(u,v)$,
and the deterministic population reward $W_{\infty,h}
(\Gamma)=\sum_{(u,v)\in\Gamma}[\Psi_w(v)-\Psi_w(u)]g_\alpha(h(u))$. Let
$\mathcal R_m:=\mathcal L_{m,r_m}(\widehat\Gamma_T;C_m)-\min_\Gamma
\mathcal L_{m,r_m}(\Gamma;C_m)$ be the learned chain's regret under the
true population objective. Any measurable tie-break may be used for
$\widehat\Gamma_T$.
\begin{enumerate}
\item[(a)] \emph{Value.} $\widehat W_T(\widehat\Gamma_T)\Rightarrow\max_\Gamma
W^Z_{\infty,\lambda}(\Gamma)$.
\item[(b)] \emph{Class.} If $\lambda>0$, two chains satisfy
$W^Z_{\infty,\lambda}(\Gamma)=W^Z_{\infty,\lambda}(\Gamma')$ almost surely
when they share a reward class and with probability zero otherwise. Hence
the maximizers of $W^Z_{\infty,\lambda}$ almost surely form a single reward
class $\mathcal K^Z_\lambda$, and the reward class of $\widehat\Gamma_T$
converges in distribution to $\mathcal K^Z_\lambda$.
\item[(c)] \emph{Regret.} If $\lambda>0$, then
\begin{equation}
\mathcal R_m \;\Rightarrow\; \max_\Gamma W_{\infty,h}(\Gamma) -
W_{\infty,h}\big(\mathcal K^Z_\lambda\big),
\label{eq:populationregretlimit}
\end{equation}
where $W_{\infty,h}(\mathcal K)$ is the common value of $W_{\infty,h}$ on a
reward class, and $\mathbb E\,\mathcal R_m$ converges to the mean of the
right-hand side.
\item[(d)] \emph{No local noise.} If $\lambda=0$, or if no threshold below the
cap is local, then $\mathcal R_m\to0$ in probability.
\end{enumerate}
\end{theorem}

\textbf{Interpretation.} Three kinds of regret should be kept apart. \emph{Finite-sample
regret} is $\mathcal R_m$ at a given sample size, which is what
Section~\ref{sec:simulation} reports. \emph{Limiting regret} is the right-hand side of
Equation~\eqref{eq:populationregretlimit} along a stated sequence of designs.
\emph{Persistent regret} is a limiting regret that is positive with positive
probability. It requires $\lambda>0$ and noise that can move the maximizing class away
from the population maximizers. It occurs in Example~\ref{ex:persistent} and not along
the sequences defined by the 12 simulation designs, as shown at the end of this
subsection. None of these limits says how the learned chain behaves at the sample sizes
simulated.

\paragraph{Construction.} The two groups of thresholds are treated separately, because
$\sqrt m[\widehat C_T(u)-p]$ has a real-valued limit only for local thresholds.

\paragraph{On $\mathcal D_{\mathrm{loc}}$.} Row-$m$ training observations
are drawn iid from a law with lower-orthant content $C_m$; write
$\Sigma_m(u,u'):=C_m(u\wedge u')-C_m(u)C_m(u')$ for the resulting
covariance of the indicator vector $(\mathbf 1\{X\le u\})_{u\in\mathcal
D_{\mathrm{loc}}}$ restricted to $\mathcal D_{\mathrm{loc}}$, and
assume $\Sigma_m\to\Sigma$ entrywise on $\mathcal D_{\mathrm{loc}}$
(this holds whenever $C_m\to C_\infty$
pointwise on all of $\mathcal D$ for some limiting content
function $C_\infty$, with $\Sigma(u,u')=C_\infty(u\wedge u')-
C_\infty(u)C_\infty(u')$). We apply the
Lindeberg--Feller central limit theorem. By the Cram\'er--Wold device it suffices to treat linear
combinations; the summands are uniformly bounded, so the Lindeberg condition
holds whenever the limiting variance is positive, and when it is zero, as
happens for comparable points, Chebyshev's inequality gives the degenerate limit. Hence
$\sqrt{n_T}[\widehat C_T(u)-
C_m(u)]_{u\in\mathcal D_{\mathrm{loc}}}\Rightarrow Z\sim N(0,\Sigma)$
jointly on $\mathcal D_{\mathrm{loc}}$. Combining with the
deterministic local shift by Slutsky, rescaled by $\sqrt{m/n_T}\to
\sqrt\lambda$,
\begin{equation}
\sqrt m\big[\widehat C_T(u)-p\big] \;\Rightarrow\; h(u)+\sqrt\lambda\,Z(u)
\qquad\text{jointly across }u\in\mathcal D_{\mathrm{loc}}.
\end{equation}

\paragraph{On $\mathcal D_\pm$.} Fix $u\in\mathcal D_+$ (the case $u\in
\mathcal D_-$ is symmetric). Here $C_m(u)$ need not converge to any fixed
limit --- $u\in\mathcal D_+$ only requires $\sqrt m[C_m(u)-p]\to+\infty$,
which allows $C_m(u)$ itself to drift --- so no fixed Gaussian limit for
$\sqrt{n_T}[\widehat C_T(u)-C_m(u)]$ need exist, and no such limit is
claimed. Instead, a direct variance bound suffices: $\widehat C_T(u)$ is
an average of $n_T$ iid Bernoulli$(C_m(u))$ indicators, so
$\operatorname{Var}\{\sqrt{n_T}[\widehat C_T(u)-C_m(u)]\}=C_m(u)(1-C_m(u))
\le1/4$ for every $m$. By Chebyshev's inequality, $\sqrt{n_T}[\widehat
C_T(u)-C_m(u)]=O_p(1)$ uniformly in $m$ (for any $\varepsilon>0$,
$\Pr(|\sqrt{n_T}[\widehat C_T(u)-C_m(u)]|>M)\le1/(4M^2)<\varepsilon$ for
$M$ large enough, independent of $m$), and since $\sqrt{m/n_T}\to
\sqrt\lambda<\infty$, $\sqrt m[\widehat C_T(u)-C_m(u)]=\sqrt{m/n_T}\cdot
\sqrt{n_T}[\widehat C_T(u)-C_m(u)]=O_p(1)$ --- no $C_\infty$ or fixed
limiting variance is needed on $\mathcal D_+$ or $\mathcal D_-$. Since
$\sqrt m[C_m(u)-p]\to+\infty$ by definition of $u\in\mathcal D_+$, for any
fixed $K<\infty$ and $\varepsilon>0$ there is $M_\varepsilon<\infty$ with
$\Pr(|\sqrt m[\widehat C_T(u)-C_m(u)]|>M_\varepsilon)<\varepsilon$ for all
large $m$, and $\sqrt m[C_m(u)-p]>K+M_\varepsilon$ eventually, giving
$\Pr(\sqrt m[\widehat C_T(u)-p]>K)>1-\varepsilon$ eventually: that is,
$\sqrt m[\widehat C_T(u)-p]\to+\infty$ in probability.

\paragraph{Uniform convergence of the calibration curve.} Define
$f_m:\mathbb R\to[0,1]$ by $f_m(x):=0$ for $x\le-p\sqrt m$,
$f_m(x):=G_{m,r_m}(p+x/\sqrt m)$ for $-p\sqrt m\le x\le(1-p)\sqrt m$, and
$f_m(x):=1$ for $x\ge(1-p)\sqrt m$. This function is nondecreasing from $0$ to $1$ on $\mathbb R$.
The pointwise limit (Section~\ref{sec:unifiedlimit})
gives $f_m(x)\to g_\alpha(x)$ for every fixed $x\in\mathbb R$ (the
boundary points $\mp p\sqrt m,(1-p)\sqrt m\to\mp\infty$, so every fixed
$x$ eventually falls in the interior region where the pointwise limit was
established), and $g_\alpha$ is a continuous CDF
($0\le g_\alpha\le1$, continuous, nondecreasing, with $g_\alpha(\pm\infty)
=0,1$ by construction). P\'olya's theorem --- pointwise
convergence of a sequence of distribution functions to a \emph{continuous}
distribution function on $\mathbb R$ is automatically uniform on
$\mathbb R$ --- therefore applies to $f_m\to g_\alpha$.

\paragraph{Combining the pieces.} On $\mathcal D_{\mathrm{loc}}$, the
extended continuous mapping theorem (e.g.\ \citealp[Theorem~18.11]{vanderVaart1998};
valid for a uniformly convergent sequence of functions applied to a tight,
converging-in-distribution argument) gives,
jointly over $u\in\mathcal D_{\mathrm{loc}}$,
\begin{equation}
G_{m,r_m}\big(\widehat C_T(u)\big) \;\Rightarrow\;
g_\alpha\big(h(u)+\sqrt\lambda\,Z(u)\big) \qquad (u\in\mathcal D_{\mathrm{loc}}).
\end{equation}
On $\mathcal D_+$, uniform convergence $f_m\to g_\alpha$ together with
$\sqrt m[\widehat C_T(u)-p]\to+\infty$ in probability and $g_\alpha(+\infty)=1$ gives
$$G_{m,r_m}\big(\widehat C_T(u)\big)=f_m\big(\sqrt m[\widehat C_T(u)-p]\big)
\xrightarrow{\ p\ } 1 \qquad (u\in\mathcal D_+),$$
and symmetrically $\xrightarrow{\ p\ }0$ for $u\in\mathcal D_-$.

Since the limits on $\mathcal D_+\cup\mathcal D_-$ are constants, the full vector
$\big(G_{m,r_m}(\widehat C_T(u))\big)_{u\in\mathcal D}$ converges jointly in distribution to the vector that
equals $g_\alpha(h(u)+\sqrt\lambda Z(u))$ on $\mathcal D_{\mathrm{loc}}$ and $\mathbf 1\{u\in\mathcal D_+\}$
elsewhere. Any randomness in the limit comes from the local thresholds.

\paragraph{Two facts about the local thresholds.} Write
$\sigma^2=p(1-p)$. For $u,u'\in\mathcal D_{\mathrm{loc}}$, $C_m(u)\to p$ and
$C_m(u')\to p$, so $c(u,u'):=\lim_m C_m(u\wedge u')$ exists because
$\Sigma_m$ converges, $\operatorname{Var}Z(u)=\sigma^2>0$, and
$\operatorname{Var}\{Z(u)-Z(u')\}=2\{p-c(u,u')\}$. If $u\le u'$ then
$u\wedge u'=u$, so $c(u,u')=p$ and $Z(u)=Z(u')$ almost surely. Since the
thresholds of a chain are pairwise comparable, $Z$ has one common value
$\zeta_\Gamma\sim N(0,\sigma^2)$ on all local thresholds of $\Gamma$. With
$b_\Gamma$ and $A_\Gamma(\eta)$ as defined above,
almost surely
\begin{equation}
W^Z_{\infty,\lambda}(\Gamma)=b_\Gamma+\sum_\eta A_\Gamma(\eta)\,
g_\alpha(\eta+\sqrt\lambda\,\zeta_\Gamma),\qquad
W_{\infty,h}(\Gamma)=b_\Gamma+\sum_\eta A_\Gamma(\eta)\,g_\alpha(\eta).
\label{eq:classreward}
\end{equation}
Chains in one reward class therefore have almost surely equal
$W^Z_{\infty,\lambda}$ and equal $W_{\infty,h}$.

\begin{lemma}[Different reward classes almost never tie]
\label{lem:notie}
Let $\lambda>0$ and $0<p<1$. If $\Gamma$ and $\Gamma'$ are in different
reward classes, then
$\Pr\{W^Z_{\infty,\lambda}(\Gamma)=W^Z_{\infty,\lambda}(\Gamma')\}=0$.
\end{lemma}
\begin{proof}
Put $f_\Gamma(t)=\sum_\eta A_\Gamma(\eta)g_\alpha(\eta+\sqrt\lambda t)$. If
$A_\Gamma\ne0$, then $f_\Gamma$ is strictly increasing, since
$A_\Gamma\ge0$ and $g_\alpha$ is strictly increasing.

\emph{Case 1: at most one common value is involved,} because
$A_\Gamma=0$, or $A_{\Gamma'}=0$, or $\zeta_\Gamma=\zeta_{\Gamma'}$ almost
surely. Let $\zeta$ be that value. The reward difference is
$F(\zeta)=b+\sum_\eta d_\eta g_\alpha(\eta+\sqrt\lambda\zeta)$ with
$b=b_\Gamma-b_{\Gamma'}$ and $d=A_\Gamma-A_{\Gamma'}$, and $(b,d)\ne0$. If
$d=0$, then $F\equiv b\ne0$. If $d\ne0$, then
\[
F'(t)=\frac{\sqrt\lambda}{\sigma}\,
e^{-\lambda t^2/(2\sigma^2)+\sqrt\lambda z_{1-\alpha}t/\sigma}
\sum_\eta d_\eta k_\eta\,e^{-\eta\sqrt\lambda\,t/\sigma^2},
\qquad k_\eta>0.
\]
Exponentials with distinct rates are linearly independent, so $F'\not\equiv0$.
Hence $F$ is a nonconstant real-analytic function, its zeros are countable,
and $\zeta$ has a density.

\emph{Case 2: $A_\Gamma,A_{\Gamma'}\ne0$ and the common values $\zeta,\zeta'$
are not almost surely equal.} They are jointly normal with equal variances
and correlation $\rho<1$, and the difference is
$b+f_\Gamma(\zeta)-f_{\Gamma'}(\zeta')$. If $\rho=-1$, then $\zeta'=-\zeta$
and the difference is strictly increasing in $\zeta$, so it has at most one
zero. If $|\rho|<1$, then given $\zeta'$ the variable $\zeta$ has a density
and the difference is strictly increasing in $\zeta$, so the conditional
probability of a zero is $0$.
\end{proof}

\paragraph{Proof of Theorem~\ref{thm:localrandomchain}.}
Let $y_m=(\widehat W_T(\Gamma))_\Gamma$ and
$y=(W^Z_{\infty,\lambda}(\Gamma))_\Gamma$, vectors indexed by the finite chain
family. Each coordinate is a fixed linear combination of
$(G_{m,r_m}(\widehat C_T(u)))_u$, so the joint convergence proved above gives
$y_m\Rightarrow y$.

\emph{(a)} The maximum of finitely many coordinates is continuous.

\emph{(b)} The first statement is Equation~\eqref{eq:classreward} and
Lemma~\ref{lem:notie}. There are finitely many pairs of chains, so almost
surely all maximizers of $W^Z_{\infty,\lambda}$ lie in one class. For a
reward vector $y'$ let $S(y')$ be its set of maximizers. Every $y$ has a
neighborhood on which $S(y')\subseteq S(y)$. Fix a class $\mathcal K$ and let
$\underline\varphi(y')$ and $\overline\varphi(y')$ be the minimum and maximum
over $\Gamma\in S(y')$ of the indicator that $\Gamma$ is in $\mathcal K$. Both
are continuous, and equal to each other, at every $y$ whose maximizers lie in
one class. By the continuous mapping theorem both
$\underline\varphi(y_m)$ and $\overline\varphi(y_m)$ converge in distribution
to $\mathbf1\{\mathcal K^Z_\lambda=\mathcal K\}$. The indicator that
$\widehat\Gamma_T$ is in $\mathcal K$ lies between them for any tie-break, so
its mean converges to $\Pr(\mathcal K^Z_\lambda=\mathcal K)$.

\emph{(c)} The cap term is common to all chains, so $\mathcal R_m=\max_\Gamma
W_{C_m}(\Gamma)-W_{C_m}(\widehat\Gamma_T)$. By Theorem~\ref{thm:chainlimit},
$W_{C_m}\to W_{\infty,h}$ uniformly over the finite family, hence
$\mathcal R_m=\max_\Gamma W_{\infty,h}(\Gamma)-W_{\infty,h}(\widehat\Gamma_T)
+o(1)$ with a deterministic remainder. The value
$W_{\infty,h}(\widehat\Gamma_T)$ depends on $\widehat\Gamma_T$ only through its
class, which takes finitely many values and converges by (b). Slutsky's
theorem gives the limit in distribution, and $0\le\mathcal R_m\le
c_{\mathrm{range}}$ gives convergence of means.

\emph{(d)} In both cases $W^Z_{\infty,\lambda}=W_{\infty,h}$ is deterministic,
so $\max_\Gamma|\widehat W_T(\Gamma)-W_{C_m}(\Gamma)|\to0$ in probability.
Since $\widehat\Gamma_T$ maximizes $\widehat W_T$, $0\le\mathcal R_m\le
2\max_\Gamma|\widehat W_T(\Gamma)-W_{C_m}(\Gamma)|$. \hfill$\square$

\begin{example}[Persistent regret can occur]
\label{ex:persistent}
This example is not one of the simulation designs. Take $K=2$, $\Delta=3$,
$w=(1,1)$, $p=\frac34$ and $m=n_T$, so $\lambda=1$. Let $X=(1,3)$ with
probability $a_m=\frac14$, $X=(2,2)$ with probability
$b_m=\frac14-1/\sqrt m$ (for $m\ge16$), and $X=(1,2)$ otherwise. For $u=(1,3)$ and
$v=(2,2)$, $C_m(u)=1-b_m=p+1/\sqrt m$ and $C_m(v)=1-a_m=p$, so $h(u)=1$ and
$h(v)=0$, while $C_m(1,2)\to\frac12<p$ and $C_m(2,3)=1$. Every maximal chain passes through exactly one of $u$ and $v$, and only that choice affects the
limiting reward of an optimal chain. Here
$\operatorname{Var}\{Z(u)-Z(v)\}=2(\frac34-\frac12)=\frac12$, so
\[
\mathcal R_m\Rightarrow\{g_\alpha(1)-g_\alpha(0)\}\,
\mathbf1\{Z(v)-Z(u)>1\},
\]
which is positive with probability $\Phi(-\sqrt2)=0.0786$. For $\alpha=.05$
the limiting mean regret is $0.0548$.
\end{example}

\paragraph{Limiting regret along the 12 simulation designs.} Extend each
design by its own definition: the law is fixed, except that the near-target design has
$\pi_2(n)=p+0.75/\sqrt n$. The limiting regret is zero in all 12.
\begin{itemize}
\item \emph{The four ordinary designs, crossing path, same-marginal A and B, too few backups, cap too
low, and just below target:} the law is
fixed and no grid point has content exactly $p$, so there is no local threshold
and part (d), or Theorem~\ref{thm:separatedregime}, applies.
\item \emph{Near target:} $C_m(u)=\pi_2(n)F(u)$, where $F(u)<1$ is the fixed
probability that the two backups, when both exist, are within $u$. Hence
$C_m(u)\to pF(u)<p$ and $h\equiv-\infty$, so part (d) applies. Because
$1-F(\Delta\mathbf 1)$ is below $10^{-17}$, this limit is not informative about
the sample sizes simulated, and no finite-sample rate is derived.
\item \emph{Exactly at target:} every point is either separated below $p$ or has
content exactly $p$, and no point is in $\mathcal D_+$. Then
$W^Z_{\infty,\lambda}(\Gamma)=A_\Gamma(0)\,g_\alpha(\sqrt\lambda\,\zeta)$ with
one $\zeta$ for all chains, so for every value of $\zeta$ the maximizers are
the chains with the largest $A_\Gamma(0)$, which also maximize $W_{\infty,h}$.
\end{itemize}

\section{Ranked backup responses: endpoint examples and marginal estimators}
\label{app:ladder-supp}

\subsection{Endpoint behaviour of $Q_k$}

For $p<\pi_k$, $Q_k(p)=h_k(p/\pi_k)=F_k^{-1}(p)$. At the endpoint:
\begin{align}
p>\pi_k &\implies Q_k(p)=+\infty; \\
p=\pi_k &\implies \text{finite iff } H_k \text{ attains a finite upper endpoint } x_k^* \text{ with } H_k(x_k^*)=1,\notag\\
&\phantom{\implies} \text{ in which case } Q_k(\pi_k)=x_k^*; \text{ otherwise } +\infty.
\end{align}
Inverting
$F_1\ge\dots\ge F_K$ reverses the inequality, so $Q_1(p)\le\dots\le Q_K(p)$ wherever finite.

\subsection{Empirical marginal estimators}
\label{app:estimators}

For paired profiles $X_i=(X_{i1},\ldots,X_{iK})$, write the availability
indicator $A_{ik}=\mathbbm{1}\{J_i\ge k\}$ and define
\begin{align}
\widehat\pi_k
  &=\frac{1}{n}\sum_{i=1}^n A_{ik}, \\
\widehat F_k(x)
  &=\frac{1}{n}\sum_{i=1}^n\mathbbm{1}\{X_{ik}\le x\},
    \qquad x<+\infty, \\
\widehat H_k(x)
  &=\frac{\widehat F_k(x)}{\widehat\pi_k},
    \qquad \widehat\pi_k>0, \\
\widehat Q_k(p)
  &=\inf\{x:\widehat F_k(x)\ge p\}.
\label{eq:marginalestimators}
\end{align}
For finite $x$, observations with $X_{ik}=+\infty$ contribute zero to
$\widehat F_k(x)$. The final infimum uses the lower endpoint at ties. Thus
$\widehat Q_k(p)=+\infty$ whenever $p>\widehat\pi_k$. At
$p=\widehat\pi_k>0$, the empirical quantile equals the largest finite
observed rank-$k$ deterioration; if $\widehat\pi_k=0$, no positive content level is attainable.

\subsection{The estimates are ordered automatically}

Because $X_{ik}\le X_{i,k+1}$ in every profile, for every finite $x$ and every
single observation $\mathbbm{1}\{X_{ik}\le x\}\ge\mathbbm{1}\{X_{i,k+1}\le
x\}$. Averaging gives $\hat F_k(x)\ge\hat F_{k+1}(x)$ at
every $x$, and $x\to\infty$ gives $\hat\pi_k\ge\hat\pi_{k+1}$.
No
correction is needed to enforce this order. It relies on complete profiles, and would not hold for
models fitted separately to each rank.

\subsection{Conditional quantiles need not be ordered}
\label{app:samev}

The ordering $h_k(v)\le h_{k+1}(v)$ is false in general,
because $\{A_k=1\}$ and $\{A_{k+1}=1\}$ are different conditioning
populations. Take $\pi_1=1$ with $H_1=U[0,10]$, and $\pi_2=0.4$ with
$H_2=U[0,5]$. On their full supports,
\begin{align}
F_1(x) &= \begin{cases} 0 & x<0 \\ x/10 & 0\le x\le 10 \\ 1 & x\ge10 \end{cases} \\
F_2(x) &= \begin{cases} 0 & x<0 \\ 0.08x & 0\le x\le 5 \\ 0.4 & x\ge5 \end{cases}
\end{align}
with the remaining rank-2 mass $1-\pi_2=0.6$ at $+\infty$. Then $F_1(x)\ge F_2(x)$ at every finite $x$, so this is a valid ordered
profile. Yet
\begin{equation}
h_1(v)=10v \;>\; 5v = h_2(v) \qquad \text{for every } v>0,
\end{equation}
while for every $p<0.4$
\begin{equation}
Q_1(p)=10p \;<\; 12.5p = Q_2(p).
\end{equation}
The conditional quantiles are in the wrong order for every $v$, while the unconditional ones are in
the right order. Any ordering constraint should therefore be imposed on $F_k$ and not on $h_k$.

\refstepcounter{section}
\section*{Supplementary Appendix \thesection\ --- Simulation design and full results}
\label{app:sim}
\setcounter{table}{0}

\subsection{Settings}

\begin{table}[htbp]
\centering
\caption{Simulation settings.}
\begin{adjustbox}{max width=\textwidth}
\begin{tabular}{lr}
\toprule
setting & value \\
\midrule
designs & 12 \\
sample sizes $n$ & 400, 1600 \\
replications per design and sample size & 400 \\
target content $p$ & 0.75 \\
$\alpha$ & 0.05 \\
$\beta$ (filtered chain only) & 0.05 \\
$\Delta$ & 40 \\
weights $w$ & $(1,1)$ \\
grid size & 861 \\
random seed & 20260910 \\
\bottomrule
\end{tabular}
\end{adjustbox}
\end{table}

The application uses a different target, $p=0.35$.

\subsection{The twelve designs}

\subsubsection{The eight designs with a common generator}

For these eight designs, let $J\in\{0,1,2\}$ be the
number of backups, with
\[
\Pr(J=0)=1-\pi_1,\qquad
\Pr(J=1)=\pi_1-\pi_2,\qquad
\Pr(J=2)=\pi_2.
\]
The ordered profile is $(+\infty,+\infty)$ when $J=0$, $(G_1,+\infty)$
when $J=1$, and $(G_1,G_1+G_2)$ when $J=2$.  For the two-backup branch,
an increment of scale $s$ has support $g=0,\ldots,\Delta+1$, where
\begin{align*}
\Pr(G=0)&=1-S_s(1),\\
\Pr(G=g)&=S_s(g)-S_s(g+1), &&1\le g\le\Delta,\\
\Pr(G=\Delta+1)&=S_s(\Delta+1).
\end{align*}
with $S_s(k)=\exp(-k/s)$ for the light family and
$S_s(k)=(1+k/s)^{-1.3}$ for the heavy family.  The value $\Delta+1$ stands for all
increments above $\Delta$, which no threshold on the grid contains.  Conditional on $J=2$,
\[
\Pr(G_1=a,G_2=b)=(1-\rho)p_a p_b+\rho p_a\mathbbm{1}\{a=b\},
\]
where $p_g=\Pr(G=g)$; $\rho=0$ gives independent increments and $\rho>0$ a shared draw.  Conditional on $J=1$, $G_1$ uses the same tail family with
scale $3s$.  Only the near-target design depends on
$n$, through $\pi_2(n)=p+0.75/\sqrt n$.

Table~\ref{tab:dgp-panel-a} reports the parameters, the content $c_D$ of the cap and the cost
$V(p)$ of the cheapest adequate threshold.

\begin{table}[htbp]
\centering
\scriptsize
\caption{Parameters of the eight designs with a common generator. Cap contents are exact, rounded for
display. ``---'': no threshold on the grid is adequate.}
\label{tab:dgp-panel-a}
\begin{adjustbox}{max width=\textwidth}
\begin{tabular}{lrrrrrrr}
\toprule
Design & tail & scale & $\rho$ & $\pi_1$ & $\pi_2$ & cap $c_D$ & $V(p)$ \\
\midrule
Light tail, independent & light & 2.0 & 0.00 & 0.995 & 0.980 & 0.9800 & 8.0 \\
Light tail, shared & light & 2.0 & 0.85 & 0.995 & 0.980 & 0.9800 & 7.0 \\
Heavy tail, independent & heavy & 1.0 & 0.00 & 0.995 & 0.980 & 0.9640 & 7.0 \\
Heavy tail, shared & heavy & 1.0 & 0.85 & 0.995 & 0.980 & 0.9626 & 6.0 \\
Near target & light & 0.5 & 0.85 & 0.990 & $p+0.75/\sqrt n$ & $0.7875/0.76875^\dagger$ & $3.0/3.0^\dagger$ \\
Just below target & heavy & 1.0 & 0.00 & 0.950 & 0.750 & 0.7378 & --- \\
Too few backups & light & 2.0 & 0.00 & 0.900 & 0.650 & 0.6500 & --- \\
Cap too low & light & 30.0 & 0.85 & 0.995 & 0.980 & 0.4785 & --- \\
\bottomrule
\end{tabular}
\end{adjustbox}
\par\smallskip
\raggedright\footnotesize $\dagger$ Values are $n=400/n=1600$, respectively.
\end{table}

\begin{table}[htbp]
\centering
\scriptsize
\caption{Cost of the cheapest adequate threshold in the four discrete designs, defined in
Appendix~\ref{app:e14}.}
\label{tab:dgp-panel-b}
\begin{adjustbox}{max width=\textwidth}
\begin{tabular}{lr}
\toprule
Design & $V(p)$ \\
\midrule
Exactly at target & 6.0 \\
Crossing path & 4.0 \\
Same-marginal A & 4.0 \\
Same-marginal B & 4.0 \\
\bottomrule
\end{tabular}
\end{adjustbox}
\end{table}

\begin{table}[htbp]
\centering
\caption{Calibration constants. $m=n/2$ is the calibration size after splitting and $r$ the critical count.
$q$ and $\ell$ are used only by the filtered chain (Appendix~\ref{app:m2l-supp}).}
\begin{adjustbox}{max width=\textwidth}
\begin{tabular}{rrrrrrr}
\toprule
$n$ & $m$ & $r$ (half) & $r$ (full sample) & $r$ (Bonferroni, full sample) & $q$ & $\ell=2p-q$ \\
\midrule
400 & 200 & 161 & 315 & 333 & 0.845449 & 0.654551 \\
1600 & 800 & 621 & 1229 & 1267 & 0.799129 & 0.700871 \\
\bottomrule
\end{tabular}
\end{adjustbox}
\end{table}

\subsection{Procedures}

Table~\ref{tab:poppop} gives the expected cost of the best nested chain in each design, computed from the
true $C$.

\begin{table}[htbp]
\centering
\small
\caption{Procedures and the data they use.}
\begin{adjustbox}{max width=\textwidth}
\begin{tabular}{p{3.4cm}p{6.4cm}p{4.2cm}}
\toprule
procedure & construction & data used \\
\midrule
Bonferroni grid & cheapest threshold whose count reaches the critical count after a Bonferroni correction over all
861 thresholds & whole sample, no split \\
Staircase, half sample & fixed path $P_t=(\lfloor t/2\rfloor,\lceil t/2\rceil)$ & calibration half only \\
Staircase, full sample & the same path & whole sample \\
Running-maximum chain & Algorithm~\ref{alg:two} without the filter in Step 3 & training half, calibration half \\
Filtered chain & Algorithm~\ref{alg:two} & training half, calibration half \\
Learned chain & $\widehat\Gamma_T$ of Equation~\eqref{eq:pluginchain}, rebuilt in every replication & training
half, calibration half \\
Best nested chain & $\Gamma^\star_{m,r}(C)$ of Theorem~\ref{thm:maxweightchain}; a reference, not a procedure & true
$C$, calibration half \\
\bottomrule
\end{tabular}
\end{adjustbox}
\end{table}

The staircase contains every equal-tolerance threshold $(d,d)$ and the thresholds $(d,d+1)$ between
them. A chain with equal tolerances only is obtained by deleting the latter, which can only raise the
cost of the certified threshold, so it is not studied separately. The half-sample staircase returns a
threshold with unequal tolerances in 82.4\% of the replications in which it certifies.

\subsection{The running-maximum and filtered chains}
\label{app:m2l-supp}

Both chains are built from the empirical content on the training half,
\begin{equation}
\widehat C_T(u)=\frac{1}{n_T}\sum_{i\in T}\mathbbm{1}\{X_i\le u\},
\qquad u\in\mathcal D.
\end{equation}
Go through the thresholds from cheapest to most expensive, breaking ties lexicographically, and keep
each one whose estimated content is larger than that of every threshold kept so far. These thresholds
need not be nested. To obtain a chain, replace each by the coordinatewise maximum of itself and all
those kept before it, remove repetitions, and add $u_{\min}$ at the start and the cap at the end where
missing. This is the running-maximum chain.

It has a weakness. A cheap threshold with content far below $p$ can be kept, and the coordinatewise
maximum then carries it forward. In the crossing-path design, with probability $0.2$ on $(0,3)$ and
$0.8$ on $(2,2)$, the best threshold is $(2,2)$, with cost $4$. The cheaper threshold $(0,3)$ has
content only $0.2$, but if it is kept, the chain contains $(2,3)$ and not $(2,2)$.

The filtered chain avoids this by first dropping thresholds with estimated content below a level
$\ell$. Let $m=n-\lfloor n/2\rfloor$ and let $r_\alpha\le m$ be the critical count of
Section~\ref{sec:calibration}. For a given $\beta\in(0,1)$, let $q$ solve
$\Pr\{\operatorname{Bin}(m,q)\le r_\alpha-1\}=\beta$. This is the content at which certification
succeeds with probability $1-\beta$. We set $\ell=2p-q$, as far below $p$ as $q$ is above it. This is a
convention fixed before seeing data and has no optimality property.

\begin{algorithm}[H]
\caption{The filtered chain and its calibration}
\label{alg:two}
\textbf{Input:} paired observations $X_1,\ldots,X_n$; ordered grid
$\mathcal D$; $p,\alpha,\beta,\Delta,w$; $\mathcal D$ sorted by cost, then lexicographically.
\textbf{Output:} $u\in\mathcal D$, or refuse.

\renewcommand{\labelenumi}{\arabic{enumi}:}
\begin{enumerate}
\item Split into training $T$ (size $n_T=\lfloor n/2\rfloor$) and
calibration $C$ (size $m=n-n_T$). Compute the critical count
$r=\min\{j\in\{1,\ldots,m+1\}:\Pr\{\operatorname{Bin}(m,p)\ge j\}\le\alpha\}$;
if $r=m+1$, refuse.
\item Solve $\Pr\{\operatorname{Bin}(m,q)\le r-1\}=\beta$ and set
$\ell=2p-q$.
\item Compute $\widehat C_T(u)=n_T^{-1}\sum_{i\in T}\mathbf 1\{X_i\le u\}$
over $\mathcal D$. Drop every $u$ with
$\widehat C_T(u)<\ell$. Go through the rest in the sorted order and keep each $u$ whose
$\widehat C_T(u)$ exceeds that of all earlier ones.
\item Prepend the grid minimum $(0,0)$, take the running componentwise
maximum, remove consecutive duplicates, and append $(\Delta,\Delta)$ if
not already terminal. Call the resulting nested chain
$u(0),\ldots,u(t_{\max})$.
\item For each calibration observation set
$S_i=\min\{t:X_i\le u(t)\}$, with $S_i=+\infty$ if no such $t$ exists.
\item Let $s$ be the $r$-th smallest of the scores $S_i$. Return $u(s)$ if $s<+\infty$; otherwise refuse.
\end{enumerate}
\end{algorithm}

Theorem~\ref{thm:falsecert} applies to both chains. A critical count $r\le m$ exists if and only if
$p^m\le\alpha$.

\subsection{Common samples}

In each replication all procedures are applied to the same simulated sample, and those that split it use
the same training and calibration halves. Random streams are derived from the seed 20260910, the design,
$n$ and the replication number.

\subsection{Error and refusal rates, all designs}
\label{app:e7}

The false-certification rate is the frequency with which a procedure certifies a threshold whose true
content is below $p$. A refusal is not an error. No observed rate exceeds $\alpha$ in any design, which
is consistent with Theorem~\ref{thm:falsecert}. This concerns the maximum rate and does not rank the procedures: at
$n=400$ the learned chain has a higher rate than the half-sample staircase in the light-tail shared
design ($0.045$ against $0.000$) and a lower one in the light-tail independent design ($0.003$ against
$0.025$).

\begin{table}[htbp]
\centering
\footnotesize
\setlength{\tabcolsep}{5pt}
\caption{Refusal rates, all 12 designs. Each entry is $n=400$ / $n=1600$, from 400 replications. ``Half'' and
``full'' refer to the calibration sample of the staircase.}
\label{tab:e7-refusal}
\begin{adjustbox}{max width=\textwidth}
\begin{tabular}{@{}lccccccc@{}}
\toprule
Design & Bonferroni & Staircase, full & Staircase, half & Running max. & Filtered & Best nested & Learned \\
\midrule
Light tail, independent & 0.000 / 0.000 & 0.000 / 0.000 & 0.000 / 0.000 & 0.000 / 0.000 & 0.000 / 0.000 & 0.000 / 0.000 & 0.000 / 0.000 \\
Light tail, shared & 0.000 / 0.000 & 0.000 / 0.000 & 0.000 / 0.000 & 0.000 / 0.000 & 0.000 / 0.000 & 0.000 / 0.000 & 0.000 / 0.000 \\
Heavy tail, independent & 0.000 / 0.000 & 0.000 / 0.000 & 0.000 / 0.000 & 0.000 / 0.000 & 0.000 / 0.000 & 0.000 / 0.000 & 0.000 / 0.000 \\
Heavy tail, shared & 0.000 / 0.000 & 0.000 / 0.000 & 0.000 / 0.000 & 0.000 / 0.000 & 0.000 / 0.000 & 0.000 / 0.000 & 0.000 / 0.000 \\
Near target & 0.998 / 0.988 & 0.495 / 0.400 & 0.713 / 0.650 & 0.713 / 0.650 & 0.713 / 0.650 & 0.713 / 0.650 & 0.713 / 0.650 \\
Just below target & 1.000 / 1.000 & 0.985 / 0.993 & 0.980 / 0.990 & 0.980 / 0.990 & 0.980 / 0.990 & 0.980 / 0.990 & 0.980 / 0.990 \\
Too few backups & 1.000 / 1.000 & 1.000 / 1.000 & 1.000 / 1.000 & 1.000 / 1.000 & 1.000 / 1.000 & 1.000 / 1.000 & 1.000 / 1.000 \\
Cap too low & 1.000 / 1.000 & 1.000 / 1.000 & 1.000 / 1.000 & 1.000 / 1.000 & 1.000 / 1.000 & 1.000 / 1.000 & 1.000 / 1.000 \\
Exactly at target & 1.000 / 1.000 & 0.955 / 0.955 & 0.970 / 0.950 & 0.970 / 0.950 & 0.970 / 0.950 & 0.970 / 0.950 & 0.970 / 0.950 \\
Crossing path & 0.000 / 0.000 & 0.000 / 0.000 & 0.000 / 0.000 & 0.000 / 0.000 & 0.000 / 0.000 & 0.000 / 0.000 & 0.000 / 0.000 \\
Same-marginal A & 0.000 / 0.000 & 0.000 / 0.000 & 0.000 / 0.000 & 0.000 / 0.000 & 0.000 / 0.000 & 0.000 / 0.000 & 0.000 / 0.000 \\
Same-marginal B & 0.000 / 0.000 & 0.000 / 0.000 & 0.000 / 0.000 & 0.000 / 0.000 & 0.000 / 0.000 & 0.000 / 0.000 & 0.000 / 0.000 \\
\bottomrule
\end{tabular}
\end{adjustbox}
\end{table}

\begin{table}[htbp]
\centering
\footnotesize
\setlength{\tabcolsep}{5pt}
\caption{False-certification rates, all 12 designs. Each entry is $n=400$ / $n=1600$, from 400 replications.
The nominal level is $\alpha=.05$.}
\label{tab:e7}
\begin{adjustbox}{max width=\textwidth}
\begin{tabular}{@{}lccccccc@{}}
\toprule
Design & Bonferroni & Staircase, full & Staircase, half & Running max. & Filtered & Best nested & Learned \\
\midrule
Light tail, independent & 0.000 / 0.000 & 0.020 / 0.003 & 0.025 / 0.020 & 0.003 / 0.000 & 0.005 / 0.003 & 0.000 / 0.000 & 0.003 / 0.000 \\
Light tail, shared & 0.000 / 0.000 & 0.000 / 0.000 & 0.000 / 0.000 & 0.043 / 0.033 & 0.045 / 0.033 & 0.045 / 0.033 & 0.045 / 0.033 \\
Heavy tail, independent & 0.000 / 0.000 & 0.000 / 0.000 & 0.007 / 0.000 & 0.030 / 0.025 & 0.030 / 0.022 & 0.007 / 0.000 & 0.013 / 0.003 \\
Heavy tail, shared & 0.000 / 0.000 & 0.025 / 0.003 & 0.028 / 0.015 & 0.010 / 0.007 & 0.010 / 0.007 & 0.020 / 0.010 & 0.018 / 0.010 \\
Near target & 0.000 / 0.000 & 0.000 / 0.000 & 0.000 / 0.000 & 0.000 / 0.000 & 0.000 / 0.000 & 0.000 / 0.000 & 0.000 / 0.000 \\
Just below target & 0.000 / 0.000 & 0.015 / 0.007 & 0.020 / 0.010 & 0.020 / 0.010 & 0.020 / 0.010 & 0.020 / 0.010 & 0.020 / 0.010 \\
Too few backups & 0.000 / 0.000 & 0.000 / 0.000 & 0.000 / 0.000 & 0.000 / 0.000 & 0.000 / 0.000 & 0.000 / 0.000 & 0.000 / 0.000 \\
Cap too low & 0.000 / 0.000 & 0.000 / 0.000 & 0.000 / 0.000 & 0.000 / 0.000 & 0.000 / 0.000 & 0.000 / 0.000 & 0.000 / 0.000 \\
Exactly at target & 0.000 / 0.000 & 0.000 / 0.000 & 0.000 / 0.000 & 0.000 / 0.000 & 0.000 / 0.000 & 0.000 / 0.000 & 0.000 / 0.000 \\
Crossing path & 0.000 / 0.000 & 0.000 / 0.000 & 0.000 / 0.000 & 0.000 / 0.000 & 0.000 / 0.000 & 0.000 / 0.000 & 0.000 / 0.000 \\
Same-marginal A & 0.000 / 0.000 & 0.000 / 0.000 & 0.000 / 0.000 & 0.000 / 0.000 & 0.000 / 0.000 & 0.000 / 0.000 & 0.000 / 0.000 \\
Same-marginal B & 0.000 / 0.000 & 0.000 / 0.000 & 0.000 / 0.000 & 0.000 / 0.000 & 0.000 / 0.000 & 0.000 / 0.000 & 0.000 / 0.000 \\
\bottomrule
\end{tabular}
\end{adjustbox}
\end{table}

The largest rate is 0.045, shared by the filtered, best nested and learned chains in the light-tail shared
design at $n=400$. The running-maximum chain has 0.043 there. These rates check the implementation; validity
itself follows from Theorem~\ref{thm:falsecert}.

\subsection{Costs, all designs}
\label{app:e8}

\begin{table}[htbp]
\centering
\small
\caption{Expected cost of the best nested chain, $\mathcal L_{m,r}(\Gamma^\star_{m,r}(C);C)$, computed exactly from
the true $C$, with nothing charged for a refusal. Same-marginal A and B have the same value here; this is a
coincidence and does not follow from their equal marginals. Where no threshold is adequate, the
probability of certifying tends to zero for every chain.}
\label{tab:poppop}
\begin{adjustbox}{max width=\textwidth}
\begin{tabular}{lrrr}
\toprule
Design & $n=400$ & $n=1600$ \\
\midrule
Crossing path & 4.528 & 4.044 \\
Near target & 1.411 & 1.814 \\
Heavy tail, independent & 9.774 & 8.237 \\
Heavy tail, shared & 7.251 & 6.021 \\
Light tail, independent & 9.410 & 8.655 \\
Light tail, shared & 8.973 & 8.685 \\
Just below target & 0.862 & 0.425 \\
Exactly at target & \multicolumn{2}{c}{0.243 / 0.275} \\
Same-marginal A / B & \multicolumn{2}{c}{4.000 (both $n$)} \\
Cap too low / too few backups & \multicolumn{2}{c}{0.000 (never certified)} \\
\bottomrule
\end{tabular}
\end{adjustbox}
\end{table}

\begin{table}[htbp]
\centering
\small
\caption{Mean cost of the certified threshold in the replications in which a threshold is certified, for the designs of
Table~\ref{tab:popobjregret}.}
\label{tab:realized}
\begin{adjustbox}{max width=\textwidth}
\begin{tabular}{lrrrrr}
\toprule
Design ($n$) & Staircase, half & Running max. & Filtered & Best nested & Learned \\
\midrule
Crossing path (400) & 4.548 & 5.000 & 4.548 & 4.548 & 4.548 \\
Crossing path (1600) & 4.037 & 5.000 & 4.037 & 4.037 & 4.037 \\
Near target (400) & 5.217 & 9.957 & 9.957 & 4.713 & 6.991 \\
Near target (1600) & 6.629 & 10.907 & 10.907 & 5.793 & 7.800 \\
Heavy tail, independent (400) & 9.910 & 10.088 & 10.088 & 9.740 & 9.875 \\
Heavy tail, shared (400) & 8.440 & 7.510 & 7.510 & 7.300 & 7.320 \\
Light tail, independent (400) & 9.752 & 9.602 & 9.610 & 9.375 & 9.420 \\
Light tail, shared (400) & 10.742 & 9.220 & 9.217 & 8.957 & 8.990 \\
\bottomrule
\end{tabular}
\end{adjustbox}
\end{table}

Table~\ref{tab:e8} covers all designs. Each entry averages over the replications in which that procedure
certifies, so procedures are averaged over different samples where certification is uncertain. ``---''
means that no adequate threshold exists or that the procedure never certifies.

\begin{table}[htbp]
\centering
\footnotesize
\setlength{\tabcolsep}{5pt}
\caption{Excess cost, all 12 designs: mean cost of the certified threshold minus $V(p)$. Each entry is $n=400$ /
$n=1600$.}
\label{tab:e8}
\begin{adjustbox}{max width=\textwidth}
\begin{tabular}{@{}lccccc@{}}
\toprule
Design & Bonferroni & Staircase, full & Staircase, half & Running max. & Filtered \\
\midrule
Light tail, independent & 2.188 / 1.055 & 1.218 / 0.998 & 1.752 / 1.018 & 1.603 / 0.667 & 1.610 / 0.752 \\
Light tail, shared & 2.580 / 1.998 & 3.385 / 2.615 & 3.743 / 3.138 & 2.220 / 1.748 & 2.217 / 1.748 \\
Heavy tail, independent & 4.492 / 2.005 & 1.873 / 0.930 & 2.910 / 1.420 & 3.087 / 1.452 & 3.087 / 1.455 \\
Heavy tail, shared & 3.047 / 0.110 & 1.367 / 0.995 & 2.440 / 0.995 & 1.510 / 0.110 & 1.510 / 0.110 \\
Near target & 0.000 / 4.200 & 2.267 / 3.692 & 2.217 / 3.629 & 6.957 / 7.907 & 6.957 / 7.907 \\
Just below target & --- / --- & --- / --- & --- / --- & --- / --- & --- / --- \\
Too few backups & --- / --- & --- / --- & --- / --- & --- / --- & --- / --- \\
Cap too low & --- / --- & --- / --- & --- / --- & --- / --- & --- / --- \\
Exactly at target & --- / --- & 1.000 / 1.000 & 1.000 / 1.000 & 0.000 / 0.000 & 6.167 / 0.000 \\
Crossing path & 0.948 / 0.198 & 0.268 / 0.003 & 0.547 / 0.037 & 1.000 / 1.000 & 0.547 / 0.037 \\
Same-marginal A & 0.000 / 0.000 & 1.000 / 1.000 & 1.000 / 1.000 & 0.000 / 0.000 & 0.000 / 0.000 \\
Same-marginal B & 0.000 / 0.000 & 1.000 / 1.000 & 1.000 / 1.000 & 0.000 / 0.000 & 0.000 / 0.000 \\
\bottomrule
\end{tabular}
\end{adjustbox}
\end{table}

\begin{table}[htbp]
\centering
\footnotesize
\setlength{\tabcolsep}{4pt}
\caption{Number of replications behind each entry of Table~\ref{tab:e8}, for designs in which it is not 400. Entries are $n=400$ / $n=1600$.}
\label{tab:e8-cofinite}
\begin{adjustbox}{max width=\textwidth}
\begin{tabular}{@{}lccccc@{}}
\toprule
Design & Bonferroni & Staircase, full & Staircase, half & Running max. & Filtered \\
\midrule
Near target & 1 / 5 & 202 / 240 & 115 / 140 & 115 / 140 & 115 / 140 \\
Just below target & 0 / 0 & 0 / 0 & 0 / 0 & 0 / 0 & 0 / 0 \\
Too few backups & 0 / 0 & 0 / 0 & 0 / 0 & 0 / 0 & 0 / 0 \\
Cap too low & 0 / 0 & 0 / 0 & 0 / 0 & 0 / 0 & 0 / 0 \\
Exactly at target & 0 / 0 & 18 / 18 & 12 / 20 & 12 / 20 & 12 / 20 \\
\bottomrule
\end{tabular}
\end{adjustbox}
\end{table}

\clearpage
\subsection{Paired comparisons in the remaining designs}
\label{app:e10}
\label{app:e13}

Table~\ref{tab:pairedboundary} compares the filtered chain with the running-maximum chain and with the
half-sample staircase in designs not covered by Table~\ref{tab:realized}. Differences are taken over
the replications in which both procedures certify. Where there are few of these, the intervals are very wide
and carry little information.

\begin{table}[htbp]
\centering
\caption{Paired differences in the cost of the certified threshold. ``Pairs'' is the number of replications in which
both procedures certify. It is zero in the designs with too few backups and with too low a cap,
which are omitted.}
\label{tab:pairedboundary}
\small
\textbf{Panel A. Filtered chain minus running-maximum chain}\\[2pt]
\begin{adjustbox}{max width=\textwidth}
\begin{tabular}{lrrrrl}
\toprule
Design & $n$ & pairs & mean diff. & MC SE & 95\% MC interval \\
\midrule
Near target & 400 & 115 & $+0.0000$ & 0.0000 & $[+0.000, +0.000]$ \\
Near target & 1600 & 140 & $+0.0000$ & 0.0000 & $[+0.000, +0.000]$ \\
Just below target & 400 & 8 & $+0.0000$ & 0.0000 & $[+0.000, +0.000]$ \\
Just below target & 1600 & 4 & $+0.0000$ & 0.0000 & $[+0.000, +0.000]$ \\
Exactly at target & 400 & 12 & $+6.1667$ & 6.1667 & $[-5.920, +18.253]$ \\
Exactly at target & 1600 & 20 & $+0.0000$ & 0.0000 & $[+0.000, +0.000]$ \\
Same-marginal A & 400 & 400 & $+0.0000$ & 0.0000 & $[+0.000, +0.000]$ \\
Same-marginal A & 1600 & 400 & $+0.0000$ & 0.0000 & $[+0.000, +0.000]$ \\
Same-marginal B & 400 & 400 & $+0.0000$ & 0.0000 & $[+0.000, +0.000]$ \\
Same-marginal B & 1600 & 400 & $+0.0000$ & 0.0000 & $[+0.000, +0.000]$ \\
\bottomrule
\end{tabular}
\end{adjustbox}

\bigskip
\textbf{Panel B. Filtered chain minus half-sample staircase}\\[2pt]
\begin{adjustbox}{max width=\textwidth}
\begin{tabular}{lrrrrl}
\toprule
Design & $n$ & pairs & mean diff. & MC SE & 95\% MC interval \\
\midrule
Near target & 400 & 115 & $+4.7391$ & 1.6852 & $[+1.436, +8.042]$ \\
Near target & 1600 & 140 & $+4.2786$ & 1.5069 & $[+1.325, +7.232]$ \\
Just below target & 400 & 8 & $+13.0000$ & 3.9143 & $[+5.328, +20.672]$ \\
Just below target & 1600 & 4 & $+3.5000$ & 1.7078 & $[+0.153, +6.847]$ \\
Exactly at target & 400 & 12 & $+5.1667$ & 6.1667 & $[-6.920, +17.253]$ \\
Exactly at target & 1600 & 20 & $-1.0000$ & 0.0000 & $[-1.000, -1.000]$ \\
Same-marginal A & 400 & 400 & $-1.0000$ & 0.0000 & $[-1.000, -1.000]$ \\
Same-marginal A & 1600 & 400 & $-1.0000$ & 0.0000 & $[-1.000, -1.000]$ \\
Same-marginal B & 400 & 400 & $-1.0000$ & 0.0000 & $[-1.000, -1.000]$ \\
Same-marginal B & 1600 & 400 & $-1.0000$ & 0.0000 & $[-1.000, -1.000]$ \\
\bottomrule
\end{tabular}
\end{adjustbox}

\end{table}

\subsection{Exploratory diagnostic: thresholds close to the target}
\label{app:e12b}

This diagnostic is exploratory and post hoc. It was computed after the simulation results were known, on the
same designs, and it does not identify a cause. For each design, Table~\ref{tab:e12b} gives the share of the
thresholds on the best nested chain whose content lies within $1/\sqrt m$ of $p$, that is, in the band
$\mathcal B_m$. Next to it is the mean difference in realized cost between the learned chain and the best
nested chain, over the replications in which both certify. This is not the regret of
Section~\ref{sec:cost}. Regret is an exact expected difference and cannot be negative; a difference in realized
costs can be.

\begin{table}[htbp]
\centering
\small
\caption{Share of the best nested chain's thresholds with content within $1/\sqrt m$ of $p$, and realized cost of the
learned chain minus that of the best nested chain. Percentages in brackets are the replications in which both
certify. Four designs are omitted: in same-marginal A and B the two chains coincide, and with too few backups or
too low a cap every procedure refuses.}
\label{tab:e12b}
\begin{adjustbox}{max width=\textwidth}
\begin{tabular}{lrrrr}
\toprule
Design & $n$ & smallest $|C(u)-p|$ & share in band & cost difference (both certify) \\
\midrule
Crossing path & 400 & 0.050 & 0.012 & 0.000 (100\%) \\
Crossing path & 1600 & 0.050 & 0.000 & 0.000 (100\%) \\
Light tail, independent & 400 & 0.021 & 0.037 & 0.045 (100\%)\\
Light tail, independent & 1600 & 0.021 & 0.025 & $-$0.005 (100\%) \\
Light tail, shared & 400 & 0.003 & 0.037 & 0.033 (100\%) \\
Light tail, shared & 1600 & 0.003 & 0.037 & 0.005 (100\%) \\
Heavy tail, independent & 400 & 0.010 & 0.074 & 0.135 (100\%) \\
Heavy tail, independent & 1600 & 0.010 & 0.037 & 0.055 (100\%) \\
Heavy tail, shared & 400 & 0.011 & 0.074 & 0.020 (100\%) \\
Heavy tail, shared & 1600 & 0.011 & 0.037 & 0.000 (100\%) \\
Just below target & 400 & 0.012 & 0.778 & 1.750 (2.0\%) \\
Just below target & 1600 & 0.012 & 0.580 & 1.000 (1.0\%) \\
Near target & 400 & 0.023 & 0.975 & 2.278 (28.8\%) \\
Near target & 1600 & 0.004 & 0.963 & 2.007 (35.0\%) \\
Exactly at target & 400 & 0.000 & 0.926 & 0.000 (3.0\%) \\
Exactly at target & 1600 & 0.000 & 0.926 & 0.000 (5.0\%) \\
\bottomrule
\end{tabular}
\end{adjustbox}
\end{table}

In crossing path and the four ordinary designs, at most 8\% of the chain lies in the band, the cost
difference is below 0.15, and both chains always certify. In the three designs close to the target,
58--98\% of the chain lies in the band and certification is rare. In two of them the cost difference is an
order of magnitude larger. The exactly-at-target design is an exception: 92.6\% of the chain lies in the band, yet
the difference is zero at both sample sizes (on 3\% and 5\% of replications), and so is the regret
(Table~\ref{tab:e8b}). Its thresholds in the band all have content exactly $p$, so there is nothing to choose
between them. A large share in the band thus accompanies every large cost difference here but does not imply
one. The designs with a large share are also those in which certification is rare, so the diagnostic cannot
separate the two.

\subsection{Regret, all designs}
\label{app:e8b}

Table~\ref{tab:e8b} extends Table~\ref{tab:popobjregret} to all designs and both sample sizes, and
Table~\ref{tab:e8bse} gives the standard errors.

\begin{table}[htbp]
\centering
\small
\setlength{\tabcolsep}{4pt}
\caption{Mean regret over 400 replications, all 12 designs. The best nested chain has regret zero by definition and
is not shown. Boldface marks the lowest value in each row, with ties at three decimals.}
\label{tab:e8b}
\begin{adjustbox}{max width=\textwidth}
\begin{tabular}{lrrrr}
\toprule
Design ($n$) & Staircase, half & Running max. & Filtered & Learned \\
\midrule
Crossing path (400) & \textbf{0.000} & 0.472 & \textbf{0.000} & \textbf{0.000} \\
Crossing path (1600) & \textbf{0.000} & 0.956 & \textbf{0.000} & \textbf{0.000} \\
Near target (400) & \textbf{0.148} & 2.027 & 2.027 & 0.798 \\
Near target (1600) & \textbf{0.256} & 1.204 & 1.204 & 0.491 \\
Just below target (400) & \textbf{0.010} & 0.162 & 0.162 & 0.024 \\
Just below target (1600) & 0.00431 & 0.028 & 0.028 & \textbf{0.00351} \\
Heavy tail, independent (400) & 0.165 & 0.356 & 0.357 & \textbf{0.152} \\
Heavy tail, independent (1600) & 0.151 & 0.163 & 0.166 & \textbf{0.046} \\
Heavy tail, shared (400) & 1.117 & 0.263 & 0.262 & \textbf{0.056} \\
Heavy tail, shared (1600) & 0.971 & 0.081 & 0.081 & \textbf{0.003} \\
Light tail, independent (400) & 0.362 & 0.199 & 0.203 & \textbf{0.053} \\
Light tail, independent (1600) & 0.359 & 0.040 & 0.116 & \textbf{0.007} \\
Light tail, shared (400) & 1.751 & 0.253 & 0.250 & \textbf{0.027} \\
Light tail, shared (1600) & 1.458 & 0.109 & 0.106 & \textbf{0.012} \\
Exactly at target (400) & 0.041 & \textbf{0.000} & 0.007 & \textbf{0.000} \\
Exactly at target (1600) & 0.046 & \textbf{0.000} & \textbf{0.000} & \textbf{0.000} \\
Same-marginal A (400) & 1.000 & \textbf{0.000} & \textbf{0.000} & \textbf{0.000} \\
Same-marginal A (1600) & 1.000 & \textbf{0.000} & \textbf{0.000} & \textbf{0.000} \\
Same-marginal B (400) & 1.000 & \textbf{0.000} & \textbf{0.000} & \textbf{0.000} \\
Same-marginal B (1600) & 1.000 & \textbf{0.000} & \textbf{0.000} & \textbf{0.000} \\
Cap too low (400) & \textbf{0.000} & \textbf{0.000} & \textbf{0.000} & \textbf{0.000} \\
Cap too low (1600) & \textbf{0.000} & \textbf{0.000} & \textbf{0.000} & \textbf{0.000} \\
Too few backups (400) & \textbf{0.000} & \textbf{0.000} & \textbf{0.000} & \textbf{0.000} \\
Too few backups (1600) & \textbf{0.000} & \textbf{0.000} & \textbf{0.000} & \textbf{0.000} \\
\bottomrule
\end{tabular}
\end{adjustbox}
\end{table}

\begin{table}[htbp]
\centering
\small
\setlength{\tabcolsep}{4pt}
\caption{Monte Carlo standard errors of the entries of Table~\ref{tab:e8b}. An entry of $0.0000$ is below
$5\times10^{-5}$. The staircase does not depend on the sample, so its standard errors are exactly zero.}
\label{tab:e8bse}
\begin{adjustbox}{max width=\textwidth}
\begin{tabular}{lrrrr}
\toprule
Design ($n$) & Staircase, half & Running max. & Filtered & Learned \\
\midrule
Crossing path (400) & 0.0000 & 0.0000 & 0.0000 & 0.0000 \\
Crossing path (1600) & 0.0000 & 0.0000 & 0.0000 & 0.0000 \\
Near target (400) & 0.0000 & 0.1357 & 0.1357 & 0.0534 \\
Near target (1600) & 0.0000 & 0.0634 & 0.0634 & 0.0288 \\
Just below target (400) & 0.0000 & 0.0035 & 0.0035 & 0.0010 \\
Just below target (1600) & 0.0000 & 0.0006 & 0.0006 & 0.0002 \\
Heavy tail, independent (400) & 0.0000 & 0.0149 & 0.0149 & 0.0079 \\
Heavy tail, independent (1600) & 0.0000 & 0.0070 & 0.0070 & 0.0033 \\
Heavy tail, shared (400) & 0.0000 & 0.0115 & 0.0115 & 0.0027 \\
Heavy tail, shared (1600) & 0.0000 & 0.0129 & 0.0129 & 0.0002 \\
Light tail, independent (400) & 0.0000 & 0.0082 & 0.0084 & 0.0041 \\
Light tail, independent (1600) & 0.0000 & 0.0047 & 0.0083 & 0.0009 \\
Light tail, shared (400) & 0.0000 & 0.0178 & 0.0179 & 0.0011 \\
Light tail, shared (1600) & 0.0000 & 0.0101 & 0.0101 & 0.0013 \\
Exactly at target (400) & 0.0000 & 0.0000 & 0.0075 & 0.0000 \\
Exactly at target (1600) & 0.0000 & 0.0000 & 0.0000 & 0.0000 \\
Same-marginal A (400) & 0.0000 & 0.0000 & 0.0000 & 0.0000 \\
Same-marginal A (1600) & 0.0000 & 0.0000 & 0.0000 & 0.0000 \\
Same-marginal B (400) & 0.0000 & 0.0000 & 0.0000 & 0.0000 \\
Same-marginal B (1600) & 0.0000 & 0.0000 & 0.0000 & 0.0000 \\
Cap too low (400) & 0.0000 & 0.0000 & 0.0000 & 0.0000 \\
Cap too low (1600) & 0.0000 & 0.0000 & 0.0000 & 0.0000 \\
Too few backups (400) & 0.0000 & 0.0000 & 0.0000 & 0.0000 \\
Too few backups (1600) & 0.0000 & 0.0000 & 0.0000 & 0.0000 \\
\bottomrule
\end{tabular}
\end{adjustbox}
\end{table}

\subsection{Learned chain against the full-sample staircase: cost identity and further results}
\label{app:decomp}

This subsection supports Section~\ref{sec:fullsample}. It is a post hoc reanalysis of the same simulated samples.

Let $I_N=G_{N,r_N}(c_D)$ be the certification probability at calibration size $N$ and,
when $I_N>0$, let $K_N(\Gamma)=\mathcal L_{N,r_N}(\Gamma;C)/I_N$ be the expected cost
given certification. Write $m=n/2$, $\Gamma_{\mathrm F}$ for the staircase, and
\[
A=\min_\Gamma K_n(\Gamma),\quad A_m=\min_\Gamma K_m(\Gamma),\quad
B=\mathbb E\,K_n(\widehat\Gamma_T),\quad
C_{\mathrm L}=\mathbb E\,K_m(\widehat\Gamma_T),\quad
D=K_n(\Gamma_{\mathrm F}),
\]
with expectations over the training sample. If $I_m,I_n>0$, then
\begin{equation}
C_{\mathrm L}-D=
\underbrace{(C_{\mathrm L}-A_m)}_{\text{learning error}}
+\underbrace{(A_m-A)}_{\text{fewer calibration profiles}}
-\underbrace{(D-A)}_{\text{inefficiency of the staircase}}.
\label{eq:decomp}
\end{equation}
The terms telescope. The first and third are nonnegative because $A_m$ and $A$ are
minima. The second can have either sign. An equivalent form is
$C_{\mathrm L}-D=(B-A)+(C_{\mathrm L}-B)-(D-A)$, where $C_{\mathrm L}-B=(A_m-A)+\{(C_{\mathrm L}-A_m)-(B-A)\}$
includes an interaction. The quantity $B$ gives the learned chain $n$ fresh calibration
profiles in addition to its training profiles. It is an analytical counterfactual and
not a procedure available with $n$ profiles.

\begin{table}[htbp]
\centering
\small
\caption{Decomposition of the cost difference, conditional on certification. Averages
over 400 training samples. $^\dagger$In the near-target design certification is uncertain and
the two calibration sizes certify in different samples, so the splitting term also
reflects which samples are certified. Its negative sign is not a benefit of
splitting.}
\label{tab:decomp}
\begin{adjustbox}{max width=\textwidth}
\begin{tabular}{@{}lrrrrrrr@{}}\toprule
Design & $n$ & $C_{\mathrm L}-D$ & Learning & Splitting & Interaction & Staircase gap & Three-term learning\\
& & & $B-A$ & $A_m-A$ & & $D-A$ & $C_{\mathrm L}-A_m$\\\midrule
Light tail, independent & 400 & $+0.228$ & 0.037 & 0.448 & $+0.016$ & 0.273 & 0.053\\
Light tail, independent & 1600 & $-0.331$ & 0.002 & 0.260 & $+0.005$ & 0.599 & 0.007\\
Light tail, shared & 400 & $-1.428$ & 0.022 & 0.211 & $+0.005$ & 1.666 & 0.027\\
Light tail, shared & 1600 & $-0.931$ & 0.022 & 0.150 & $-0.009$ & 1.093 & 0.012\\
Heavy tail, independent & 400 & $+0.987$ & 0.133 & 0.981 & $+0.019$ & 0.145 & 0.152\\
Heavy tail, independent & 1600 & $+0.300$ & 0.037 & 0.381 & $+0.008$ & 0.127 & 0.046\\
Heavy tail, shared & 400 & $+0.012$ & 0.032 & 0.895 & $+0.024$ & 0.938 & 0.056\\
Heavy tail, shared & 1600 & $-0.963$ & 0.000 & 0.025 & $+0.002$ & 0.991 & 0.003\\
Crossing path & 400 & $+0.284$ & 0.000 & 0.284 & $+0.000$ & 0.000 & 0.000\\
Crossing path & 1600 & $+0.043$ & 0.000 & 0.043 & $+0.000$ & 0.000 & 0.000\\
Same-marginal A & 400 & $-1.000$ & 0.000 & 0.000 & $+0.000$ & 1.000 & 0.000\\
Same-marginal A & 1600 & $-1.000$ & 0.000 & 0.000 & $+0.000$ & 1.000 & 0.000\\
Same-marginal B & 400 & $-1.000$ & 0.000 & 0.000 & $+0.000$ & 1.000 & 0.000\\
Same-marginal B & 1600 & $-1.000$ & 0.000 & 0.000 & $+0.000$ & 1.000 & 0.000\\
Near target$^\dagger$ & 400 & $+2.074$ & 2.568 & $-$0.038 & $+0.035$ & 0.492 & 2.604\\
Near target$^\dagger$ & 1600 & $+0.547$ & 1.476 & $-$0.135 & $+0.037$ & 0.831 & 1.513\\
\bottomrule\end{tabular}

\end{adjustbox}
\end{table}

\begin{table}[htbp]
\centering
\small
\caption{Designs in which both procedures always certify: regret at each procedure's
own calibration size, exact expected cost, and realized cost in the 400 paired
replications.}
\label{tab:certain}
\begin{adjustbox}{max width=\textwidth}
\begin{tabular}{@{}lrrrrrrrr@{}}\toprule
& & \multicolumn{2}{c}{Regret at own size} & \multicolumn{3}{c}{Expected cost (exact)} & \multicolumn{2}{c@{}}{Realized cost, 400 pairs}\\
\cmidrule(lr){3-4}\cmidrule(lr){5-7}\cmidrule(l){8-9}
Design & $n$ & Learned & Staircase & Learned & Staircase & Difference (SE) & Learned / Staircase & Paired difference (SE)\\\midrule
Light tail, independent & 400 & 0.053 & 0.273 & 9.463 & 9.235 & $+0.228$ (0.004) & 9.42 / 9.22 & $+0.20$ (0.04)\\
Light tail, independent & 1600 & 0.007 & 0.599 & 8.662 & 8.993 & $-0.331$ (0.001) & 8.62 / 9.00 & $-0.37$ (0.03)\\
Light tail, shared & 400 & 0.027 & 1.666 & 9.000 & 10.428 & $-1.428$ (0.001) & 8.99 / 10.38 & $-1.40$ (0.06)\\
Light tail, shared & 1600 & 0.012 & 1.093 & 8.697 & 9.627 & $-0.931$ (0.001) & 8.66 / 9.62 & $-0.95$ (0.06)\\
Heavy tail, independent & 400 & 0.152 & 0.145 & 9.925 & 8.938 & $+0.987$ (0.008) & 9.88 / 8.87 & $+1.00$ (0.07)\\
Heavy tail, independent & 1600 & 0.046 & 0.127 & 8.283 & 7.983 & $+0.300$ (0.003) & 8.31 / 7.93 & $+0.39$ (0.04)\\
Heavy tail, shared & 400 & 0.056 & 0.938 & 7.306 & 7.294 & $+0.012$ (0.003) & 7.32 / 7.37 & $-0.05$ (0.08)\\
Heavy tail, shared & 1600 & 0.003 & 0.991 & 6.024 & 6.987 & $-0.963$ (0.000) & 6.03 / 7.00 & $-0.97$ (0.02)\\
Crossing path & 400 & 0.000 & 0.000 & 4.528 & 4.244 & $+0.284$ (0.000) & 4.55 / 4.27 & $+0.28$ (0.03)\\
Crossing path & 1600 & 0.000 & 0.000 & 4.044 & 4.001 & $+0.043$ (0.000) & 4.04 / 4.00 & $+0.04$ (0.01)\\
Same-marginal A & 400 & 0.000 & 1.000 & 4.000 & 5.000 & $-1.000$ (0.000) & 4.00 / 5.00 & $-1.00$ (0.00)\\
Same-marginal A & 1600 & 0.000 & 1.000 & 4.000 & 5.000 & $-1.000$ (0.000) & 4.00 / 5.00 & $-1.00$ (0.00)\\
Same-marginal B & 400 & 0.000 & 1.000 & 4.000 & 5.000 & $-1.000$ (0.000) & 4.00 / 5.00 & $-1.00$ (0.00)\\
Same-marginal B & 1600 & 0.000 & 1.000 & 4.000 & 5.000 & $-1.000$ (0.000) & 4.00 / 5.00 & $-1.00$ (0.00)\\
\bottomrule\end{tabular}

\end{adjustbox}
\end{table}

\begin{table}[htbp]
\centering
\small
\caption{Designs in which certification is uncertain or impossible. ``False'': no
threshold on the grid has content at least $p$, so every certification is an error and its cost
is not interpretable. The last column gives the realized difference in replications
certified by both procedures, with their number in brackets.}
\label{tab:uncertain}
\begin{adjustbox}{max width=\textwidth}
\begin{tabular}{@{}lrrrrrrrr@{}}\toprule
& & \multicolumn{2}{c}{Certification (exact)} & \multicolumn{2}{c}{Refusal (exact)} & \multicolumn{2}{c}{Cost given certification} & Realized paired diff.\\
\cmidrule(lr){3-4}\cmidrule(lr){5-6}\cmidrule(lr){7-8}
Design & $n$ & Learned & Staircase & Learned & Staircase & Learned & Staircase & (SE) [pairs]\\\midrule
Near target & 400 & 0.306 & 0.529 & 0.694 & 0.471 & 7.210 (0.174) & 5.136 & $+2.17$ (0.84) [100]\\
Near target & 1600 & 0.324 & 0.538 & 0.676 & 0.462 & 7.105 (0.089) & 6.558 & $+1.49$ (0.78) [122]\\
Exactly at target & 400 & 0.041 & 0.045 & 0.959 & 0.955 & 6.000 (0.000) & 7.000 & $-1.00$ (0.00) [4]\\
Exactly at target & 1600 & 0.046 & 0.049 & 0.954 & 0.951 & 6.000 (0.000) & 7.000 & $-1.00$ (0.00) [7]\\
Just below target & 400 & 0.017 & 0.012 & 0.983 & 0.988 & false & false & ---\\
Just below target & 1600 & 0.007 & 0.003 & 0.993 & 0.997 & false & false & ---\\
Too few backups & 400 & 0.000 & 0.000 & 1.000 & 1.000 & false & false & ---\\
Too few backups & 1600 & 0.000 & 0.000 & 1.000 & 1.000 & false & false & ---\\
Cap too low & 400 & 0.000 & 0.000 & 1.000 & 1.000 & false & false & ---\\
Cap too low & 1600 & 0.000 & 0.000 & 1.000 & 1.000 & false & false & ---\\
\bottomrule\end{tabular}

\end{adjustbox}
\end{table}

In the near-target design with $n=400$, both procedures certify in 100 replications, only the
learned one in 15 and only the staircase in 102; with $n=1600$ the numbers are 122, 18
and 118. The staircase's mean cost is $4.30$ where both certify and $6.22$ where only
it does ($5.84$ and $7.58$ at $n=1600$). At $n=1600$ the learned chain's expected
conditional cost exceeds the staircase's in $24\%$ of training samples, and the median
difference is $-0.32$ while the mean is $+0.55$: the average loss there comes from a
minority of poor chains.

\subsection{Post hoc sensitivity: staircases with other slopes}
\label{app:slope}

The staircase in Section~\ref{sec:fullsample} raises $u_1$ and $u_2$ together. For slope
$s$ define the maximal chain
\[
P^{(s)}_t=(i_t,\,t-i_t),\qquad i_t=\max\{\lfloor t/(s+1)\rfloor,\;t-\Delta\},\qquad t=0,\ldots,2\Delta,
\]
so that $u_2$ rises $s$ times as fast as $u_1$ until it reaches $\Delta$. Slope 1 is the
original staircase. Slopes 2 and 3 were added after the designs and all results were
known. They are a sensitivity check, not prespecified benchmarks, and no slope is
recommended. In the shared designs the second increment usually equals the first, so
$X_2$ is typically near $2X_1$, and in the same-marginal laws the cheapest adequate
threshold is $(1,3)$. Slope 2 therefore suits those designs by construction, and slope 1
does not.

Costs are exact, so no new samples were drawn. The learned chain's cost is the average
over the 400 simulated training samples and is the only source of simulation error. All
staircases end at the cap and calibrate on the same $n$ profiles, so they certify in
the same samples, and their conditional costs can be compared with each other directly.
In Panel B this is not true of the learned chain, and the break-even refusal cost should
be used instead.

\begin{table}[htbp]
\centering
\small
\caption{Learned chain (trained on $n/2$, calibrated on $n/2$) against staircases of
slope 1, 2 and 3 calibrated on all $n$ profiles, all 12 designs. Post hoc. Negative
differences favor the learned chain. Same-marginal A and B are identical in every entry.
\emph{Panel B:} the break-even value is the refusal cost above which the staircase is
cheaper. ``---'': no threshold has content $p$ or more, so any certification is an error
and its cost is not interpretable. \emph{Panel C:} probability of certifying a threshold
with content below $p$; the learned chain's is the frequency in 400 replications, the
staircases' are exact. Designs not listed have probability below $0.0001$ for every
procedure.}
\label{tab:slope}
\begin{adjustbox}{max width=\textwidth}
\begin{tabular}{@{}lrrrrrrrrr@{}}\toprule
\multicolumn{10}{@{}l}{\emph{Panel A. All procedures always certify}}\\\midrule
& & & \multicolumn{3}{c}{Staircase, slope} & \multicolumn{3}{c}{Learned minus staircase} &\\\cmidrule(lr){4-6}\cmidrule(lr){7-9}
Design & $n$ & Learned & 1 & 2 & 3 & 1 & 2 & 3 & SE\\\midrule
Light tail, independent & 400 & 9.463 & 9.235 & 9.286 & 11.887 & $+0.228$ & $+0.177$ & $-2.424$ & 0.004\\
Light tail, independent & 1600 & 8.662 & 8.993 & 9.001 & 11.866 & $-0.331$ & $-0.339$ & $-3.205$ & 0.001\\
Light tail, shared & 400 & 9.000 & 10.428 & 8.834 & 11.618 & $-1.428$ & $+0.166$ & $-2.618$ & 0.001\\
Light tail, shared & 1600 & 8.697 & 9.627 & 8.756 & 11.225 & $-0.931$ & $-0.059$ & $-2.528$ & 0.001\\
Heavy tail, independent & 400 & 9.925 & 8.938 & 9.462 & 11.128 & $+0.987$ & $+0.463$ & $-1.203$ & 0.008\\
Heavy tail, independent & 1600 & 8.283 & 7.983 & 8.765 & 9.637 & $+0.300$ & $-0.481$ & $-1.354$ & 0.003\\
Heavy tail, shared & 400 & 7.306 & 7.294 & 6.415 & 8.378 & $+0.012$ & $+0.891$ & $-1.072$ & 0.003\\
Heavy tail, shared & 1600 & 6.024 & 6.987 & 5.999 & 7.995 & $-0.963$ & $+0.025$ & $-1.971$ & $<$0.001\\
Crossing path & 400 & 4.528 & 4.244 & 6.000 & 8.000 & $+0.284$ & $-1.472$ & $-3.472$ & 0\\
Crossing path & 1600 & 4.044 & 4.001 & 6.000 & 8.000 & $+0.043$ & $-1.956$ & $-3.956$ & 0\\
Same-marginal A and B & 400 & 4.000 & 5.000 & 4.000 & 4.000 & $-1.000$ & 0 & 0 & 0\\
Same-marginal A and B & 1600 & 4.000 & 5.000 & 4.000 & 4.000 & $-1.000$ & 0 & 0 & 0\\
\bottomrule\end{tabular}

\end{adjustbox}

\medskip
\begin{adjustbox}{max width=\textwidth}
\begin{tabular}{@{}lrrrrrrrrrr@{}}\toprule
\multicolumn{11}{@{}l}{\emph{Panel B. Certification is uncertain or impossible}}\\\midrule
& & \multicolumn{2}{c}{Certify} & \multicolumn{4}{c}{Cost given certification} & \multicolumn{3}{c}{Break-even $c_{\mathrm{ref}}$, slope}\\\cmidrule(lr){3-4}\cmidrule(lr){5-8}\cmidrule(l){9-11}
Design & $n$ & Learned & Staircases & Learned (SE) & Slope 1 & Slope 2 & Slope 3 & 1 & 2 & 3\\\midrule
Near target & 400 & 0.306 & 0.529 & 7.210 (0.174) & 5.136 & 4.754 & 6.317 & 2.28 & 1.37 & 5.09\\
Near target & 1600 & 0.324 & 0.538 & 7.105 (0.089) & 6.558 & 5.867 & 7.800 & 5.72 & 3.98 & 8.86\\
Exactly at target & 400 & 0.041 & 0.045 & 6.000 (0.000) & 7.000 & 6.000 & 8.000 & 15.64 & 6.00 & 25.27\\
Exactly at target & 1600 & 0.046 & 0.049 & 6.000 (0.000) & 7.000 & 6.000 & 8.000 & 21.10 & 6.00 & 36.21\\
Just below target & 400 & 0.017 & 0.012 & --- & --- & --- & --- & --- & --- & ---\\
Just below target & 1600 & 0.007 & 0.003 & --- & --- & --- & --- & --- & --- & ---\\
Too few backups & 400 & 0.000 & 0.000 & --- & --- & --- & --- & --- & --- & ---\\
Too few backups & 1600 & 0.000 & 0.000 & --- & --- & --- & --- & --- & --- & ---\\
Cap too low & 400 & 0.000 & 0.000 & --- & --- & --- & --- & --- & --- & ---\\
Cap too low & 1600 & 0.000 & 0.000 & --- & --- & --- & --- & --- & --- & ---\\
\bottomrule\end{tabular}

\end{adjustbox}

\medskip
\begin{tabular}{@{}lrrrrr@{}}\toprule
\multicolumn{6}{@{}l}{\emph{Panel C. False certification}}\\\midrule
Design & $n$ & Learned & Slope 1 & Slope 2 & Slope 3\\\midrule
Light tail, independent & 400 & 0.003 & 0.018 & 0.003 & 0.039\\
Light tail, independent & 1600 & 0.000 & 0.007 & 0.000 & 0.036\\
Light tail, shared & 400 & 0.045 & 0.000 & 0.034 & 0.000\\
Light tail, shared & 1600 & 0.033 & 0.000 & 0.027 & 0.000\\
Heavy tail, independent & 400 & 0.013 & 0.003 & 0.034 & 0.000\\
Heavy tail, independent & 1600 & 0.003 & 0.000 & 0.027 & 0.000\\
Heavy tail, shared & 400 & 0.018 & 0.020 & 0.008 & 0.012\\
Heavy tail, shared & 1600 & 0.010 & 0.009 & 0.001 & 0.002\\
Just below target & 400 & 0.020 & 0.012 & 0.012 & 0.012\\
Just below target & 1600 & 0.010 & 0.003 & 0.003 & 0.003\\
\bottomrule\end{tabular}

\end{table}

\subsection{The four discrete designs}
\label{app:e14}

Each of these designs is a discrete law on $(X_1,X_2)$. All use $w=(1,1)$, $\Delta=40$ and $p=0.75$.

\begin{itemize}
\item Same-marginal A: $(0,2)$ and $(1,3)$, each with
probability $1/2$. Both ranks are always available, so
$\pi_1=\pi_2=1$; $C(0,2)=0.5$, $C(0,3)=0.5$, and $V(p)=4$ with cap content
$c_D=1$.

\item Same-marginal B: $(0,3)$ and $(1,2)$, each with
probability $1/2$. Again $\pi_1=\pi_2=1$, and the $X_1$ and $X_2$ marginals are
\emph{identical} to those of Same-marginal A; the dependence
differs, giving $C(0,2)=0$ against $0.5$ under A, while $C(0,3)=0.5$ in both.
$V(p)=4$, $c_D=1$. These are the two laws of
Section~\ref{sec:marginalnonid}.

\item Crossing path: $(0,3)$ with probability $0.2$ and $(2,2)$
with probability $0.8$. Both ranks are always available, $\pi_1=\pi_2=1$,
$V(p)=4$ and $c_D=1$. The cheapest adequate threshold is
$(2,2)$.

\item Exactly at target: $(2,4)$ with probability $0.75$, and no backup with probability $0.25$. Hence
$\pi_1=\pi_2=0.75$, the cap has content exactly $c_D=p$, and $V(p)=6$. This is the case
$C(\Delta\mathbf1)=p$ of Corollary~\ref{cor:fixedlaw}. The best expected cost at finite $m$ is
$G_{m,r}(p)\,V(p)$, which is $0.2430$ at $n=400$ and $0.2749$ at $n=1600$ (Table~\ref{tab:poppop}) and tends to
$\alpha V(p)=0.30$.
\end{itemize}

\refstepcounter{section}
\section*{Supplementary Appendix \thesection\ --- Construction of the auction data}
\label{app:empirical}
\setcounter{table}{0}

This appendix describes the data of Section~\ref{sec:application}. The application illustrates that the procedure
can be implemented and does not show that any of the procedures is better (\ref{app:f9}).

\subsection{Source data}

The data are CoW Protocol solver competitions with auction numbers in $[12{,}930{,}000,\,13{,}410{,}890)$. They are
historical records, not a prospective or preregistered collection. The settings $p=0.35$, $\Delta=40$ basis points and
$w=(1,1)$ were chosen before these auctions were used for any purpose. We keep orders that trade among WETH, USDC, USDT,
DAI and WBTC. This leaves 406,558 responses to 61,406 distinct orders.

\subsection{From responses to backup profiles}

Responses are comparable when they concern the same auction, the same order and the same executed sell amount. Within such
a group of $N$ responses from different solvers, let $0=g_0\le g_1\le\cdots\le g_{N-1}$ be the shortfalls relative to the
best response, in basis points. Then
\begin{align}
J &= N-1, \\
X_1 &= g_1 \text{ if } N\ge2, \text{ and } +\infty \text{ otherwise}, \\
X_2 &= g_2 \text{ if } N\ge3, \text{ and } +\infty \text{ otherwise.}
\end{align}
We use only sell orders with an exact input amount, and only groups with at least two responses. Groups with a single
response are dropped, so $X_1$ is finite in every profile and all contents reported for the application are conditional on at
least one backup. The number of groups dropped for this reason was not recorded. This gives 34,890 groups.

\subsection{Missing order side}
\label{app:f3}

The auction records do not say whether an order is a sell or a buy order. We looked up all 61,406 orders in the public CoW
order interface. The side was found for 60,578 orders, or 98.65\% (51,600 sell, 8,978 buy). It was not found for 828: 826
were not in the interface, and 2 lookups failed for other reasons. Orders with unknown side are not used in the
main analysis; Appendix~\ref{app:f8} gives a sensitivity check.

\subsection{One profile per auction}

An auction can contain several groups. We select one group per auction, so that each auction counts once. The groups
of an auction are sorted by order identifier and then by executed sell amount, and the group in position $d \bmod n_g$
(counting from zero) is selected, where $n_g$ is the number of groups and
\[d=\mathrm{SHA256}(\text{auction number}\,\|\,\texttt{"|"}\,\|\,\texttt{HISTORICAL\_PROFILE\_SELECTION\_V1}).\]
The selection does not depend on the size of the shortfalls. Auctions without an eligible group contribute no profile.
This gives 32{,}029 profiles. The target is therefore the joint content over auctions, with equal weight on each eligible
auction. It differs from the content over groups.

\subsection{Training, calibration and test sets}
\label{app:f6}

Auctions are assigned by a SHA-256 hash of the auction number joined with the text
\texttt{HISTORICAL\_AUCTION\_SPLIT\_V1}, taken modulo 100: values 0--49 form the training set, 50--74 the calibration set
and 75--99 the test set. The split was fixed before any procedure was run on these profiles. The training set has $n=16{,}084$ auctions,
the calibration set $n=8{,}011$ (critical count $2{,}875$) and the test set $n=7{,}934$. No auction is in more than one
set, but the sets need not be independent (Appendix~\ref{app:f9}).

\subsection{Results}

The learned chain, the half-sample staircase, the running-maximum chain and the filtered chain are run with $K=2$, $p=0.35$,
$\alpha=0.05$, $\Delta=40$ basis points and $w=(1,1)$. Each builds its chain on the training set, except the staircase, which
is fixed. Each is then calibrated on the calibration set by Equation~\eqref{eq:outputmap} and evaluated on the test set, which
is not used before that.

\begin{table}[htbp]
\centering
\small
\caption{Results on the test set. ``Excess'' is the joint content in the test set minus $p=0.35$. The staircase uses the
calibration set only.}
\label{tab:historicalmethods-full}
\begin{adjustbox}{max width=\textwidth}
\begin{tabular}{lrrrr}
\toprule
Procedure & $u$ & $\Psi_w(u)$ & Joint content & Excess over $p=0.35$ \\
\midrule
Learned & $(1,2)$ & 3.0 & 0.461684 & $+0.111684$ \\
Staircase, half & $(1,2)$ & 3.0 & 0.461684 & $+0.111684$ \\
Running max. & $(1,2)$ & 3.0 & 0.461684 & $+0.111684$ \\
Filtered & $(1,2)$ & 3.0 & 0.461684 & $+0.111684$ \\
Marginal-only (no guarantee) & $(1,1)$ & 2.0 & 0.358079 & $+0.008079$ \\
\bottomrule
\end{tabular}
\end{adjustbox}
\end{table}

All four calibrated procedures select $(1,2)$, so the data do not separate them. For comparison, the cheapest threshold
with test-set content of at least $p$ is $(1,1)$, at cost $2.0$. This is known only after looking at the test set
and is not an available decision rule.

\subsection{Sensitivity to orders with unknown side}
\label{app:f8}

The main analysis uses only orders known to be sell orders. As a check, we also included losing responses to orders whose side
is unknown. This gives 32,032 profiles instead of 32,029, a 0.009\% difference. All four procedures again select $(1,2)$, with test
content 0.461626 instead of 0.461684.

\subsection{What the application does not establish}
\label{app:f9}

\begin{enumerate}
\item \textbf{The sets are disjoint but not independent.} No auction appears in more than one set, but orders
do. The 32,029 profiles
contain 29,500 distinct orders; 1,822 orders appear more than once, up to 28 times, and
account for 4,351 profiles. An order seen in another set occurs in 936 of the 8,011
calibration profiles ($11.7\%$) and 891 of the 7,934 test profiles ($11.2\%$). As a post
hoc check, we kept each order only in the first auction in which it was selected (14,856
training, 7,341 calibration and 7,303 test profiles). All four calibrated methods again
select $(1,2)$, with test content $0.473$, and the marginal-only rule again selects
$(1,1)$, with test content $0.368$. The calibration content at $(1,1)$ rises from $0.346$
to $0.354$, now above $p$ but still short of the $2{,}638/7{,}341=0.359$ needed to certify.
Nearby auctions may also share solver behavior or market conditions.
\item \textbf{The guarantee is not claimed.} Theorem~\ref{thm:falsecert} requires calibration profiles that are iid from the
target law and independent of the training sample. The application uses the same rule, but a historical sequence of auctions does not
establish these conditions.
\item \textbf{Test-set contents are frequencies in one period.} They are not guarantees for future
auctions. Calendar dates
are not recorded for this block, but auction numbers increase with time. Over ten
consecutive tenths of the auctions the joint content ranges from $0.263$ to $0.435$ at
$(1,1)$ and from $0.361$ to $0.539$ at $(1,2)$, with about 3,200 auctions in each, which
is far more than sampling variation for a fixed law.
\end{enumerate}

The values $p=0.35$ and $\Delta=40$ basis points were taken unchanged from an earlier exploratory analysis of other CoW data.
The auctions used here had not been used in that or any other earlier analysis. A prospective evaluation would be useful
additional evidence.

\end{document}